\documentclass[11pt,oneside,reqno]{amsart}

\usepackage{algorithm, algpseudocode, amssymb, array, authblk, bm, caption, dsfont, enumitem, fullpage, graphicx, mathtools, microtype}

\usepackage{longtable}
\usepackage{booktabs}
\usepackage{adjustbox}

\usepackage{silence}
\usepackage{hyperref}
\hypersetup{
    pdftitle={Reproducibility in feature selection: Fundamental limits and how bagging helps},
	colorlinks=true,
	linkcolor=blue,
	citecolor=black,
	urlcolor=blue}
\usepackage[noabbrev,capitalise]{cleveref}
\creflabelformat{equation}{#2\textup{#1}#3}

\numberwithin{equation}{section}

\usepackage[round]{natbib}

\setlist[enumerate]{itemsep=1ex, topsep=-1ex}
\setlist[itemize]{leftmargin=1.5em, itemsep=0.5em, topsep=0pt}

\usepackage[foot]{amsaddr}

\usepackage{titlesec}

\titleformat{\section}
    {\titlerule\vspace{-2ex}}
    {\thesection.}{1ex}{\centering\scshape}
    [\vspace{.5ex}\titlerule]

\titleformat{\subsection}[runin]
  {\normalfont\normalsize\bfseries}{\thesubsection.}{1ex}{\protect\subsectiontitle}

\titleformat{\subsubsection}[runin]
  {\normalfont\normalsize\itshape}{\thesubsubsection.}{1ex}{\protect\subsubsectiontitle}

\titlespacing*{\subsection}{0pt}{0.0\baselineskip}{0.5ex}
\titlespacing*{\subsubsection}{0pt}{0.0\baselineskip}{0.5ex}

\newcommand{\subsectiontitle}[1]{#1.}
\newcommand{\subsubsectiontitle}[1]{#1.}

\newtheorem{theorem}{Theorem}[section]

\newtheoremstyle{style}
  {\baselineskip}
  {0em}
  {\itshape}
  {}
  {\bfseries}
  {.}
  {.5em}
  {}
\theoremstyle{style}

\newtheorem*{theorem*}{Theorem}

\newtheorem{assumption}{Assumption}
\newtheorem{cor}[theorem]{Corollary}
\newtheorem{definition}[theorem]{Definition}
\newtheorem*{definition*}{Definition}
\newtheorem{example}[theorem]{Example}

\newtheorem{lemma}[theorem]{Lemma}
\newtheorem*{lemma*}{Lemma}
\newtheorem{prop}[theorem]{Proposition}
\newtheorem*{prop*}{Proposition}

\crefname{cor}{Corollary}{Corollaries}
\Crefname{cor}{Corollary}{Corollaries}
\crefname{prop}{Proposition}{Propositions}
\Crefname{prop}{Proposition}{Propositions}
\crefname{assumption}{Assumption}{Assumptions}
\Crefname{assumption}{Assumption}{Assumptions}

\algrenewcommand\algorithmicrequire{\textbf{Input:}}
\algrenewcommand\algorithmicensure{\textbf{Output:}}

\DeclareMathOperator{\1}{\mathds{1}}

\title{{\Large {\LARGE R}eproducibility in feature selection: Fundamental limits and how bagging helps}}

\author{{\large Q}ingyang {\large S}un\textsuperscript{1}}
\author{{\large O}mar {\large M}elikechi\textsuperscript{1}}
\address{\textsuperscript{1}Department of Statistical Science, Duke University, Durham, NC}

\setkeys{Gin}{keepaspectratio}
\makeatletter
\def\fps@figure{htbp}
\makeatother
\begin{document}

\maketitle
\raggedbottom

\begin{abstract} 
We study the reproducibility of feature selection across independent datasets from the same population. Under type I error and power requirements, we derive upper bounds on stability that apply to any selection procedure satisfying these constraints. In a Gaussian model, we obtain sharp featurewise bounds and show how requiring reliable detection of weaker signals can lower the maximum attainable stability. We then establish a finite-sample lower bound on the stability of bagged feature selection that applies to any base selector. A matching construction shows that this lower bound is sharp in exponential order. As corollaries, we obtain sufficient conditions for asymptotic reproducibility and show how to flag uncertain features from a single dataset. Empirical analyses illustrate the theory and the substantial gains in stability that bagging can achieve.
\end{abstract}

\section{Introduction}\label{sec:intro}

When one lab reports a selected set of features---such as genetic biomarkers or clinical risk factors---a natural follow-up question is: \textit{if a second lab collects new data from the same population and runs the same procedure, will it select the same features?}
Across many applications, the empirical answer is often no, with consequences for how results based on selected features are interpreted. In genomics, resampling the same cohort may produce largely disjoint gene lists with comparable predictive accuracy \citep{eindor2005}. In genome-wide association studies, replication in independent cohorts is central to establishing the credibility of reported associations \citep{kraft2009replication}. In neuroimaging, large-scale brain-wide association studies show that brain--behavior associations and out-of-sample prediction can require sample sizes in the thousands before they become reproducible \citep{marek2022}. Related concerns about replicating empirical findings also arise in quantitative finance and marketing \citep{mclean2016does, hubbard1994replications}.

\begin{figure}
\hypersetup{linkcolor=black,citecolor=black,urlcolor=black}
\includegraphics[width=\textwidth]{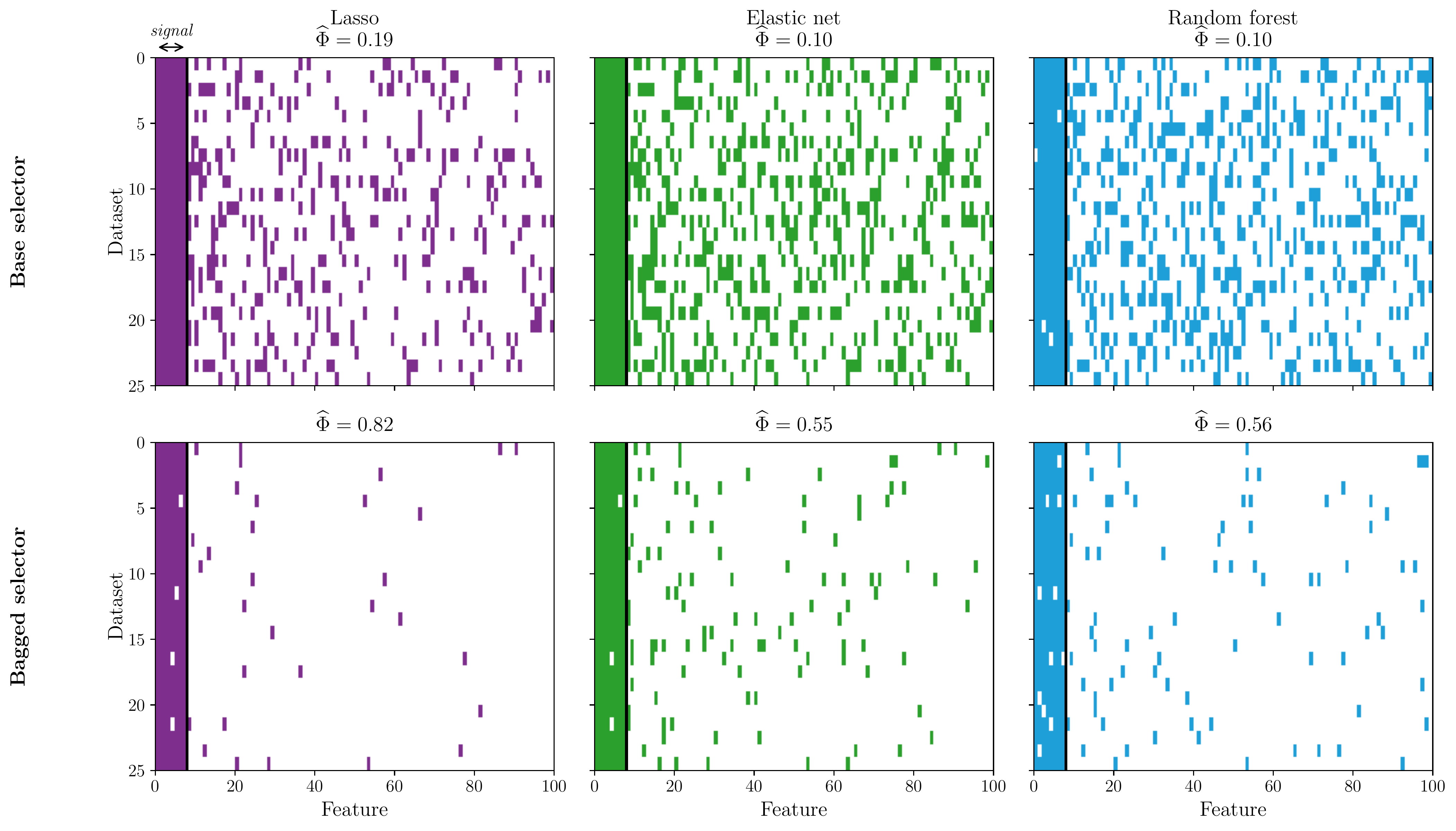}
\caption{\textit{Feature selection stability}.
Selected feature sets across $25$ independent datasets drawn from the same population. (\textit{Top row}) Each base selector; (\textit{bottom row}) its bagged version. All panels show the $8$ signal features first, followed by the $92$ null features with the largest total selection counts pooled over all six panels. Rows are the datasets, and a cell is filled exactly when that feature is selected. The value $\widehat\Phi$ above each panel estimates the population Nogueira index $\Phi$ \citep{nogueira2018} using the finite-replication estimator in \cref{app:fig1_details}.}
\label{fig:intro_instability}
\end{figure}

In this work, we study the reproducibility of feature selection and how bagging---aggregating selections made on multiple subsamples of the data---affects it. To illustrate, we begin with a simulation study whose results are shown in \cref{fig:intro_instability}. The model is $Y_i=\bm{X}_i^\mathtt{T}\bm{\beta}^*+\epsilon_i$ for $i\in\{1,\dots,n\}$, with $n=200$ observations and $d=300$ features. The feature vectors $\bm{X}_i\sim\mathcal{N}(\bm{0},\Sigma)$ are independent with Toeplitz covariance $\Sigma_{jk}=0.2^{|j-k|}$. The noise terms $\epsilon_i\sim\mathcal{N}(0,\sigma^2)$ are independent of each other and the $\bm{X}_i$, with $\sigma^2$ chosen so that the signal-to-noise ratio is $2$. $\bm{\beta}^*$ has exactly $8$ nonzero entries at randomly chosen coordinates, corresponding to the \textit{signal features}. We draw $\bm{\beta}^*$ once and hold it fixed, simulate $25$ independent datasets from the model, and run three base selectors and their bagged counterparts on each: the Lasso \citep{tibshirani1996}, the elastic net \citep{zou2005elastic}, and random forest importance \citep{breiman2001}. Additional details are in \cref{app:fig1_details}.

In each panel, the selected features vary across rows despite all datasets coming from the same population. Rows could, for example, show features selected by different labs conducting the same experiment, with disagreements across rows corresponding to conflicting findings. The quantity $\widehat\Phi$ at the top of each panel estimates the population Nogueira index \citep{nogueira2018}, which equals one when the selected set is invariant across repetitions (perfect stability) and is zero under uniform random selection (\cref{sec:metrics}). The bottom row shows that bagging substantially improves stability relative to the base selectors, but falls short of perfect stability in every case.

\subsection*{Contributions}\label{sec:contribution}

\cref{fig:intro_instability} raises two questions: how stable is feature selection, and how can bagging help? Stability alone is easy to achieve; for example, a selector that returns the same features on any dataset is perfectly stable but useless. A meaningful selector must also distinguish signals from nulls, which we formalize through type I error and power requirements. Our first contribution, \cref{thm:testing}, establishes an upper bound on the stability of any selector meeting these requirements. The bound is driven by \textit{near-ties}, features that the type I error requirement prevents from always being selected and that the power requirement prevents from always being omitted. In a Gaussian model, we show that requiring reliable detection of weaker signals can yield more near-ties and lower the maximum attainable stability.

\cref{thm:testing} limits how stable a selector can be but says nothing about how stable it must be; indeed, no nontrivial lower bound can hold for every selector. For bagged selectors, however, our second contribution, \cref{thm:explicit}, gives a lower bound on stability that holds regardless of the base selector and yields sufficient conditions for asymptotic stability. For features whose selection remains unstable, we also give an uncertainty band that flags each with high probability from a single dataset. When the bagged selector meets the type I error and power requirements, these features include every near-tie from the upper bound.

Our third and final contribution is an empirical analysis of feature selection stability. In our main simulations (\cref{sec:simulations}), bagging increases stability over every base selector in every design while lowering the empirical false discovery rate. On yeast genotype data from \citet{nguyenba2022} (\cref{sec:yeast}), the loci most consistently selected by bagged selectors with small subsamples fall near quantitative trait loci identified in the original study, including the three with the largest effects.

\subsection*{Related work}\label{sec:intro_related_work}

There is a large literature on algorithmic stability, which studies how much an algorithm's output changes when a single observation is removed or replaced. In learning theory, such stability implies generalization \citep{bousquet2002}, and a related principle underlies differential privacy \citep{dwork2014}. Recent work shows that bagging achieves this kind of stability for essentially any base algorithm, with finite-sample bounds that depend only on the resampling design \citep{soloff2024bagging,soloff2024resampling}. For discrete outputs such as class labels, rankings, and selected models, these works obtain stability by returning a set of candidates when the top choices are nearly tied \citep{soloff2024inflated,liang2025ranking,adrian2024inflated}. Closer to our setting, \citet{huggins2023} show that averaging posterior model probabilities over bootstrapped datasets makes Bayesian model selection more reproducible when all candidate models are misspecified. In this work, we study whether selections agree across independent datasets. Since such datasets share no observations, their agreement depends on the data-generating distribution and cannot be guaranteed by the resampling design alone. Our finite-sample lower bound on the stability of bagged selectors accordingly depends on the population, and type I error and power requirements can force some features to be near-ties for every selector meeting them. Our uncertainty band plays a role analogous to the candidate sets above, flagging these near-ties alongside the selected set.

\subsection*{Organization}\label{sec:organization}

\Cref{sec:background} introduces the setup, bagged selection, and the stability index. \Cref{sec:impossibility,sec:stability_ss} develop the upper bound and the results for bagged selection, respectively. \Cref{sec:sim-app} presents the simulations and the yeast application, and \cref{sec:discussion} concludes. The supplementary material contains proofs, additional results, implementation details, and a notation table.

\section{Background}\label{sec:background}

We describe the setup of the problem (\cref{sec:setup}), review bagged feature selection and the stability selection methods we analyze (\cref{sec:ss}), and define the Nogueira stability index that we use to measure reproducibility (\cref{sec:metrics}). \cref{app:notation} summarizes the main notation used throughout.

\subsection{Setup}\label{sec:setup}

Suppose $\bm{z}_1,\dots,\bm{z}_n$ are observations of $n$ random vectors $\bm{Z}_1,\dots,\bm{Z}_n$ drawn from a population.
A feature selector $\hat{S}$ maps a dataset $\bm{Z}_{1:n}=(\bm{Z}_1,\dots,\bm{Z}_n)$ to a subset $\hat{S}(\bm{Z}_{1:n})$ of $\{1,\dots,d\}$, and $\hat{S}(\bm{z}_{1:n})$ denotes its output from the observed data. We allow a feature selector to be a random function, such as a stochastic optimization algorithm. In that case, its \textit{internal randomness} is represented by a random variable $\xi$ independent of the data, so that two runs on the same data can differ.
In regression, each observation $\bm{z}_i=(\bm{x}_i,y_i)$ comes from $\bm{Z}_i=(\bm{X}_i,Y_i)$, where $\bm{x}_i\in\mathbb{R}^d$ is a vector of features and $y_i\in\mathbb{R}$ is a response. Common feature selectors include the Lasso \citep{tibshirani1996}, which returns the features with nonzero fitted coefficients, marginal screening \citep{fan2008sis}, and importance-based selectors such as random forest importance \citep{breiman2001}. When $\hat{S}$ is used within bagging, we call it the \textit{base selector}. Our analysis treats the base selector as a black box that acts on the subsample it is given, so it applies to any base selector.

For a subset $A\subseteq\{1,\dots,n\}$, write $\bm{Z}_A=(\bm{Z}_i:i\in A)$. The selector $\hat{S}(\bm{Z}_A;\xi)$ uses the subsample $\bm{Z}_A$ and its internal randomness $\xi$. We often suppress $\xi$ and write $\hat{S}(\bm{Z}_A)$. Unless stated otherwise, population probabilities and expectations are taken with respect to the data and all randomness in the selection procedure. We write $\1\{\cdot\}$ for the indicator function.

\subsection{Bagged feature selection}\label{sec:ss}

Bagged feature selection reruns any given base selector $\hat{S}$ on random subsets of the data and keeps the features selected most often. The most widely used form of this is stability selection \citep{meinshausen2010} and its variants, which we discuss at the end of this section. A resampling design is a probability distribution $Q_n$ on subsets $R\subseteq\{1,\dots,n\}$, fixed in advance and independent of the data. Observation $i$ enters a subsample with inclusion probability $p_i=\Pr_{R\sim Q_n}(i\in R)$, and we write $p=\max_{i\leq n}p_i$ for the largest of them. The leading example is simple random subsampling (SRS), which draws a subset of size $m$, $1\leq m\leq n$, uniformly without replacement, so that $p=m/n$.

For a fixed dataset, the probability that feature $f$ is selected on a random subsample is
\begin{align}\label{eq:pf}
  \pi_f(\bm{Z}_{1:n})
  &=
  \mathbb{E}_{R\sim Q_n,\xi}\!\left[
    \1\{f\in\hat{S}(\bm{Z}_{R};\xi)\}
    \mid\bm{Z}_{1:n}
  \right].
\end{align}
This \textit{conditional selection probability} measures how often feature $f$ is selected on resamples of the given dataset, averaging over the random subset $R$ and the internal randomness $\xi$ of the base selector, drawn independently of each other and of the data. Its mean $\mu_f=\mathbb{E}[\pi_f(\bm{Z}_{1:n})]$ averages over the data distribution and is the probability that the base selector selects $f$ from a random subsample; we call it the \textit{marginal selection probability}.

\begin{figure}
\hypersetup{linkcolor=black,citecolor=black,urlcolor=black}
\centering
\includegraphics{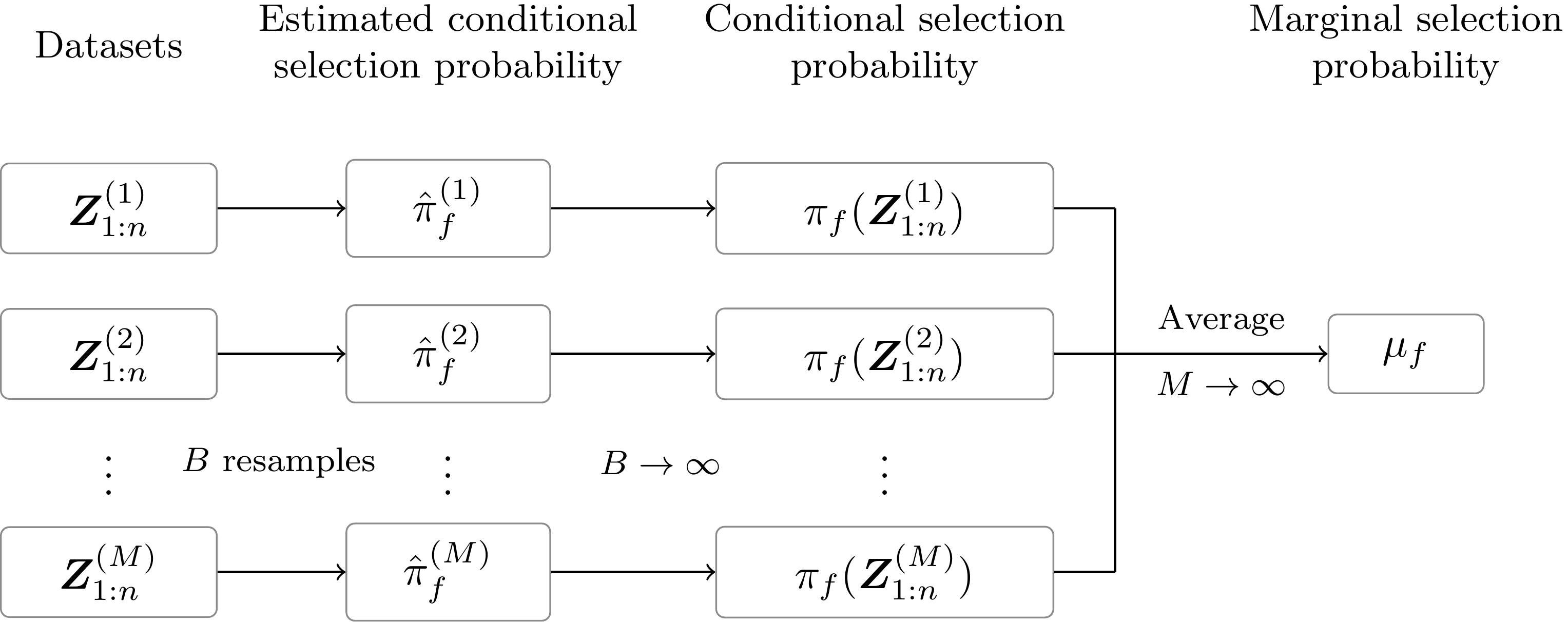}
\caption{\textit{Averaging within and across datasets}.
The datasets $\bm Z^{(j)}_{1:n}$, $j=1,\ldots,M$, are independent and drawn from the same population.
On dataset $j$, the estimated conditional selection probability $\hat\pi_f^{(j)}$ converges to the conditional selection probability $\pi_f(\bm Z^{(j)}_{1:n})$ as $B\to\infty$.
Averaging these conditional probabilities across datasets yields the marginal selection probability $\mu_f$ as $M\to\infty$.}
\label{fig:selection-quantities}
\end{figure}

To estimate $\pi_f$, we draw $R_1,\dots,R_B\stackrel{\mathrm{iid}}{\sim}Q_n$ and independent copies $\xi_1,\dots,\xi_B$ of the selector's internal randomness, all independent of one another and of the data, and form
\begin{align}\label{eq:pihat}
  \hat{\pi}_f
  &=
  \frac1B\sum_{b=1}^B
  \1\{f\in\hat{S}(\bm{Z}_{R_b};\xi_b)\}.
\end{align}
For a fixed dataset, $\hat{\pi}_f$ approaches $\pi_f$ as the number of resamples $B$ grows. For every $B$, $\mathbb{E}\hat\pi_f=\mu_f$. We call $\hat{\pi}_f$ the \textit{estimated conditional selection probability}.
\Cref{fig:selection-quantities} illustrates how averaging within and across datasets relates $\hat\pi_f$, $\pi_f$ and $\mu_f$.
For a threshold $\tau\in (0,1)$, the bagged selector then returns the feature set $\hat{S}_{\mathrm{bag}}=\{f:\hat{\pi}_f\geq\tau\}$ (\cref{alg:ss}).

\begin{algorithm}
\caption{Bagged feature selection under a resampling design}\label{alg:ss}
\begin{algorithmic}[1]
\Require{Data $\bm{z}_1,\dots,\bm{z}_n$, base selector $\hat{S}$, resampling design $Q_n$ fixed independently of the data, number of resamples $B$, threshold $\tau\in(0,1)$.}
\For{$b=1,\dots,B$}
\State Draw $R_b\sim Q_n$ and an independent copy $\xi_b$ of the selector's internal randomness.
\State Rerun data-driven preprocessing and tuning within $\bm z_{R_b}$, then evaluate $\hat{S}(\bm{z}_{R_b};\xi_b)$.
\EndFor
\State Set $\hat{\pi}_f=B^{-1}\sum_{b=1}^B\1\{f\in\hat{S}(\bm{z}_{R_b};\xi_b)\}$ for $f=1,\dots,d$.
\Ensure{Estimated conditional selection probabilities $\{\hat{\pi}_f\}_{f=1}^d$ and $\hat{S}_{\mathrm{bag}}=\{f:\hat{\pi}_f\geq\tau\}$.}
\end{algorithmic}
\end{algorithm}

Classical stability selection and its extensions are closely related variants of this bagged selection framework. For a base selector with regularization parameter $\lambda$, write $\hat{\pi}_f(\lambda)$ for the estimated conditional selection probability of feature $f$ at $\lambda$. The resulting curve $\lambda\mapsto\hat{\pi}_f(\lambda)$ is its stability path. Most versions of stability selection follow the original rule of \citet{meinshausen2010} (MB) and select $f$ when $\hat{\pi}_f(\lambda)\geq\tau$ for at least one value of $\lambda$. Complementary-pairs stability selection \citep[CPSS;][]{shah2013} draws complementary pairs of half-samples and sharpens the false positive bounds of MB. A more recent variant, integrated path stability selection (IPSS), selects features by integrating transformations of these paths to sharpen false positive bounds even further \citep{melikechi2025ipss,melikechi2025nonparametric}. These guarantees control the expected number of false positives, not the agreement of selected sets across independent datasets. We analyze the stability of these methods in \cref{app:ipss}.

\subsection{Stability metrics for feature selection}\label{sec:metrics}

To quantify reproducibility, we use the population stability index of \citet{nogueira2018}. Given a selection procedure $\hat{S}$, whether a base selector or a bagged selector, this index is defined as
\begin{align}\label{eq:nogueira}
  \Phi &= 1-\frac{\frac{1}{d}\sum_{f=1}^d \theta_f(1-\theta_f)}{\bar{\theta}(1-\bar{\theta})},
\end{align}
where $\theta_f=\Pr(f\in\hat{S}(\bm{Z}_{1:n}))$ is the probability of selecting $f$ and $\bar{\theta}=d^{-1}\sum_{f=1}^d\theta_f$ is the expected proportion of selected features. $\Phi$ is defined whenever $0<\bar\theta<1$, that is, unless $\hat{S}$ almost surely selects no features or all features. The term $\theta_f(1-\theta_f)$ is half the probability that two runs on independent datasets disagree on $f$; its minimum, zero, occurs when $f$ is always selected or always omitted and its maximum occurs when $\theta_f=1/2$. The denominator is the value of the numerator under uniform random selection with the same $\bar\theta$. It prevents procedures that select very few or very many features from appearing stable for that reason alone. $\Phi$ equals $1$ if and only if the selected set is constant almost surely, and is $0$ if and only if $\theta_f=\bar\theta$ for every $f$. For bagged selectors, we write $\theta_f^{\mathrm{bag}}=\Pr(\hat\pi_f\geq\tau)$, $\bar\theta^{\mathrm{bag}}=d^{-1}\sum_{f=1}^d\theta_f^{\mathrm{bag}}$, and $\Phi^{\mathrm{bag}}$ for the corresponding quantities.

In practice, $\Phi$ is estimated using selections made on $M$ distinct datasets. Specifically, \citet{nogueira2018} replace each $\theta_f$ with its selection frequency $\widehat\theta_f$ over the $M$ datasets and $\theta_f(1-\theta_f)$ with its unbiased estimate $M\widehat\theta_f(1-\widehat\theta_f)/(M-1)$ (\cref{app:fig1_details}). We work with $\Phi$ throughout the main text because, unlike $15$ other stability measures examined by \citet{nogueira2018}, its estimator $\widehat\Phi$ satisfies all five desirable properties of a stability measure. The population index satisfies analogous properties (\cref{app:properties}), which permit comparisons between procedures that select different numbers of features and between problems with different dimensions. Bounds on $\Phi$ imply bounds on other agreement measures, including Hamming agreement, the Kuncheva consistency index, and Dice--S{\o}rensen similarity, under the conditions in \cref{app:measures}. We also give stability guarantees under other sources of randomness in \cref{app:randomness}, which covers reruns of a randomized selector on the same data and deletion of one observation.

\section{Structural instability in feature selection}\label{sec:impossibility}

\Cref{sec:general-bound} derives an upper bound on $\Phi$ and a necessary condition for asymptotic stability. \Cref{sec:shared} gives sharp featurewise uncertainty bounds in a Gaussian model. Proofs are in \cref{app:proofs}.

\subsection{General upper bound on stability under discrimination requirements}\label{sec:general-bound}

A feature selector can be perfectly reproducible by always returning a fixed, nonempty proper subset of features. Such a rule does not use the data to distinguish signals from noise. We therefore ask how imposing discrimination requirements limits reproducibility.
For each feature, we formulate a type I error requirement at a null reference distribution and a power requirement at a signal reference distribution. Through the lens of hypothesis testing, we derive lower bounds on selection uncertainty for individual features. We then aggregate these bounds across features to obtain an upper bound on the overall stability of feature selection.

Let $P$ be the actual full-data distribution, so that $\theta_f=\Pr_P(f\in\hat S)$. We study feature selection procedures subject to the following discrimination requirements.

\begin{assumption}[Featurewise discrimination]\label{ass:discrimination}
For a feature $f$, fix reference distributions $Q_{f,0},Q_{f,1}$ and levels $\alpha,\beta\in(0,1/2)$. The same selection rule, including its internal randomness, satisfies
\begin{align}\label{eq:reference-condition}
  \Pr_{Q_{f,0}}(f\in\hat S)&\leq\alpha,\qquad
  \Pr_{Q_{f,1}}(f\notin\hat S)\leq\beta.
\end{align}
\end{assumption}

The two inequalities specify featurewise type I and type II error requirements at the references, i.e., $f$ is rarely selected under its null reference and rarely missed under its signal reference.
For example, the references may set the effect of $f$ to zero and to a target signal strength, with other parameters unchanged.
The target signal strength plays the role of the effect size specified in a power calculation. Such calculations specify an effect to be detected and a type I error level, then determine the sample size needed to attain a desired power \citep{cohen1992power}. Here we fix the sample size, impose the error and power requirements on $\hat{S}$, and study how these requirements limit stability.

To relate the reference requirements to selection under $P$, we use the testing trade-off function \citep{dong2022}. Let $\mathcal{T}_{Q,P}(t)$ denote the smallest type II error among level-$t$ tests of $Q$ against $P$, allowing randomized tests to account for the selector's internal randomness. For $t\in(0,1)$,
\begin{align*}
  \mathcal{T}_{Q,P}(t)&=1-\sup_{0\leq\psi\leq1:\ \mathbb E_Q\psi\leq t}\mathbb E_P\psi,
\end{align*}
where $\psi$ gives the rejection probability conditional on the data. Applying this testing bound to the reference requirements gives selection uncertainty bounds under $P$ and, in turn, the following upper bound on $\Phi$.

\begin{theorem}[Upper bound on feature selection stability]\label{thm:testing}
Let $\hat S$ have expected proportion of selected features $\bar\theta\in(0,1)$ under $P$, and suppose that \cref{ass:discrimination} holds for every $f$ in a set $I\subseteq\{1,\dots,d\}$. Define
\begin{align}\label{eq:testing-uncertainty}
  \delta_f&=
  \begin{cases}
    \min\{\mathcal{T}_{Q_{f,0},P}(\alpha),\mathcal{T}_{Q_{f,1},P}(\beta)\},&f\in I,\\
    0,&f\notin I.
  \end{cases}
\end{align}
Then $\mathcal T_{Q_{f,1},P}(\beta)\leq\theta_f\leq1-\mathcal T_{Q_{f,0},P}(\alpha)$ for all $f\in I$. Consequently, $0\leq\delta_f\leq1/2$ and $\delta_f\leq\theta_f\leq1-\delta_f$ for every $f$, and
\begin{align}\label{eq:testing-stability}
  \Phi&\leq1-\frac{\frac1d\sum_{f=1}^d\delta_f(1-\delta_f)}
                       {\bar\theta(1-\bar\theta)}.
\end{align}
\end{theorem}

We next bound overall stability using the number of features with uncertain selection decisions and obtain a necessary condition for asymptotic stability.

\begin{definition}[$\delta$-near-ties]\label[definition]{def:neartie}
For $\delta\in[0,1/2]$, a feature $f$ is a \textit{$\delta$-near-tie} if the probabilities of selecting and omitting it are both at least $\delta$.
The set of $\delta$-near-ties is
\begin{align*}
 \mathcal N_\delta
 &=\{f\in\{1,\dots,d\}:\theta_f\in[\delta,1-\delta]\}.
\end{align*}
\end{definition}

\begin{cor}\label[cor]{cor:necessary-stability}
For any feature selector with $\bar\theta\in(0,1)$ and every $\delta\in(0,1/2]$,
\begin{align}\label{eq:neartie-count}
  \Phi
  &\leq 1-\frac{|\mathcal N_\delta|}{d}
  \cdot\frac{\delta(1-\delta)}{\bar\theta(1-\bar\theta)}.
\end{align}
Along any sequence of such problems, $\Phi\to1$ only if
$|\mathcal N_\delta|=o\{d\bar\theta(1-\bar\theta)\}$
for every fixed $\delta\in(0,1/2]$.
\end{cor}

By \cref{thm:testing}, features with $\delta_f\geq\delta$ are $\delta$-near-ties under every selector satisfying \cref{ass:discrimination}.
At a given sample size, changing the selection method cannot eliminate this uncertainty while preserving the same error and power guarantees.
Under sparse selection, these near-ties can form a small fraction of all features while remaining numerous relative to the expected number selected.
They can therefore prevent reproducibility even when most features are consistently omitted.
The bound in \cref{eq:neartie-count} is sharp.
A construction attaining equality is given in \cref{app:sharpness}.

\subsection{A Gaussian example of sharp reproducibility limits}\label{sec:shared}

We apply \cref{thm:testing} to a Gaussian model, where the featurewise uncertainty bounds are explicit and sharp. We use these bounds to show how requiring reliable detection of weaker signals can lower the maximum attainable stability in a fixed population. \Cref{prop:correlated-gaussian} extends these bounds to selectors based on a Gaussian estimator with correlated coordinates and known covariance.

Suppose $\bm Z_1,\dots,\bm Z_n\overset{\mathrm{iid}}{\sim}\mathcal N_d(\bm b,\sigma^2\bm I_d)$, with known $\sigma>0$, and let $P$ be their joint distribution. Feature selection aims to identify the nonzero coordinates of $\bm b$ \citep{butucea2018variable}. Write $\nu_f=\sqrt n\,b_f/\sigma$ for the effect of feature $f$ in standard-error units. The standardized sample means $T_f=\sqrt n\,\bar Z_f/\sigma$ are independent with $T_f\sim\mathcal N(\nu_f,1)$, giving the Gaussian sequence model. Let $z_q=\Phi_{\mathrm{std}}^{-1}(1-q)$, where $\Phi_{\mathrm{std}}$ is the standard normal distribution function.

For a reference effect $\nu_\star>0$, let $Q_{f,0}$ and $Q_{f,1}$ be obtained from $P$ by changing only $\nu_f$ to $0$ and $\nu_\star$, respectively. With $P$, $\alpha$, and $\beta$ fixed, reducing $\nu_\star$ requires the same power at a weaker signal. \Cref{thm:testing} then gives the following shared near-tie bound.

\begin{theorem}[Shared near-ties]\label{thm:shared}
Suppose $\nu_\star\geq z_\alpha+z_\beta$. Define
\begin{align}\label{eq:shared}
  \delta_f&=\min\big\{\Phi_{\mathrm{std}}(z_\alpha-|\nu_f|),\,
                    \Phi_{\mathrm{std}}(z_\beta-|\nu_f-\nu_\star|)\big\}.
\end{align}
Every selector satisfying \cref{ass:discrimination} for feature $f$ has $f\in\mathcal N_{\delta_f}$.
\end{theorem}

The condition on $\nu_\star$ is necessary and sufficient for the two reference requirements to be feasible. It is equivalent to the usual sample size requirement for a level-$\alpha$ one-sided Gaussian test with power at least $1-\beta$ \citep{neyman1933}.
The bound is pointwise sharp, as shown in \cref{app:shared-proofs}.

\begin{figure}
\hypersetup{linkcolor=black,citecolor=black,urlcolor=black}
\centering
\includegraphics[width=3.1964in]{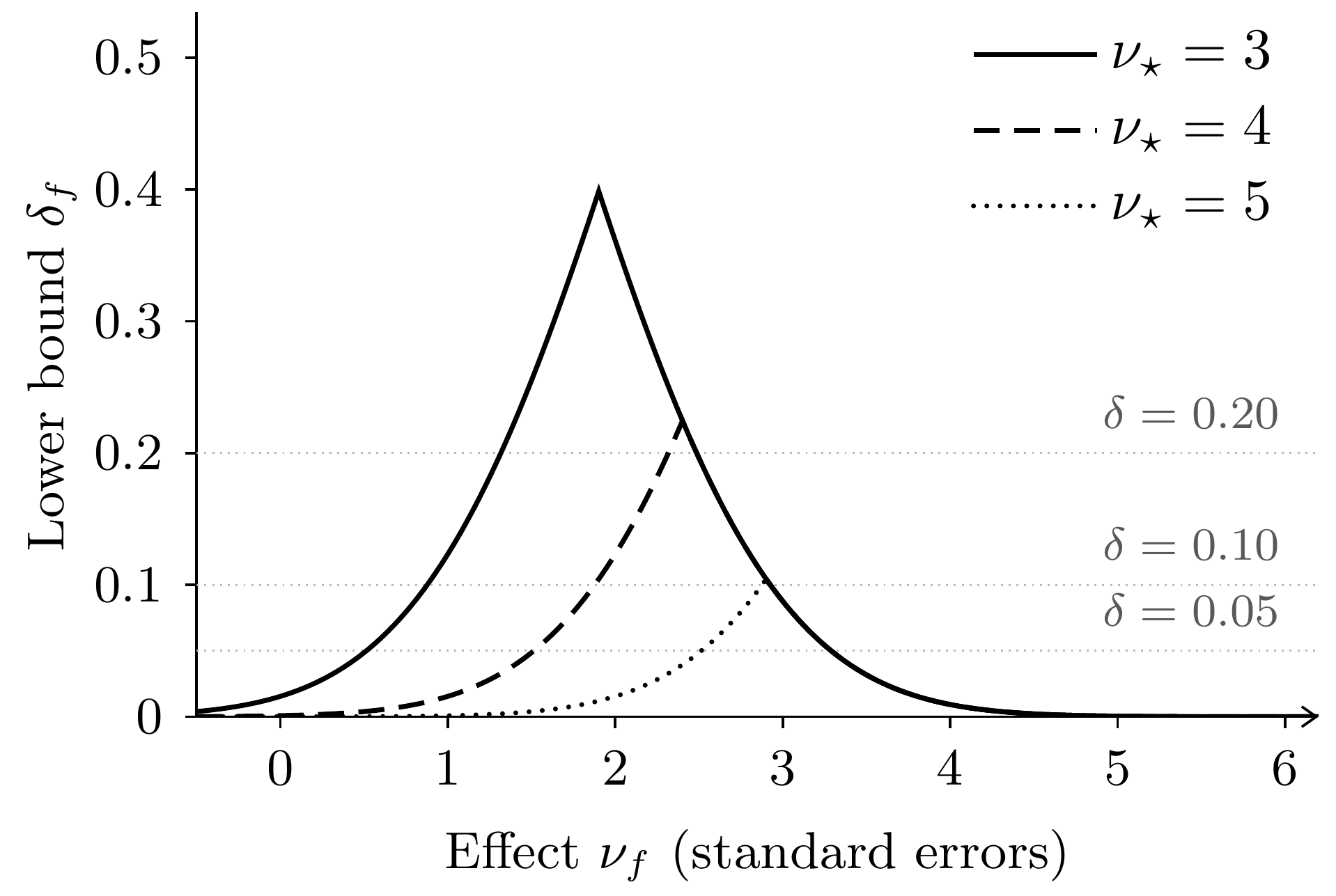}
\caption{\textit{Shared near-ties in the Gaussian model}. The bound $\delta_f$ in \cref{thm:shared}, with $\alpha=0.05$, $\beta=0.20$, and $\nu_\star=3,4,5$ (solid, long-dashed, dotted). Horizontal lines mark $\delta=0.05,0.10,0.20$ and determine the shared near-tie intervals in \cref{ex:fixed-population}. The curves coincide in the right tail.}
\label{fig:shared}
\end{figure}

The bound locates near-ties shared by all selectors satisfying \cref{ass:discrimination}: for $\delta\in(0,1/2]$, the condition $\delta_f\geq\delta$ is equivalent to $\nu_f$ lying in the effect interval $[\nu_\star-z_\beta-z_\delta,\;z_\alpha+z_\delta]$. For fixed $\alpha$ and $\beta$, the interval is empty when $\nu_\star>z_\alpha+z_\beta+2z_\delta$ and otherwise widens as $\nu_\star$ decreases. Thus reliable detection of a weaker reference signal forces uncertainty over a wider range of actual effects. \Cref{fig:shared} illustrates this change. The following example quantifies the effect on maximum attainable $\Phi$ for a fixed population.

\begin{example}[Maximum stability in a fixed population]\label[example]{ex:fixed-population}
\normalfont
We hold the population fixed and compare the three reference effects $\nu_\star=3,4,5$ in \cref{fig:shared}. Take $d=1000$, with $950$ zero effects and $50$ effects $\nu_f=1+5j/49$, $j=0,\dots,49$. Set $\alpha=0.05$ and $\beta=0.20$, requiring each feature to be selected with probability at most $5\%$ under its null reference and at least $80\%$ under its signal reference.
\Cref{tab:fixed-population} reports the maximum stability over selectors satisfying these requirements for every feature, alongside shared near-tie intervals and feature counts.
Requiring $80\%$ power at a reference effect of $3$ rather than $5$ lowers the maximum stability from $0.9690$ to $0.6504$ for the same population. These maximum values use the separate lower and upper bounds on $\theta_f$ in \cref{thm:testing}; the symmetric bound, \cref{eq:testing-stability}, maximized over $\bar\theta$ gives the looser bounds $0.927$, $0.988$, and $0.996$.

\begin{center}
\begin{table}[htbp]
\centering
\begin{tabular}{@{}lccccccc@{}}
\toprule
& \multicolumn{2}{c}{$\delta=0.05$} & \multicolumn{2}{c}{$\delta=0.10$} & \multicolumn{2}{c}{$\delta=0.20$} & \\
\cmidrule(lr){2-3}\cmidrule(lr){4-5}\cmidrule(lr){6-7}
$\nu_\star$ & Interval & Count & Interval & Count & Interval & Count & Maximum stability\\
\midrule
$3$ & $[0.514,3.290]$ & $23$ & $[0.877,2.926]$ & $19$ & $[1.317,2.486]$ & $11$ & $0.6504$\\
$4$ & $[1.514,3.290]$ & $17$ & $[1.877,2.926]$ & $10$ & $[2.317,2.486]$ & $2$ & $0.9174$\\
$5$ & $[2.514,3.290]$ & $8$ & $[2.877,2.926]$ & $0$ & $\varnothing$ & $0$ & $0.9690$\\
\bottomrule
\end{tabular}
\caption{\textit{Shared near-ties and maximum attainable stability}. Intervals of effects $\nu_f$ with $\delta_f\geq\delta$ in \cref{ex:fixed-population}, and the number of features in each interval (Count). Maximum stability is over selectors satisfying \cref{ass:discrimination} for every feature.}
\label{tab:fixed-population}
\end{table}
\end{center}

\end{example}

In this example, the $950$ null features account for most of the drop in stability. Uncertainty in selecting null features persists as the sample size grows when the selector must retain power against local alternatives of order $n^{-1/2}$. With $\nu_\star$, $\alpha$, and $\beta$ fixed, the type I error and power requirements keep the probabilities of selecting null features on a fresh dataset bounded away from zero and one. A nonvanishing proportion of such null features therefore keeps $\Phi_n$ bounded away from one. This parallels the tension between model selection consistency and local power \citep{potscher2009distribution}. A formal statement and proof are given in \cref{prop:detection-scale}.

\section{Stability guarantees for bagged feature selection}\label{sec:stability_ss}

The preceding results show that discrimination requirements can make some selections unstable across datasets. For bagged selectors, we give a finite-sample lower bound on stability that applies to any base selector, accounting for variability across datasets and finite resampling. 
We show that the exponential order of this bound is sharp. 
We then give conditions for asymptotic stability and show how the same analysis localizes the uncertainty that persists.
Proofs are in \cref{app:proofs}.

\subsection{Stability guarantees and sharpness}\label{sec:guarantee}

We begin by controlling fluctuations of $\hat\pi_f$ around the marginal selection probability $\mu_f$ under the following independence conditions.

\begin{assumption}[Independent observations and subsampling]\label{ass:bagging}
\leavevmode
\begin{enumerate}[label=\textup{(\roman*)}]
\item The observations $\bm Z_1,\dots,\bm Z_n$ are independent.
\item The design $Q_n$ is fixed independently of the data.
\item The base selector uses only its supplied subsample and internal randomness.
\item The pairs $(R_b,\xi_b)$ are i.i.d.\ and independent of the data. Within each pair, $R_b\sim Q_n$ is independent of $\xi_b$.
\end{enumerate}
\end{assumption}

The conditions cover common designs, including SRS, Bernoulli subsampling, and stratified subsampling with strata fixed independently of the data. The following lemma bounds deviations of the estimated conditional selection probability $\hat\pi_f$ from the marginal selection probability $\mu_f$.

\begin{lemma}[Concentration of estimated conditional selection probabilities]\label[lemma]{lem:concentration}
Under \cref{ass:bagging}, for every feature $f$, every $t>0$, and either sign,
\begin{align}\label{eq:selection-concentration}
  \Pr\big\{\pm(\hat\pi_f-\mu_f)\geq t\big\}
  &\leq\exp\Big\{-\frac{2t^2}{p+1/B}\Big\}.
\end{align}
\end{lemma}

For a given deviation $t$, the concentration bound depends only on the resampling design through the largest observation inclusion probability $p$ and the number of resamples $B$.
It does not depend on the base selector, the data-generating distribution, or the number of features.
The bound reflects two sources of variability: the term $p$ controls variation across datasets, and $1/B$ accounts for variation from finite resampling.
Applied at the reference distributions, this bound also gives sufficient conditions for the bagged selector to satisfy \cref{ass:discrimination}; see \cref{prop:bagged-discrimination}.

The bound has the quadratic exponential form of Hoeffding's inequality \citep{hoeffding1963}, with $1/(p+1/B)$ playing the role of an effective sample size. Under SRS with i.i.d.\ observations and an order-invariant base selector, i.e., one whose output is unchanged when subsample observations are reordered, $\pi_f$ is a bounded U-statistic. As $B\to\infty$, the bound recovers Hoeffding's classical exponential order for U-statistics. Applying this concentration bound to the thresholded decisions yields the following lower bound on stability.

\begin{theorem}[Stability lower bound for the bagged selector]\label{thm:explicit}
Under \cref{ass:bagging}, suppose $\bar\theta^{\mathrm{bag}}\in(0,1)$. For each feature $f$, let $\Delta_f=|\mu_f-\tau|$ denote the distance of its marginal selection probability from the threshold. Then
\begin{align}\label{eq:explicit-var}
  \Phi^{\mathrm{bag}}
  &\geq
  1-\frac{\frac1d\sum_{f=1}^d
  \exp\{-2\Delta_f^2/(p+1/B)\}}
  {\bar\theta^{\mathrm{bag}}(1-\bar\theta^{\mathrm{bag}})}.
\end{align}
\end{theorem}

\cref{thm:explicit} compares each gap $\Delta_f$ with the fluctuation scale $\sqrt{p+1/B}$. A large gap relative to this scale makes threshold crossings rare and gives an exponentially small uncertainty term. For sparse selection, uncertainty must also be small relative to the expected proportion of selected features. The following theorem establishes that, for fixed $\tau$ and $\Delta$, the exponential order in \cref{thm:explicit} is optimal in the worst case.

\begin{theorem}[Sharpness in exponential order]\label{thm:optimality}
Fix $\tau\in(0,1)$ and $0<\Delta<\min\{\tau,1-\tau\}$.
There are constants $c,C>0$ depending only on $\tau$ and $\Delta$ such that,
for every $n\geq2$, $B\geq1$, even $d\geq2$, and prescribed upper bound
$p\in[1/n,1]$ on the largest observation inclusion probability, there exist
a data distribution, an SRS design, and a base selector for which
\cref{ass:bagging} holds and
\begin{align}\label{eq:finite-optimality}
 \Phi^{\mathrm{bag}}
 &\leq1-c\exp\!\left\{-\frac{C\Delta^2}{p+1/B}\right\}.
\end{align}
The design's largest observation inclusion probability lies in $[p/2,p]$,
every feature has gap $\Delta_f=\Delta$, and $c\leq\bar\theta^{\mathrm{bag}}\leq1-c$.
\end{theorem}

The construction uses Gaussian mean thresholding under SRS. In the model of \cref{sec:shared}, take $\bm Z_i\overset{\mathrm{iid}}{\sim}\mathcal N_d(\bm b,\bm I_d)$ and draw size-$m$ subsamples, so $p=m/n$. On each subsample $A$, the base selector retains a feature exactly when its subsample mean is nonnegative, $\hat S(\bm Z_A)=\{f:\sum_{i\in A}Z_{if}\geq0\}$.
To place the marginal selection probabilities on opposite sides of the bagging threshold, take an even number $d$ of features and choose $b_f=m^{-1/2}\Phi_{\mathrm{std}}^{-1}(\tau-\Delta)$ for half the features and $b_f=m^{-1/2}\Phi_{\mathrm{std}}^{-1}(\tau+\Delta)$ for the rest. Then $\mu_f=\Phi_{\mathrm{std}}(\sqrt m\,b_f)=\tau\pm\Delta$, so every feature has gap $\Delta$. The bagged decision can still vary when dataset and subsample fluctuations move $\hat\pi_f$ across $\tau$.
This base selector is deterministic and order-invariant.

For fixed $\tau$ and $\Delta$, the construction shows that a uniform guarantee of $\Phi^{\mathrm{bag}}\to1$ under \cref{ass:bagging} requires $p\to0$ and $B\to\infty$. Under SRS, taking $B$ of order $n/m$ is enough to reach an exponent of order $\Delta^2 n/m$. For $\tau=0.6$ and gaps equal to $\Delta\in\{0.1,0.2,0.3\}$, the boundary of the pairs $(p,B)$ for which \cref{thm:explicit} with $\bar\theta^{\mathrm{bag}}=1/2$ gives $\Phi^{\mathrm{bag}}\geq0.9$ and the boundary of those for which the construction has $\Phi^{\mathrm{bag}}<0.9$ as $n\to\infty$ differ by a factor of $2$ to $3$ in $B$ and $3$ to $4$ in $p$ (\cref{fig:phase_diagram}).

\subsection{Asymptotic stability and uncertainty localization}\label{sec:route1}

Separation from the threshold determines whether concentration yields reproducible decisions. We give conditions for these featurewise guarantees to yield asymptotic stability.

\begin{cor}[Asymptotic stability]\label[cor]{cor:route1}
Fix $\tau\in(0,1)$. Consider a sequence of problems satisfying \cref{ass:bagging}, with $d=d_n$, $p=p_n$, and $B=B_n$.
Write $\Delta_f^{(n)}=|\mu_f^{(n)}-\tau|$ for
$f=1,\ldots,d_n$.
For a positive sequence $\Delta_n$, define
\begin{align*}
 s_n&=\#\{f:\mu_f^{(n)}>\tau\},\qquad
 r_n=\#\{f:\Delta_f^{(n)}<\Delta_n\}.
\end{align*}
Then $\Phi_n^{\mathrm{bag}}\to1$ if either of the following conditions holds:
\begin{enumerate}[label=\textup{(\roman*)}]
\item $r_n=o(d_n)$, $s_n/d_n$ stays bounded away from zero and one, and $\Delta_n^2/(p_n+1/B_n)\to\infty$;
\item $s_n>0$, $s_n/d_n\to0$, $r_n=o(s_n)$, and
\begin{align}\label{eq:sparse-separation}
 \frac{2\Delta_n^2}{p_n+1/B_n}-\log(d_n/s_n)&\longrightarrow\infty.
\end{align}
\end{enumerate}
\end{cor}

Part~\textup{(i)} of \cref{cor:route1} covers non-sparse selection, i.e., the expected proportion of selected features stays bounded away from zero and one. The normalization in $\Phi$ is then bounded away from zero, so stability follows when only a vanishing fraction of features lies near the threshold and the remaining gaps dominate the fluctuation scale. Controlling the proportion of features near the threshold also gives rates of convergence to stability; see \cref{prop:gap-distribution}.

Part~\textup{(ii)} covers sparse selection, i.e., the expected proportion of selected features tends to zero, and requires stronger conditions. Total selection uncertainty must now be negligible relative to the expected number of selected features. The condition $r_n=o(s_n)$ controls the number of features near the threshold on this scale. The additional $\log(d_n/s_n)$ term ensures that the probabilities of crossing the threshold, summed over the remaining features, are also negligible relative to $s_n$. The conditions in both parts imply $p_n\to0$ and $B_n\to\infty$, with $p_n=m_n/n$ under SRS.

Even as stability approaches one, a vanishing fraction of features may remain near-ties. A selector's binary output alone does not reveal whether a feature is a near-tie, since near-ties are defined by selection probabilities across datasets. Bagging provides the observable estimates $\hat\pi_f$; concentration both localizes near-ties in a band around $\tau$ and quantifies the rate at which its width shrinks.

\begin{cor}[Uncertainty band for bagged selection]\label[cor]{cor:uncertainty-band}
Under \cref{ass:bagging}, fix $\delta\in(0,1/2]$ and $\eta\in(0,1)$. Let $\mathcal N_\delta$ be the set of $\delta$-near-ties for the bagged selector, and define
\begin{align*}
 \omega(\delta,\eta)&=\sqrt{\frac{p+1/B}{2}}
 \left\{\sqrt{\log(1/\delta)}+\sqrt{\log(2/\eta)}\right\}.
\end{align*}
For every $f\in\mathcal N_\delta$,
\begin{align}\label{eq:uncertainty-localization}
 \Pr\big\{|\hat\pi_f-\tau|\leq\omega(\delta,\eta)\big\}\geq1-\eta.
\end{align}
\end{cor}

\begin{figure}
\hypersetup{linkcolor=black,citecolor=black,urlcolor=black}
\centering
\includegraphics[width=.96\textwidth]{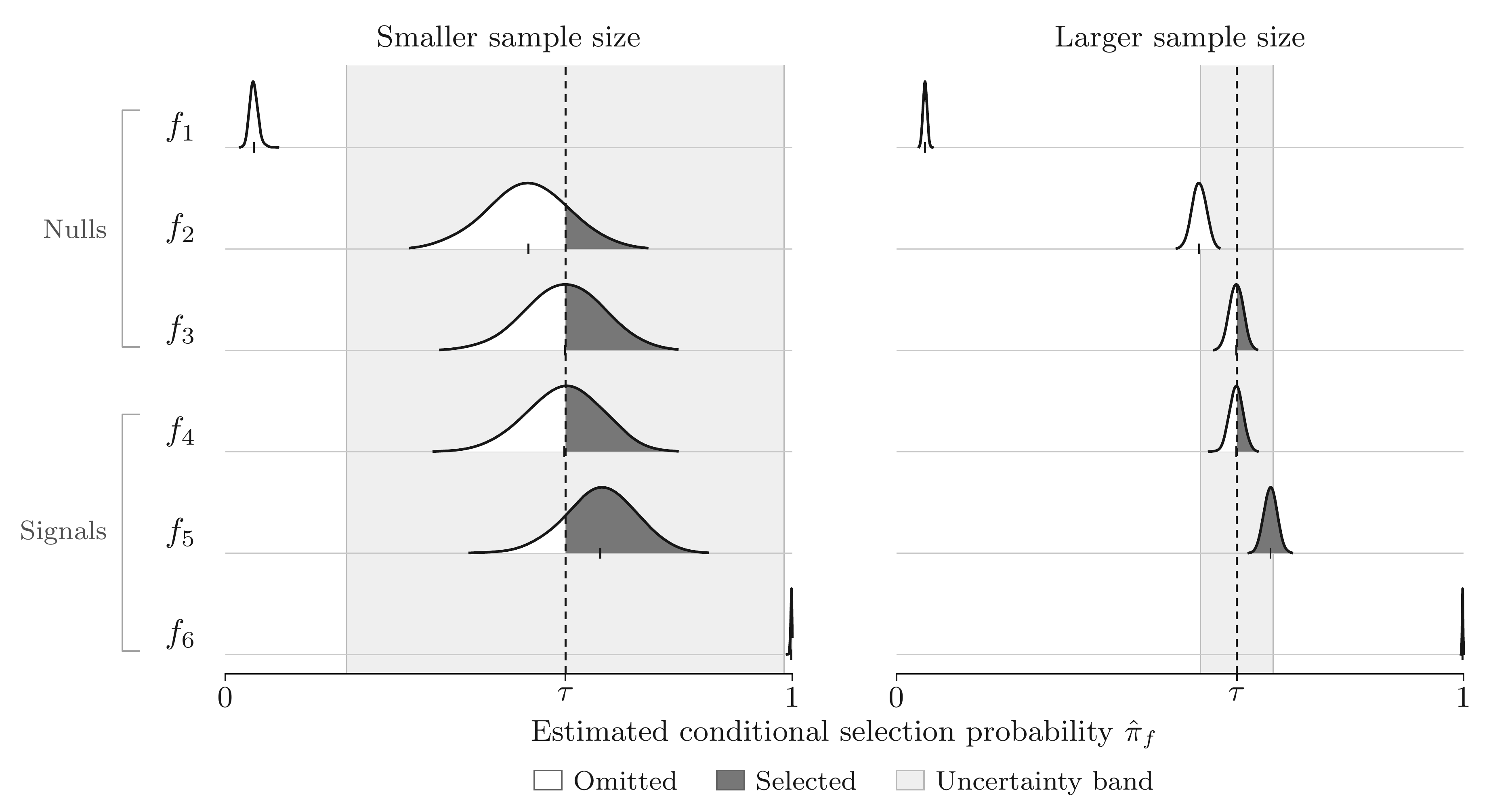}
\caption{\textit{Stable and uncertain decisions in bagged selection}.
Each curve shows how $\hat\pi_f$, the fraction of subsamples on which marginal screening selects feature $f$, varies across independent datasets from a six-feature regression.
Both panels use subsamples of the same size; each dataset at left consists of the first $2{,}400$ of the $120{,}000$ observations of a dataset at right.
Short ticks mark estimates of the marginal selection probabilities $\mu_f$.
The dashed line marks the selection threshold $\tau$. Dark gray denotes selection ($\hat\pi_f\geq\tau$) and white denotes omission.
We flag a feature as uncertain when $\hat\pi_f$ falls in the light gray band from \cref{cor:uncertainty-band}.
In both panels, $f_1$ is always omitted and $f_6$ is always selected in the simulation.
With the larger datasets, $f_2$ is omitted and $f_5$ is selected on every simulated dataset. More than half of the estimates for $f_2$ fall below the band and some for $f_5$ fall above it.
The null $f_3$, which is correlated with $f_6$, and the signal $f_4$ are each selected on about half of the datasets in both panels.
See \cref{app:fig2_details} for simulation details.}
\label{fig:contribution_nearties}
\end{figure}

We flag feature $f$ as \textit{uncertain} when $\lvert\hat\pi_f-\tau\rvert\leq\omega(\delta,\eta)$, as shown in \cref{fig:contribution_nearties}. Here $\delta$ specifies the near-tie level, and $1-\eta$ is a lower bound on the coverage probability for each such feature. For fixed $\delta$ and $\eta$, the band has width proportional to $\sqrt{p+1/B}$, with $p=m/n$ under SRS. As $p\to0$ and $B\to\infty$, the band narrows around the decision threshold and can still contain features with uncertain binary decisions. A feature with a sufficiently large gap is flagged with probability at most $\eta$, as shown in \cref{app:route-proofs}. Notably, these guarantees are informative only when $p+1/B$ is sufficiently small. With $\delta=0.1$ and $\eta=0.05$, for example, the band has half-width at least $0.6$ whenever $p+1/B\geq0.061$, and thus covers all of $[0,1]$ when $\tau=0.6$. With half-samples, $B=100$, and $\tau=0.6$, every term in \cref{eq:explicit-var} is at least $e^{-2(0.6)^2/0.51}\approx0.24$, so the lower bound in \cref{thm:explicit} is at most $0.03$. The guarantees are therefore informative when $n/m$ is large, as in the right panel of \cref{fig:contribution_nearties}, where $n/m=2{,}000$.

If the bagged selector satisfies \cref{ass:discrimination}, every feature with $\delta_f\geq\delta$ is a shared $\delta$-near-tie by \cref{thm:testing}. For each such feature $f$, the uncertainty band contains $\hat\pi_f$ with probability at least $1-\eta$ by \cref{cor:uncertainty-band}.
For fixed $\delta>0$, these features have gaps of order $O(\sqrt{p_n+1/B_n})$. Under the conditions of \cref{cor:route1}, they are eventually counted by $r_n$, so their number is $o(d_n)$ in part \textup{(i)} or $o(s_n)$ in part \textup{(ii)}. The proof is given in \cref{app:route-proofs}.

\section{Simulations and applications}\label{sec:sim-app}

We illustrate the results of \cref{sec:impossibility,sec:stability_ss} with simulations (\cref{sec:simulations}) and an application to a yeast cross (\cref{sec:yeast}). Stability is measured across independent datasets in the simulations and across disjoint datasets in the application. Additional simulation results and a tumor protein application are in \cref{app:simulations,app:applications}.

\subsection{Simulations}\label{sec:simulations}

We present results from linear regression simulations with four feature designs and three base selectors. Each base selector is compared with its bagged version.

\textit{Setup.}
Data are simulated from a linear regression model with normal residuals:
\begin{align*}
    Y_i &= \bm{X}_i^\mathtt{T}\bm{\beta}^* + \epsilon_i,
        \quad
        \epsilon_i\sim \mathcal{N}(0,\sigma^2),
\end{align*}
for $i\in\{1,\ldots,n\}$, with $n=250$ observations and $d=200$ features. The coefficient vector $\bm{\beta}^*$ has $10$ nonzero entries $\beta^*_j\sim\mathrm{Uniform}([-1,-0.5]\cup[0.5,1])$ located at randomly chosen coordinates $j\in\{1,\dots,d\}$, and the remaining $d-10$ entries are set to $0$. As in \cref{fig:intro_instability}, $\bm{\beta}^*$ is drawn once and held fixed, so that all datasets of a design come from the same population, and the four designs share the same $\bm{\beta}^*$. We simulate features from the following designs:
\begin{itemize}
\item \textit{Independent}: $\bm{X}_i\sim \mathcal{N}(\bm{0},\Sigma)$ with $\Sigma=\bm{I}_d$, where $\bm{I}_d$ is the $d\times d$ identity matrix.

\item \textit{Toeplitz}: $\bm{X}_i\sim\mathcal{N}(\bm{0},\Sigma)$ where $\Sigma_{jk}=\rho^{\lvert j-k\rvert}$. We consider two cases: $\rho=0.5$ and $\rho=0.8$.

\item \textit{Yeast genotypes}: $n$ distinct segregants are drawn uniformly at random from the $98{,}390$ segregants of the yeast cross of \cref{sec:yeast}, and $\bm{X}_i$ contains the genotypes of segregant $i$ at $d=200$ loci, drawn uniformly at random once from the $571$ loci and standardized over all segregants. Here $\Sigma$ is the correlation matrix of these loci over all segregants.
\end{itemize}

In each design, $\sigma^2$ is chosen to satisfy a population signal-to-noise ratio (SNR) of $2$, defined by $\mathrm{SNR}=\bm{\beta}^{*\mathtt{T}}\Sigma\bm{\beta}^*/\sigma^2$. We perform experiments with the Lasso, the elastic net, and random forest importance as base selectors, implemented as in \cref{app:fig1_details}. For the Lasso and the elastic net, the features are standardized and the response is centered within every sample supplied to the selector. Each base selector is applied once to the full dataset and bagged by \cref{alg:ss} with $B=100$ SRS subsamples of size $m=n/2$ and threshold $\tau=0.6$. Each experiment consists of $M=100$ independent datasets from the same population.

\textit{Results}. We quantify performance in terms of stability, the true positive rate (TPR), and the empirical false discovery rate (FDR). Stability is the finite-replication estimate $\widehat\Phi$ of $\Phi$ over the $M$ datasets (\cref{app:fig1_details}), with jackknife standard errors over datasets. The TPR is the average proportion of the $10$ signal features that are selected, and the empirical FDR is the average proportion of null features among the selected features, taken to be $0$ for an empty selection.

\begin{table}[htb]
\hypersetup{linkcolor=black,citecolor=black,urlcolor=black}
\centering
\begin{tabular}{lcccc}
\toprule
 & \multicolumn{2}{c}{Base} & \multicolumn{2}{c}{Bagged} \\
\cmidrule(lr){2-3}\cmidrule(lr){4-5}
Selector & Stability & FDR / TPR & Stability & FDR / TPR \\
\midrule
\multicolumn{5}{l}{\textit{Independent}} \\
Lasso & $0.24$ ($0.007$) & $0.70$ / $1.00$ & $\mathbf{0.78}$ ($0.012$) & $0.19$ / $1.00$ \\
Elastic net & $0.14$ ($0.004$) & $0.81$ / $1.00$ & $\mathbf{0.55}$ ($0.010$) & $0.41$ / $1.00$ \\
Random forest & $0.24$ ($0.006$) & $0.71$ / $0.96$ & $\mathbf{0.69}$ ($0.015$) & $0.21$ / $0.89$ \\
\midrule
\multicolumn{5}{l}{\textit{Toeplitz ($\rho=0.5$)}} \\
Lasso & $0.24$ ($0.008$) & $0.71$ / $1.00$ & $\mathbf{0.73}$ ($0.011$) & $0.24$ / $1.00$ \\
Elastic net & $0.15$ ($0.005$) & $0.81$ / $1.00$ & $\mathbf{0.51}$ ($0.008$) & $0.48$ / $1.00$ \\
Random forest & $0.27$ ($0.007$) & $0.73$ / $0.95$ & $\mathbf{0.57}$ ($0.011$) & $0.37$ / $0.87$ \\
\midrule
\multicolumn{5}{l}{\textit{Toeplitz ($\rho=0.8$)}} \\
Lasso & $0.25$ ($0.008$) & $0.71$ / $0.99$ & $\mathbf{0.65}$ ($0.010$) & $0.32$ / $0.96$ \\
Elastic net & $0.21$ ($0.007$) & $0.81$ / $1.00$ & $\mathbf{0.49}$ ($0.008$) & $0.58$ / $0.98$ \\
Random forest & $0.38$ ($0.009$) & $0.79$ / $0.91$ & $\mathbf{0.49}$ ($0.008$) & $0.62$ / $0.80$ \\
\midrule
\multicolumn{5}{l}{\textit{Yeast genotypes}} \\
Lasso & $0.25$ ($0.007$) & $0.71$ / $1.00$ & $\mathbf{0.74}$ ($0.012$) & $0.23$ / $1.00$ \\
Elastic net & $0.17$ ($0.005$) & $0.81$ / $1.00$ & $\mathbf{0.52}$ ($0.009$) & $0.50$ / $1.00$ \\
Random forest & $0.35$ ($0.008$) & $0.69$ / $0.98$ & $\mathbf{0.63}$ ($0.010$) & $0.40$ / $0.92$ \\
\bottomrule
\end{tabular}
\caption{\textit{Base and bagged selectors}. Stability and empirical FDR / TPR in each design for each base selector, fitted once on the full data (Base) and bagged with $m=n/2$ (Bagged). Standard errors of the stability are in parentheses, and those of the FDR and TPR are at most $0.02$. Bold marks the higher stability.}
\label{tab:regression_table}
\end{table}

\begin{figure}
\hypersetup{linkcolor=black,citecolor=black,urlcolor=black}
\includegraphics[width=\textwidth]{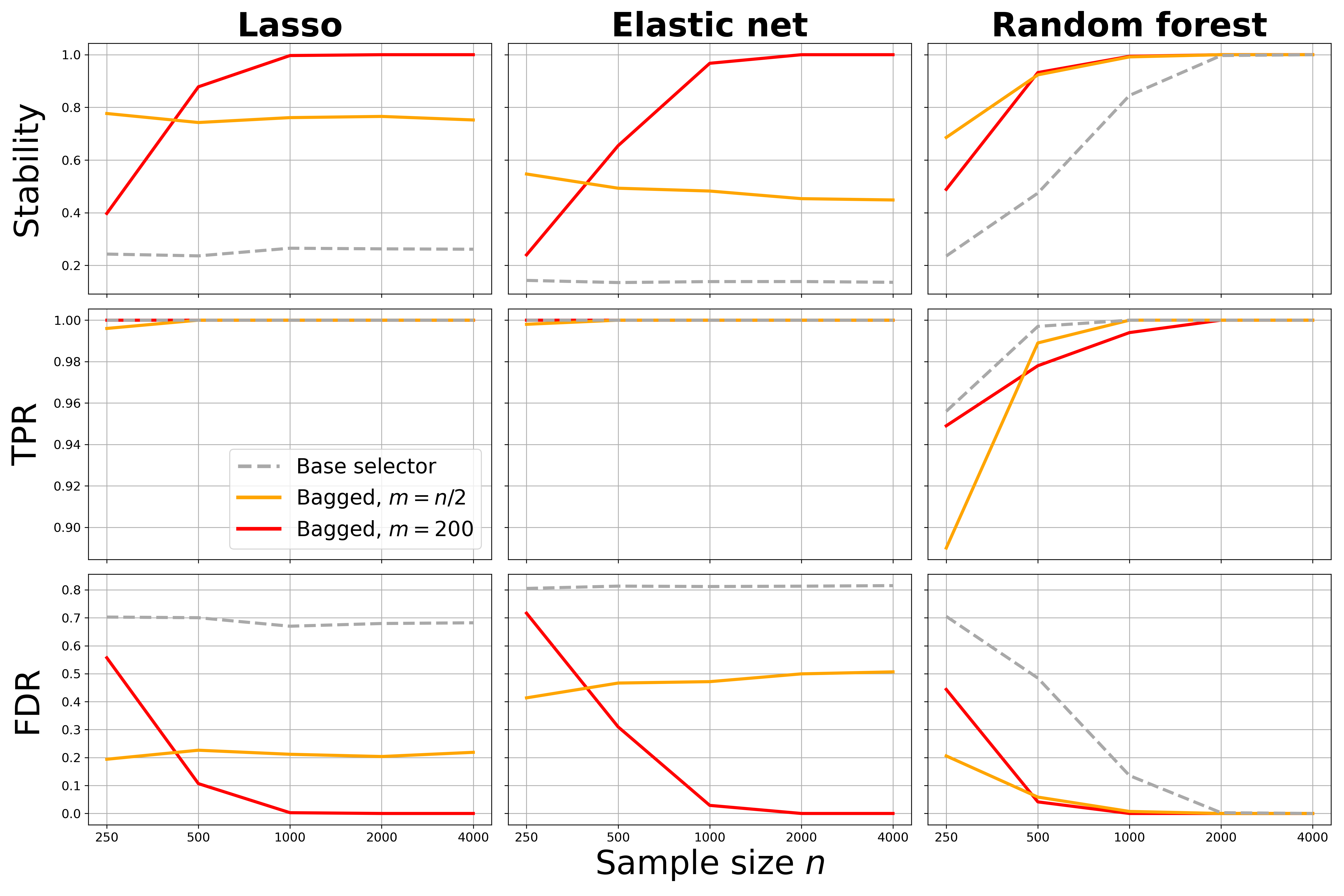}%
\caption{\textit{Bagging with a fixed subsample size}. Stability (top), TPR (middle), and empirical FDR (bottom) against the sample size $n$ in the independent design. Each column shows one base selector, fitted once on the full data (dashed) and bagged with $m=n/2$ and with $m=200$ (solid). The horizontal axis is on a log scale. Standard errors are at most $0.02$.}
\label{fig:regression_fixed_m}
\end{figure}

\cref{tab:regression_table} compares each base selector with its bagged version, and \cref{fig:regression_fixed_m} shows bagging with a fixed subsample size as $n$ grows from $250$ to $4000$ in the independent design. The remaining results are in \cref{app:simulations} of the Supplementary Material. \cref{app:implementation} compares six methods that target an FDR, \cref{app:sensitivity} varies the number of resamples and the subsampling fraction, \cref{app:other-randomness-sims} measures stability under reruns and the deletion of one observation, \cref{app:graded} uses signals of graded strength and Gaussian mean thresholding, and \cref{app:other-settings} reports results for Student's $t$ residuals and $d=1000$.

In all $12$ comparisons in \cref{tab:regression_table}, bagging increases stability and lowers the empirical FDR. For example, with independent features, bagging the Lasso reduces the average number of false positives from $25.7$ to $2.6$, while the average number of true positives decreases from $10$ to $9.96$. The TPR of the Lasso and the elastic net decreases by at most $0.033$. For the random forest, bagging lowers the empirical FDR by $0.17$ to $0.50$ at the expense of a decrease in TPR of $0.06$ to $0.11$.

With the subsample size fixed at $m=200$, the stability of the bagged selectors rises to nearly $1$ as $n$ grows (\cref{fig:regression_fixed_m}). This is because the marginal selection probabilities $\mu_f$ do not change with $n$ when $m$ is fixed, while the fluctuation scale $\sqrt{p+1/B}$ of \cref{thm:explicit} decreases as $n$ grows. At $n=1000$, the bagged Lasso, elastic net, and random forest have stability $1.00$, $0.97$, and $0.99$, respectively, with TPR at least $0.99$ and empirical FDR at most $0.03$. At $n=2000$ and $4000$, the bagged Lasso and elastic net select exactly the $10$ signal features on every dataset. By contrast, with $m=n/2$, the stability of the bagged Lasso and elastic net stays between $0.74$ and $0.78$ and between $0.44$ and $0.55$, respectively. At $n=250$, where $m=200$ gives $p=0.8$, their stability is higher with $m=n/2$.

\cref{tab:regression_table,fig:regression_fixed_m} and the results in \cref{app:simulations} indicate that bagging makes the selected set substantially more reproducible across a wide range of settings and base selectors. Bagging also lowers the empirical FDR with little loss of TPR for the Lasso and the elastic net in \cref{tab:regression_table}, and its stability rises to nearly $1$ as $n$ grows with the subsample size fixed.

\subsection{Yeast cross}\label{sec:yeast}

We applied the base and bagged selectors of \cref{sec:simulations} to the genotypes of $98{,}390$ segregants of a cross between the yeast strains BY and RM at $d=571$ loci about $20$\,kb apart, from the barcoded bulk quantitative trait locus (QTL) data of \citet{nguyenba2022}. The response is fitness at $30\,^\circ$C, and the goal is to identify the loci most related to it. We hold out $20\%$ of the segregants for prediction and, for each $n=250$, $500$, $1000$, $2000$, and $4000$, partition the remaining $78{,}712$ segregants once into disjoint datasets of size $n$, giving $100$, $100$, $78$, $39$, and $19$ datasets, respectively (at most $100$ of each size). Stability is computed over the datasets of each size, with jackknife standard errors over datasets. Each base selector is bagged with $m=n/2$ and with the fixed subsample size $m=200$, in both cases with $B=100$ and $\tau=0.6$.

To assess predictive performance, we fit three models on the selected loci of each dataset of size $n=4000$: a linear model, a random forest, and gradient boosting. Each model then predicts the responses of the held-out segregants, its mean squared error (MSE) is averaged over the datasets, and the smallest of the three averages is reported. The three models are used so that no selector has an inherent advantage over another. For example, the loci selected by the Lasso may be better suited to a linear model than those selected by the random forest. The same procedure on all $571$ loci serves as a reference. Details of the data and the three models are in \cref{app:yeast}.

\begin{figure}
\hypersetup{linkcolor=black,citecolor=black,urlcolor=black}
\includegraphics[width=\textwidth]{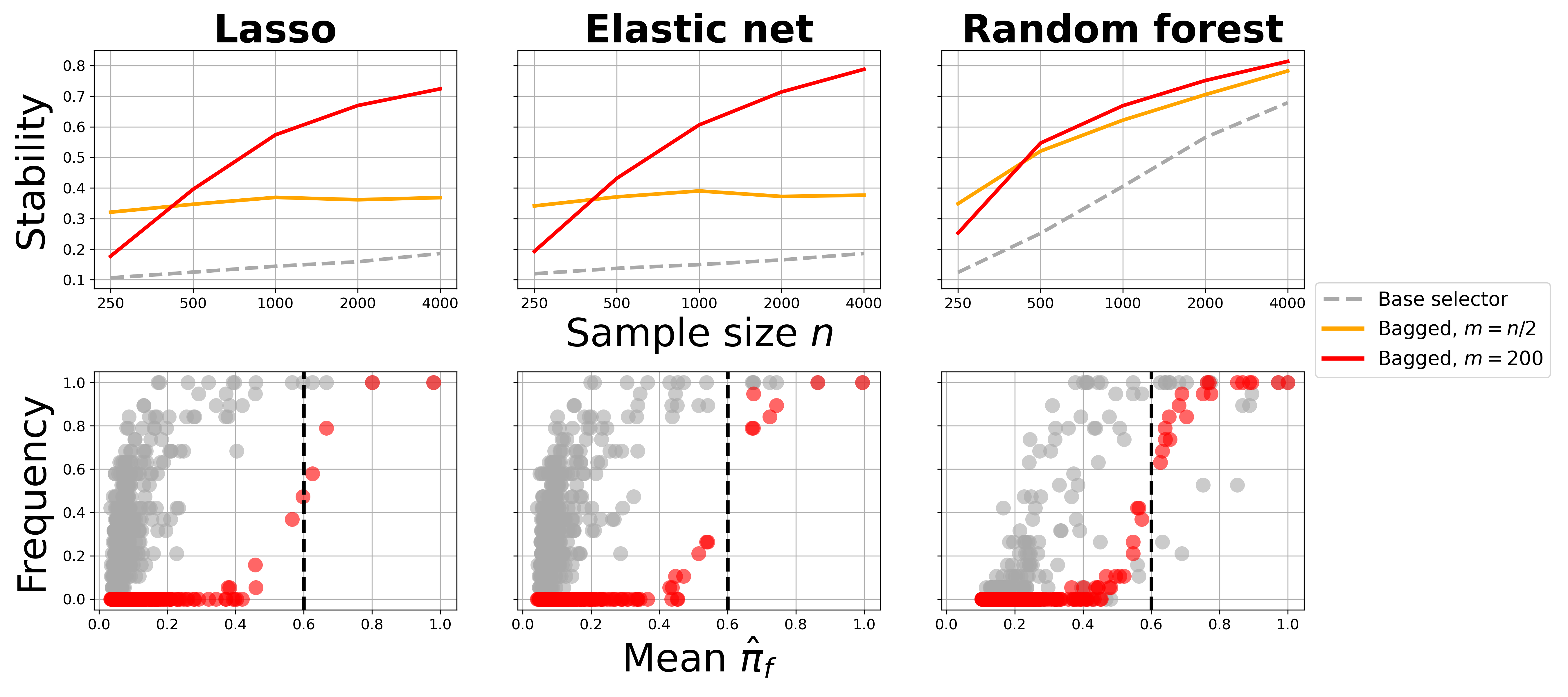}%
\caption{\textit{Yeast cross results}. (\textit{Top}) Stability against the sample size $n$ for each base selector (columns), fitted once on each dataset (dashed) and bagged with $m=n/2$ and $m=200$ (solid), over the disjoint datasets of each size. The horizontal axis is on a log scale. (\textit{Bottom}) Selection frequency of each locus over the datasets of size $n=4000$ for the base selector (gray) and the bagged selector with $m=200$ (red). The horizontal axis is the mean over these datasets of the estimated conditional selection probability $\hat\pi_f$ of the bagged selector with $m=200$. The dashed black line marks $\tau$. Stability standard errors are at most $0.03$.}
\label{fig:bbqtl}
\end{figure}

\cref{fig:bbqtl} shows the results, and \cref{tab:bbqtl_table} gives the number of selected loci and the held-out MSE of each selector. The base Lasso and elastic net have stability between $0.10$ and $0.19$ at every $n$ and select $181$ and $187$ of the $571$ loci, respectively, on average at $n=4000$. Bagging with $m=n/2$ raises their stability to between $0.32$ and $0.40$ and reduces the average number of selected loci to $70$ and $76$, respectively, with held-out MSE within $0.01$ of that of the base selectors and all loci. The base random forest is more stable, and its stability increases from $0.12$ at $n=250$ to $0.68$ at $n=4000$. With $m=200$, stability increases with $n$ as $p=200/n$ decreases, and reaches $0.72$, $0.79$, and $0.81$ for the Lasso, the elastic net, and the random forest, respectively, at $n=4000$. These bagged selectors select $4.5$, $7.3$, and $19.5$ loci on average, respectively, with held-out MSE $0.65$, $0.62$, and $0.58$, compared with $0.49$ for all loci.

In the bottom row of \cref{fig:bbqtl}, the bagged Lasso, elastic net, and random forest with $m=200$ select $8$, $12$, and $27$ loci, respectively, on some datasets of size $n=4000$ but not on others, and every such locus has a mean estimated conditional selection probability $\hat\pi_f$ between $0.36$ and $0.78$ over the $19$ datasets. By contrast, the base Lasso, elastic net, and random forest select $545$, $546$, and $118$ loci, respectively, on some datasets but not on others. This is consistent with \cref{lem:concentration}, by which, with $p+1/B=0.06$, every $0.1$-near-tie has $|\mu_f-\tau|\leq\{(p+1/B)\log(10)/2\}^{1/2}\approx0.26$.

\begin{figure}
\hypersetup{linkcolor=black,citecolor=black,urlcolor=black}
\includegraphics[width=\textwidth]{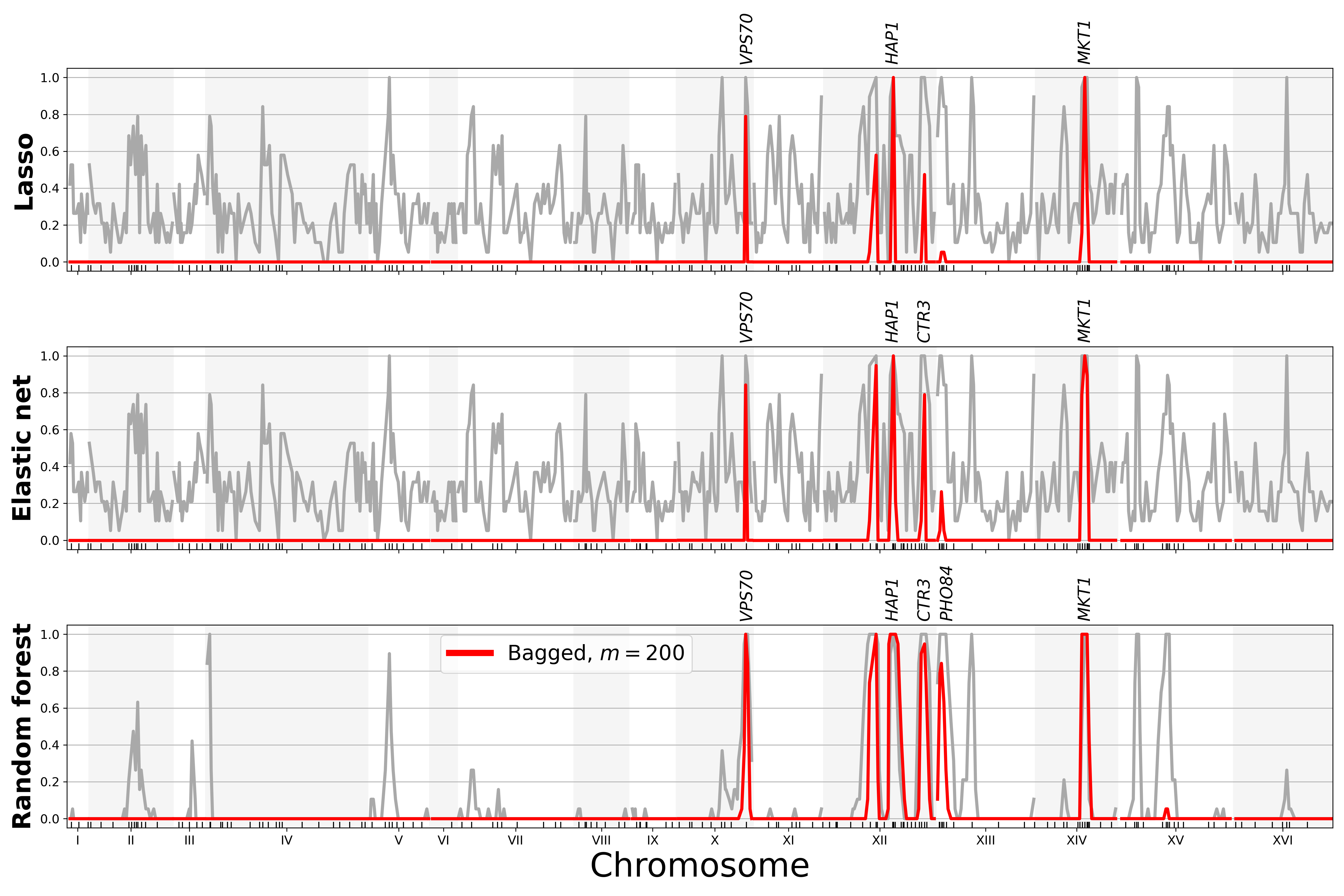}%
\caption{\textit{Selection frequencies along the yeast genome}. As in the bottom row of \cref{fig:bbqtl}, but against the position of each locus along the genome. Each row corresponds to one base selector, and shading separates the chromosomes. Ticks at the bottom mark the lead single-nucleotide polymorphisms (SNPs) of the $159$ additive QTL that \citet{nguyenba2022} mapped at $30\,^\circ$C. A gene name marks a region of \cref{tab:bbqtl_regions} in which the selector of the row names a locus and the credible interval of the highest-ranked QTL matching the region overlaps a single gene.}
\label{fig:bbqtl_genome}
\end{figure}

We say that a bagged selector \textit{names} a locus if the mean of its $\hat\pi_f$ over the datasets of size $n=4000$ is at least $\tau$. The bagged Lasso, elastic net, and random forest with $m=200$ name $4$, $7$, and $19$ loci, respectively. Although it is difficult to know which loci should be selected on real data such as this, the loci named by the bagged selectors with $m=200$ fall near the additive QTL that \citet{nguyenba2022} mapped on all segregants (\cref{fig:bbqtl_genome}). These loci form six regions, and the interval of each region contains the lead SNP of at least one QTL (\cref{tab:bbqtl_regions}). For comparison, the interval between the two neighbors of a locus (or the chromosome end) contains a lead SNP for $47\%$ of all loci, against $100\%$, $100\%$, and $89\%$ of the loci named by the Lasso, the elastic net, and the random forest, respectively. Among the matched QTL are those ranked $1$, $2$, $3$, $5$, and $7$ by absolute effect, whose credible intervals each overlap a single gene, \textit{MKT1}, \textit{HAP1}, \textit{VPS70}, \textit{CTR3}, and \textit{PHO84}, respectively.

\section{Discussion}\label{sec:discussion}

We studied the reproducibility of feature selection across independent datasets from the same population. Our results describe two aspects of selection instability. The first is intrinsic. Each selection decision can be viewed as a test, and featurewise requirements on type I error and power can force some features to be near-ties under every selector that meets them. These are features that are hard to distinguish from both a null and a reference signal. No method meeting these requirements can remove this uncertainty, and requiring the detection of weaker signals can lower the maximum attainable stability. The second concerns how bagging can stabilize selection decisions. Bagging thresholds an average over resamples instead of a single binary decision, and this average concentrates around the marginal selection probability at a rate that depends only on the resampling design. Notably, this holds for any base selector and any data-generating distribution. As a result, decisions on features whose marginal selection probabilities are far from the threshold are reproducible, and the corresponding stability guarantee is sharp in exponential order. The features that remain uncertain lie in a band around the threshold, which flags each of them with high probability from a single dataset. This band narrows as the subsampling fraction decreases and the number of resamples increases, and bagged selection can then become asymptotically reproducible.

Our guarantees for bagging assume independent observations and a resampling design chosen independently of the data. Extending them to time series, spatial data, and other dependent data is an interesting line of future work. Another interesting direction is reproducibility across populations. In practice, findings are often replicated in cohorts that differ from the original one \citep{kraft2009replication}, and it remains to quantify how such differences limit reproducibility. Finally, the uncertainty band suggests reporting the features whose selection is uncertain along with the selected set, similar to the set-valued outputs that stabilize classification and model selection \citep{soloff2024inflated,adrian2024inflated}. Given that our stability guarantees also apply to variants of stability selection that control false positives (\cref{app:ipss}), it would be interesting to develop selectors that report uncertain features with guarantees on false discoveries and reproducibility.

\section*{Data and code availability}\label{sec:data}

All datasets and code from this work are available at \url{https://github.com/qy-sun/feature_selection_reproducibility}. Original datasets can be accessed at the following links: yeast cross (\url{https://zenodo.org/records/15313069}, \url{https://doi.org/10.5061/dryad.1rn8pk0vd}, and Supplementary File 2 of \citealp{nguyenba2022}); tumor protein data (\url{https://gdc.cancer.gov/about-data/publications/panimmune}) and its cell type annotations (\url{https://v26.proteinatlas.org}).

\section*{Disclosure statement}\label{sec:disclosure}

The authors report there are no competing interests to declare.

\bibliographystyle{abbrvnatcap}
\bibliography{refs}

@article{adrian2024inflated,
  author  = {Adrian, Melissa and Soloff, Jake A. and Willett, Rebecca},
  title   = {Stabilizing black-box model selection with the inflated argmax},
  journal = {Transactions on Machine Learning Research},
  year    = {2025}
}

@misc{arcadia2025yeast,
  author       = {{Arcadia Science}},
  title        = {Yeast genotype/phenotype data partitioned into train/validation/test splits from {Ba Nguyen} et al, 2022},
  howpublished = {Zenodo},
  year         = {2025},
  url          = {https://doi.org/10.5281/zenodo.15313069}
}

@article{audibert2007fast,
  author  = {Audibert, Jean-Yves and Tsybakov, Alexandre B.},
  title   = {Fast learning rates for plug-in classifiers},
  journal = {The Annals of Statistics},
  volume  = {35},
  number  = {2},
  pages   = {608--633},
  year    = {2007},
  doi     = {10.1214/009053606000001217}
}

@article{barber2015knockoffs,
  author  = {Barber, Rina Foygel and Cand\`es, Emmanuel J.},
  title   = {Controlling the false discovery rate via knockoffs},
  journal = {The Annals of Statistics},
  volume  = {43},
  number  = {5},
  pages   = {2055--2085},
  year    = {2015},
  doi     = {10.1214/15-AOS1337}
}

@article{benjamini1995,
  author  = {Benjamini, Yoav and Hochberg, Yosef},
  title   = {Controlling the false discovery rate: a practical and powerful approach to multiple testing},
  journal = {Journal of the Royal Statistical Society: Series B (Methodological)},
  volume  = {57},
  number  = {1},
  pages   = {289--300},
  year    = {1995},
  doi     = {10.1111/j.2517-6161.1995.tb02031.x}
}

@article{bousquet2002,
  author  = {Bousquet, Olivier and Elisseeff, Andr\'e},
  title   = {Stability and generalization},
  journal = {Journal of Machine Learning Research},
  volume  = {2},
  pages   = {499--526},
  year    = {2002}
}

@article{breiman2001,
  author  = {Breiman, Leo},
  title   = {Random forests},
  journal = {Machine Learning},
  volume  = {45},
  number  = {1},
  pages   = {5--32},
  year    = {2001},
  doi     = {10.1023/A:1010933404324}
}

@article{pedregosa2011,
  author  = {Pedregosa, Fabian and Varoquaux, Ga{\"e}l and Gramfort, Alexandre and Michel, Vincent and Thirion, Bertrand and Grisel, Olivier and Blondel, Mathieu and Prettenhofer, Peter and Weiss, Ron and Dubourg, Vincent and Vanderplas, Jake and Passos, Alexandre and Cournapeau, David and Brucher, Matthieu and Perrot, Matthieu and Duchesnay, {\'E}douard},
  title   = {Scikit-learn: Machine learning in {P}ython},
  journal = {Journal of Machine Learning Research},
  volume  = {12},
  pages   = {2825--2830},
  year    = {2011}
}

@inproceedings{chen2016xgboost,
  author    = {Chen, Tianqi and Guestrin, Carlos},
  title     = {{XGBoost}: A scalable tree boosting system},
  booktitle = {Proceedings of the 22nd ACM SIGKDD International Conference on Knowledge Discovery and Data Mining},
  pages     = {785--794},
  year      = {2016},
  doi       = {10.1145/2939672.2939785}
}

@article{butucea2018variable,
  author  = {Butucea, Cristina and Ndaoud, Mohamed and Stepanova, Natalia A. and Tsybakov, Alexandre B.},
  title   = {Variable selection with {H}amming loss},
  journal = {The Annals of Statistics},
  volume  = {46},
  number  = {5},
  pages   = {1837--1875},
  year    = {2018},
  doi     = {10.1214/17-AOS1572}
}

@article{candes2018panning,
  author  = {Cand\`es, Emmanuel and Fan, Yingying and Janson, Lucas and Lv, Jinchi},
  title   = {Panning for gold: `model-{X}' knockoffs for high dimensional controlled variable selection},
  journal = {Journal of the Royal Statistical Society: Series B (Statistical Methodology)},
  volume  = {80},
  number  = {3},
  pages   = {551--577},
  year    = {2018},
  doi     = {10.1111/rssb.12265}
}

@article{cohen1992power,
  author  = {Cohen, Jacob},
  title   = {A power primer},
  journal = {Psychological Bulletin},
  volume  = {112},
  number  = {1},
  pages   = {155--159},
  year    = {1992},
  doi     = {10.1037/0033-2909.112.1.155}
}

@article{dong2022,
  author  = {Dong, Jinshuo and Roth, Aaron and Su, Weijie J.},
  title   = {Gaussian differential privacy},
  journal = {Journal of the Royal Statistical Society: Series B (Statistical Methodology)},
  volume  = {84},
  number  = {1},
  pages   = {3--37},
  year    = {2022},
  doi     = {10.1111/rssb.12454}
}

@techreport{dunne2002,
  author      = {Dunne, Kevin and Cunningham, P\'adraig and Azuaje, Francisco},
  title       = {Solutions to instability problems with sequential wrapper-based approaches to feature selection},
  institution = {Trinity College Dublin, Department of Computer Science},
  number      = {TCD-CS-2002-28},
  year        = {2002}
}

@article{dwork2014,
  author  = {Dwork, Cynthia and Roth, Aaron},
  title   = {The algorithmic foundations of differential privacy},
  journal = {Foundations and Trends in Theoretical Computer Science},
  volume  = {9},
  number  = {3--4},
  pages   = {211--487},
  year    = {2014},
  doi     = {10.1561/0400000042}
}

@article{eindor2005,
  author  = {Ein-Dor, Liat and Kela, Itai and Getz, Gad and Givol, David and Domany, Eytan},
  title   = {Outcome signature genes in breast cancer: is there a unique set?},
  journal = {Bioinformatics},
  volume  = {21},
  number  = {2},
  pages   = {171--178},
  year    = {2005},
  doi     = {10.1093/bioinformatics/bth469}
}

@article{fan2008sis,
  author  = {Fan, Jianqing and Lv, Jinchi},
  title   = {Sure independence screening for ultrahigh dimensional feature space},
  journal = {Journal of the Royal Statistical Society: Series B (Statistical Methodology)},
  volume  = {70},
  number  = {5},
  pages   = {849--911},
  year    = {2008},
  doi     = {10.1111/j.1467-9868.2008.00674.x}
}

@article{finner1992,
  author  = {Finner, Helmut},
  title   = {A generalization of {H\"older}'s inequality and some probability inequalities},
  journal = {The Annals of Probability},
  volume  = {20},
  number  = {4},
  pages   = {1893--1901},
  year    = {1992},
  doi     = {10.1214/aop/1176989534}
}

@article{hoadley2018,
  author  = {Hoadley, Katherine A. and Yau, Christina and Hinoue, Toshinori and Wolf, Denise M. and Lazar, Alexander J. and Drill, Esther and others},
  title   = {Cell-of-origin patterns dominate the molecular classification of 10,000 tumors from 33 types of cancer},
  journal = {Cell},
  volume  = {173},
  number  = {2},
  pages   = {291--304.e6},
  year    = {2018},
  doi     = {10.1016/j.cell.2018.03.022}
}

@article{hoeffding1963,
  author  = {Hoeffding, Wassily},
  title   = {Probability inequalities for sums of bounded random variables},
  journal = {Journal of the American Statistical Association},
  volume  = {58},
  number  = {301},
  pages   = {13--30},
  year    = {1963},
  doi     = {10.1080/01621459.1963.10500830}
}

@article{hubbard1994replications,
  author  = {Hubbard, Raymond and Armstrong, J. Scott},
  title   = {Replications and extensions in marketing: rarely published but quite contrary},
  journal = {International Journal of Research in Marketing},
  volume  = {11},
  number  = {3},
  pages   = {233--248},
  year    = {1994},
  doi     = {10.1016/0167-8116(94)90003-5}
}

@article{huggins2023,
  author  = {Huggins, Jonathan H. and Miller, Jeffrey W.},
  title   = {Reproducible model selection using bagged posteriors},
  journal = {Bayesian Analysis},
  volume  = {18},
  number  = {1},
  pages   = {79--104},
  year    = {2023},
  doi     = {10.1214/21-BA1301}
}

@article{karlsson2021,
  author  = {Karlsson, Max and Zhang, Cheng and M\'ear, Loren and Zhong, Wen and Digre, Andreas and Katona, Borbala and others},
  title   = {A single-cell type transcriptomics map of human tissues},
  journal = {Science Advances},
  volume  = {7},
  number  = {31},
  pages   = {eabh2169},
  year    = {2021},
  doi     = {10.1126/sciadv.abh2169}
}

@article{kalousis2007,
  author  = {Kalousis, Alexandros and Prados, Julien and Hilario, Melanie},
  title   = {Stability of feature selection algorithms: a study on high-dimensional spaces},
  journal = {Knowledge and Information Systems},
  volume  = {12},
  number  = {1},
  pages   = {95--116},
  year    = {2007},
  doi     = {10.1007/s10115-006-0040-8}
}

@article{kraft2009replication,
  author  = {Kraft, Peter and Zeggini, Eleftheria and Ioannidis, John P. A.},
  title   = {Replication in genome-wide association studies},
  journal = {Statistical Science},
  volume  = {24},
  number  = {4},
  pages   = {561--573},
  year    = {2009},
  doi     = {10.1214/09-STS290}
}

@inproceedings{kuncheva2007,
  author    = {Kuncheva, Ludmila I.},
  title     = {A stability index for feature selection},
  booktitle = {Proceedings of the 25th IASTED International Multi-Conference: Artificial Intelligence and Applications},
  pages     = {390--395},
  year      = {2007},
  publisher = {ACTA Press}
}

@article{liang2025ranking,
  author  = {Liang, Ruiting and Soloff, Jake A. and Barber, Rina Foygel and Willett, Rebecca},
  title   = {Assumption-free stability for ranking problems},
  journal = {Transactions on Machine Learning Research},
  year    = {2026}
}

@article{marek2022,
  author  = {Marek, Scott and Tervo-Clemmens, Brenden and Calabro, Finnegan J. and Montez, David F. and Kay, Benjamin P. and Hatoum, Alexander S. and others},
  title   = {Reproducible brain-wide association studies require thousands of individuals},
  journal = {Nature},
  volume  = {603},
  number  = {7902},
  pages   = {654--660},
  year    = {2022},
  doi     = {10.1038/s41586-022-04492-9}
}

@article{mclean2016does,
  author  = {McLean, R. David and Pontiff, Jeffrey},
  title   = {Does academic research destroy stock return predictability?},
  journal = {The Journal of Finance},
  volume  = {71},
  number  = {1},
  pages   = {5--32},
  year    = {2016},
  doi     = {10.1111/jofi.12365}
}

@article{meinshausen2010,
  author  = {Meinshausen, Nicolai and B\"uhlmann, Peter},
  title   = {Stability selection},
  journal = {Journal of the Royal Statistical Society: Series B (Statistical Methodology)},
  volume  = {72},
  number  = {4},
  pages   = {417--473},
  year    = {2010},
  doi     = {10.1111/j.1467-9868.2010.00740.x}
}

@article{melikechi2025ipss,
  author  = {Melikechi, Omar and Miller, Jeffrey W.},
  title   = {Integrated path stability selection},
  journal = {Journal of the American Statistical Association},
  volume  = {121},
  number  = {553},
  pages   = {454--464},
  year    = {2026},
  doi     = {10.1080/01621459.2025.2525589}
}

@article{melikechi2025nonparametric,
  author  = {Melikechi, Omar and Dunson, David B. and Miller, Jeffrey W.},
  title   = {Nonparametric {IPSS}: fast, flexible feature selection with false discovery control},
  journal = {Bioinformatics},
  volume  = {41},
  number  = {5},
  pages   = {btaf299},
  year    = {2025},
  doi     = {10.1093/bioinformatics/btaf299}
}

@article{neyman1933,
  author  = {Neyman, Jerzy and Pearson, Egon S.},
  title   = {On the problem of the most efficient tests of statistical hypotheses},
  journal = {Philosophical Transactions of the Royal Society of London. Series A, Containing Papers of a Mathematical or Physical Character},
  volume  = {231},
  pages   = {289--337},
  year    = {1933},
  doi     = {10.1098/rsta.1933.0009}
}

@article{nguyenba2022,
  author  = {Nguyen Ba, Alex N. and Lawrence, Katherine R. and Rego-Costa, Artur and Gopalakrishnan, Shreyas and Temko, Daniel and Michor, Franziska and Desai, Michael M.},
  title   = {Barcoded bulk {QTL} mapping reveals highly polygenic and epistatic architecture of complex traits in yeast},
  journal = {eLife},
  volume  = {11},
  pages   = {e73983},
  year    = {2022},
  doi     = {10.7554/eLife.73983}
}

@article{nogueira2018,
  author  = {Nogueira, Sarah and Sechidis, Konstantinos and Brown, Gavin},
  title   = {On the stability of feature selection algorithms},
  journal = {Journal of Machine Learning Research},
  volume  = {18},
  number  = {174},
  pages   = {1--54},
  year    = {2018}
}

@article{potscher2009distribution,
  author  = {P\"otscher, Benedikt M. and Leeb, Hannes},
  title   = {On the distribution of penalized maximum likelihood estimators: the {LASSO}, {SCAD}, and thresholding},
  journal = {Journal of Multivariate Analysis},
  volume  = {100},
  number  = {9},
  pages   = {2065--2082},
  year    = {2009},
  doi     = {10.1016/j.jmva.2009.06.010}
}

@article{ren2024derandomised,
  author  = {Ren, Zhimei and Barber, Rina Foygel},
  title   = {Derandomised knockoffs: leveraging e-values for false discovery rate control},
  journal = {Journal of the Royal Statistical Society: Series B (Statistical Methodology)},
  volume  = {86},
  number  = {1},
  pages   = {122--154},
  year    = {2024},
  doi     = {10.1093/jrsssb/qkad085}
}

@article{shah2013,
  author  = {Shah, Rajen D. and Samworth, Richard J.},
  title   = {Variable selection with error control: another look at stability selection},
  journal = {Journal of the Royal Statistical Society: Series B (Statistical Methodology)},
  volume  = {75},
  number  = {1},
  pages   = {55--80},
  year    = {2013},
  doi     = {10.1111/j.1467-9868.2011.01034.x}
}

@article{soloff2024bagging,
  author  = {Soloff, Jake A. and Barber, Rina Foygel and Willett, Rebecca},
  title   = {Bagging provides assumption-free stability},
  journal = {Journal of Machine Learning Research},
  volume  = {25},
  number  = {131},
  pages   = {1--35},
  year    = {2024}
}

@inproceedings{soloff2024inflated,
  author    = {Soloff, Jake A. and Barber, Rina Foygel and Willett, Rebecca},
  title     = {Building a stable classifier with the inflated argmax},
  booktitle = {Advances in Neural Information Processing Systems 37 (NeurIPS 2024)},
  pages     = {70349--70380},
  year      = {2024},
  doi       = {10.52202/079017-2248}
}

@article{soloff2024resampling,
  author  = {Soloff, Jake A. and Barber, Rina Foygel and Willett, Rebecca},
  title   = {Stability via resampling: statistical problems beyond the real line},
  journal = {Electronic Journal of Statistics},
  volume  = {20},
  number  = {2},
  pages   = {4179--4207},
  year    = {2026},
  doi     = {10.1214/26-EJS2576}
}

@article{tibshirani1996,
  author  = {Tibshirani, Robert},
  title   = {Regression shrinkage and selection via the lasso},
  journal = {Journal of the Royal Statistical Society: Series B (Methodological)},
  volume  = {58},
  number  = {1},
  pages   = {267--288},
  year    = {1996},
  doi     = {10.1111/j.2517-6161.1996.tb02080.x}
}

@article{thorsson2018,
  author  = {Thorsson, V\'esteinn and Gibbs, David L. and Brown, Scott D. and Wolf, Denise and Bortone, Dante S. and Ou Yang, Tai-Hsien and others},
  title   = {The immune landscape of cancer},
  journal = {Immunity},
  volume  = {48},
  number  = {4},
  pages   = {812--830.e14},
  year    = {2018},
  doi     = {10.1016/j.immuni.2018.03.023}
}

@inproceedings{yu2008,
  author    = {Yu, Lei and Ding, Chris and Loscalzo, Steven},
  title     = {Stable feature selection via dense feature groups},
  booktitle = {Proceedings of the 14th ACM SIGKDD International Conference on Knowledge Discovery and Data Mining},
  pages     = {803--811},
  year      = {2008},
  doi       = {10.1145/1401890.1401986}
}

@article{zou2005elastic,
  author  = {Zou, Hui and Hastie, Trevor},
  title   = {Regularization and variable selection via the elastic net},
  journal = {Journal of the Royal Statistical Society: Series B (Statistical Methodology)},
  volume  = {67},
  number  = {2},
  pages   = {301--320},
  year    = {2005},
  doi     = {10.1111/j.1467-9868.2005.00503.x}
}

\clearpage

\setcounter{page}{1}
\setcounter{section}{0}
\setcounter{table}{0}
\setcounter{figure}{0}
\renewcommand{\theHsection}{SIsection.\arabic{section}}
\renewcommand{\theHtable}{SItable.\arabic{table}}
\renewcommand{\theHfigure}{SIfigure.\arabic{figure}}
\renewcommand{\thepage}{S\arabic{page}}
\renewcommand{\thesection}{S\arabic{section}}
\renewcommand{\thetable}{S\arabic{table}}
\renewcommand{\thefigure}{S\arabic{figure}}
\hypersetup{linkcolor=black,citecolor=black,urlcolor=black}

\begin{center}
{\Large\textbf{{\LARGE S}UPPLEMENTARY MATERIAL}}
\end{center}

We give auxiliary results and proofs for \cref{sec:impossibility,sec:stability_ss} (\cref{app:proofs}), state and prove additional theoretical results (\cref{app:additional-results}), and describe properties of the stability index and its relations to other agreement measures (\cref{app:stability-index}). We also give stability guarantees for variants of stability selection (\cref{app:ipss}) and under other sources of randomness (\cref{app:randomness}). We report additional simulation results (\cref{app:simulations}) and application results (\cref{app:applications}), provide implementation details for \cref{fig:intro_instability,fig:contribution_nearties} (\cref{app:fig_details}), and summarize the main notation (\cref{app:notation}).

\section{Proofs}\label{app:proofs}

We begin with the auxiliary results used below and then give the proofs for \cref{sec:general-bound,sec:shared,sec:guarantee,sec:route1}, in that order. Throughout the supplementary material, we write $V(x)=x(1-x)$.

\subsection{Auxiliary results}\label{app:auxiliary-results}

We give the exponential-moment and relative-entropy bounds used below.

\subsubsection{Exponential-moment bounds}\label{app:mgf}

The following lemma is used to prove
\cref{lem:concentration,thm:optimality} and to obtain
the path bounds in \cref{app:ipss}.

\begin{lemma}\label[lemma]{lem:mgf}
Under \cref{ass:bagging}\textup{(i)--(iii)}, for every feature $f$ and every $\lambda\in\mathbb R$,
\begin{align}\label{eq:conditional-mgf}
 \log\mathbb E e^{\lambda(\pi_f-\mu_f)}&\leq p\lambda^2/8.
\end{align}
Under the full \cref{ass:bagging},
\begin{align}\label{eq:estimated-mgf}
 \log\mathbb E e^{\lambda(\hat\pi_f-\mu_f)}&\leq(p+1/B)\lambda^2/8.
\end{align}
\end{lemma}

\begin{proof}
Write $S_f(\bm Z_A;\xi)=\1\{f\in\hat S(\bm Z_A;\xi)\}$ for the indicator that the base selector selects $f$ from $\bm Z_A$.
Fix $f$ and write $q_R=Q_n(R)$, $h_R=\mathbb E_\xi[S_f(\bm Z_R;\xi)]$, and $\mu_R=\mathbb Eh_R$. Since $R$ and $\xi$ in \cref{eq:pf} are drawn independently of each other and of the data, $\pi_f=\sum_Rq_Rh_R$ and $\mu_f=\sum_Rq_R\mu_R$. Suppose first that $p>0$. For every observation index $i$,
\begin{align*}
 \sum_{R\ni i}\frac{q_R}{p}=\frac{\Pr(i\in R)}p\leq1.
\end{align*}
Each $h_R$ takes values in $[0,1]$ and depends only on $\bm Z_R$. The term for $R=\emptyset$ is constant and vanishes after centering. Thus
\begin{align*}
 \log\mathbb E e^{\lambda(\pi_f-\mu_f)}
 &=\log\mathbb E\prod_{R\ne\emptyset}
       \big(e^{p\lambda(h_R-\mu_R)}\big)^{q_R/p}\\
 &\leq\sum_{R\ne\emptyset}\frac{q_R}{p}
       \log\mathbb E e^{p\lambda(h_R-\mu_R)}\\
 &\leq\sum_{R\ne\emptyset}\frac{q_R}{p}\frac{p^2\lambda^2}{8}
 \leq\frac{p\lambda^2}{8}.
\end{align*}
The first inequality follows from Finner's inequality
\citep{finner1992} with weights $q_R/p$, omitting zero weights.
The second follows from Hoeffding's lemma, and the last uses $\sum_{R\ne\emptyset}q_R\leq1$. If $p=0$, only the empty set can be drawn, so $\pi_f=\mu_f$ almost surely. This proves \cref{eq:conditional-mgf} in both cases.

Under \cref{ass:bagging}\textup{(iv)}, the $B$ selection indicators are independent Bernoulli$(\pi_f)$ variables conditional on $\bm Z_{1:n}$. Therefore
\begin{align*}
 \mathbb E e^{\lambda(\hat\pi_f-\mu_f)}
 &=\mathbb E\!\left[e^{\lambda(\pi_f-\mu_f)}
   \mathbb E\{e^{\lambda(\hat\pi_f-\pi_f)}\mid\bm Z_{1:n}\}\right]\\
 &\leq e^{\lambda^2/(8B)}\mathbb E e^{\lambda(\pi_f-\mu_f)}
 \leq\exp\{(p+1/B)\lambda^2/8\}.
\end{align*}
The first inequality follows from Hoeffding's lemma conditional on the data, and the second follows from \cref{eq:conditional-mgf}. Taking logarithms proves \cref{eq:estimated-mgf}.
\end{proof}

\subsubsection{Relative-entropy bounds}\label{app:entropy-bounds}

The following lemma is used in the proof of \cref{thm:optimality} to obtain lower bounds on threshold-crossing probabilities. We apply it to Gaussian data laws and binomial voting laws. Write $\mathrm{KL}(Q\|P)$ for relative entropy.

\begin{lemma}\label[lemma]{lem:finite-transfer}
Let $P,Q$ be probability measures and $A$ an event. If $Q(A)\geq\gamma>0$,
then
\begin{align}\label{eq:finite-event-transfer}
 P(A)&\geq\exp\!\left\{-\frac{\mathrm{KL}(Q\|P)+\log2}{\gamma}\right\}.
\end{align}
\end{lemma}
\begin{proof}
The result is immediate if $\mathrm{KL}(Q\|P)=\infty$ or $P(A)=1$.
Otherwise, put $q=Q(A)$ and $a=P(A)$, with the convention $0\log0=0$.
Finite relative entropy implies $Q\ll P$, so $q\geq\gamma>0$ gives
$a>0$. Thus $0<a<1$, and
\begin{align*}
 \mathrm{KL}(Q\|P)
 &\geq q\log\frac qa+(1-q)\log\frac{1-q}{1-a}\\
 &\geq q\log(1/a)-\log2\\
 &\geq\gamma\log(1/a)-\log2.
\end{align*}
The first inequality follows from Jensen's inequality for $x\log x$
on $A$ and its complement. The second uses
$q\log q+(1-q)\log(1-q)\geq-\log2$ and $-\log(1-a)\geq0$.
The last uses $q\geq\gamma$. Rearranging proves
\cref{eq:finite-event-transfer}.
\end{proof}

We also use the following bounds in the proof of \cref{thm:optimality}.
Write $\mathrm{kl}(x,y)=x\log(x/y)+(1-x)\log\{(1-x)/(1-y)\}$.
For $0<\ell<u<1$ and $x,y\in[\ell,u]$,
\begin{align}\label{eq:finite-family-kl}
 \mathrm{kl}(x,y)
 &\leq C_{\ell,u}(x-y)^2
 \quad\text{and}\quad
 \frac{\{\Phi_{\mathrm{std}}^{-1}(x)
          -\Phi_{\mathrm{std}}^{-1}(y)\}^2}{2}
 \leq C_{\ell,u}(x-y)^2,
\end{align}
where we may take
\begin{align*}
 C_{\ell,u}
 &=\max\left\{
 \frac1{\ell(1-u)},\,
 \frac12\sup_{t\in[\ell,u]}
 \big[(\Phi_{\mathrm{std}}^{-1})'(t)\big]^2
 \right\}<\infty.
\end{align*}
For the first bound, $\log z\leq z-1$ gives
\begin{align*}
 \mathrm{kl}(x,y)
 &\leq x\left(\frac{x}{y}-1\right)
 +(1-x)\left(\frac{1-x}{1-y}-1\right)\\
 &=\frac{(x-y)^2}{y(1-y)}
 \leq\frac{(x-y)^2}{\ell(1-u)}.
\end{align*}
For the second bound, let $\phi_{\mathrm{std}}$ denote
the standard normal density. The derivative
$(\Phi_{\mathrm{std}}^{-1})'(t)
=1/\phi_{\mathrm{std}}(\Phi_{\mathrm{std}}^{-1}(t))$
is continuous on $[\ell,u]$, and the mean value theorem gives
\begin{align*}
 \big|\Phi_{\mathrm{std}}^{-1}(x)-\Phi_{\mathrm{std}}^{-1}(y)\big|
 &\leq |x-y|\sup_{t\in[\ell,u]}
       (\Phi_{\mathrm{std}}^{-1})'(t).
\end{align*}
Squaring and dividing by two proves the second bound.

\subsection{Proofs for Section~\ref{sec:general-bound}}

We prove \cref{thm:testing}, which gives an upper bound on feature selection stability under \cref{ass:discrimination}. We then prove \cref{cor:necessary-stability}, which gives a necessary condition for stability to approach one in terms of the number of near-ties.

\begin{proof}[\bf Proof of \cref{thm:testing}]
Fix $f\in I$ and let $\psi_f$ be its probability of selection conditional on the data, averaging over the selector's internal randomness. The same function $\psi_f$ is used under $P,Q_{f,0},Q_{f,1}$, and $\theta_f=\mathbb E_P\psi_f$. By \cref{eq:reference-condition}, $\psi_f$ is a level-$\alpha$ test under $Q_{f,0}$ and $1-\psi_f$ is a level-$\beta$ test under $Q_{f,1}$. Hence
\begin{align*}
 1-\theta_f&\geq\mathcal T_{Q_{f,0},P}(\alpha),&
 \theta_f&\geq\mathcal T_{Q_{f,1},P}(\beta).
\end{align*}
The inequalities follow from the definition of $\mathcal T_{Q,P}$. Taking their minimum gives $\delta_f\leq\min\{\theta_f,1-\theta_f\}\leq1/2$. For $f\notin I$, the same bound holds with $\delta_f=0$. Then
\begin{align*}
 V(\theta_f)-V(\delta_f)
 &=(\theta_f-\delta_f)(1-\theta_f-\delta_f)\geq0
\end{align*}
for every $f$. Averaging over features and substituting into \cref{eq:nogueira} proves \cref{eq:testing-stability}.
\end{proof}

\begin{proof}[\bf Proof of \cref{cor:necessary-stability}]
Fix $\delta\in(0,1/2]$. For $f\in\mathcal N_\delta$, we have $\delta\leq\theta_f\leq1-\delta$ and hence $V(\theta_f)\geq V(\delta)$. Summing over $f\in\mathcal N_\delta$ and substituting into \cref{eq:nogueira} proves \cref{eq:neartie-count}. Rearranging gives
\begin{align*}
 \frac{|\mathcal N_\delta|}{d\bar\theta(1-\bar\theta)}
 &\leq\frac{1-\Phi}{\delta(1-\delta)}\longrightarrow0
\end{align*}
whenever $\Phi\to1$, which is the stated necessary condition.
\end{proof}

\subsection{Proofs for Section~\ref{sec:shared}}\label{app:shared-proofs}

We prove \cref{thm:shared}, which gives a sharp lower bound on featurewise selection uncertainty in the Gaussian model. We then verify the maximum stability values reported in \cref{ex:fixed-population} for three reference effects in a fixed population.

\begin{proof}[\bf Proof of \cref{thm:shared}]
Fix $f$ and let $P,Q_{f,0},Q_{f,1}$ be as in \cref{sec:shared}. Recall that $T_f\sim\mathcal N(\nu_f,1)$ under $P$. The likelihood ratios between $P,Q_{f,0},Q_{f,1}$ depend only on $T_f$. Consequently, the conditional distribution of the remaining data given $T_f$ is the same under all three laws, so conditioning the randomized selection rule on $T_f$ preserves all three selection probabilities.

To compute the testing trade-off, consider $\mathcal N(b,1)$ against $\mathcal N(b+a,1)$ with $a>0$. Their density ratio is
\begin{align*}
 \frac{\phi_{\mathrm{std}}(t-b-a)}{\phi_{\mathrm{std}}(t-b)}
 &=\exp\{a(t-b)-a^2/2\},
\end{align*}
which is strictly increasing in $t$. The Neyman--Pearson lemma therefore gives the level-$u$ test $\1\{t>b+z_u\}$, whose type II error is $\Phi_{\mathrm{std}}(z_u-a)$. Reflection gives the same formula for a shift of magnitude $a$ in the opposite direction. At $a=0$, the constant randomized test $\psi=u$ attains type II error $1-u=\Phi_{\mathrm{std}}(z_u)$.

In particular, the largest power at $\nu_\star$ of a level-$\alpha$ test at zero is $\Phi_{\mathrm{std}}(\nu_\star-z_\alpha)$. Thus the reference requirements are feasible if and only if
\begin{align*}
 \Phi_{\mathrm{std}}(\nu_\star-z_\alpha)\geq1-\beta
 \quad\Longleftrightarrow\quad
 \nu_\star\geq z_\alpha+z_\beta.
\end{align*}
For sufficiency, the threshold rule $\1\{T_f>z_\alpha\}$ meets both requirements.

For these Gaussian references, the bounds in \cref{thm:testing} give
\begin{align*}
 \Phi_{\mathrm{std}}\big(z_\beta-|\nu_f-\nu_\star|\big)
 &\leq\theta_f\leq
 \Phi_{\mathrm{std}}\big(|\nu_f|-z_\alpha\big).
\end{align*}
By symmetry of the normal distribution, these inequalities imply $\min\{\theta_f,1-\theta_f\}\geq\delta_f$, with $\delta_f$ as in \cref{eq:shared}.

To prove sharpness, put $\nu_c=(\nu_\star+z_\alpha-z_\beta)/2$.
Feasibility gives $0<z_\alpha\leq\nu_c\leq\nu_\star-z_\beta<\nu_\star$.
The difference between the two arguments of $\Phi_{\mathrm{std}}$
in \cref{eq:shared} is
\begin{align*}
 (z_\alpha-|\nu_f|)-(z_\beta-|\nu_f-\nu_\star|)
 &=
 \begin{cases}
 \nu_\star+z_\alpha-z_\beta,&\nu_f\leq0,\\
 2(\nu_c-\nu_f),&0\leq\nu_f\leq\nu_\star,\\
 z_\alpha-z_\beta-\nu_\star,&\nu_f\geq\nu_\star.
 \end{cases}
\end{align*}
The first expression is positive and the last is negative by feasibility.
Since $\Phi_{\mathrm{std}}$ is increasing, \cref{eq:shared} gives
\begin{align*}
 \delta_f&=
 \begin{cases}
 \Phi_{\mathrm{std}}(\nu_f-\nu_\star+z_\beta),&\nu_f\leq\nu_c,\\
 \Phi_{\mathrm{std}}(z_\alpha-\nu_f),&\nu_f\geq\nu_c.
 \end{cases}
\end{align*}
The two expressions agree at $\nu_c$. If $\nu_f\leq \nu_c$, selecting when $T_f>\nu_\star-z_\beta$ gives $\theta_f=\delta_f$. If $\nu_f\geq \nu_c$, selecting when $T_f>z_\alpha$ gives $1-\theta_f=\delta_f$. Both thresholds lie in $[z_\alpha,\nu_\star-z_\beta]$, so both rules meet the reference requirements. The bound is attained at every effect value.

Finally, monotonicity of $\Phi_{\mathrm{std}}$ gives
\begin{align*}
 \delta_f\geq\delta
 \quad\Longleftrightarrow\quad
 |\nu_f|\leq z_\alpha+z_\delta\quad\text{and}\quad
 |\nu_f-\nu_\star|\leq z_\beta+z_\delta.
\end{align*}
Under feasibility, the intersection is $[\nu_\star-z_\beta-z_\delta,z_\alpha+z_\delta]$, interpreted as empty when the lower endpoint exceeds the upper endpoint. Its length is
$[2z_\delta-(\nu_\star-z_\alpha-z_\beta)]_+$,
where $x_+=\max\{x,0\}$.
\end{proof}

\begin{proof}[\bf Proof of \cref{ex:fixed-population}]
Fix $\nu_\star\in\{3,4,5\}$ and use the population and error levels in \cref{ex:fixed-population}. The Gaussian testing calculation in the proof of \cref{thm:shared} gives
\begin{align}\label{eq:fixed-probability-ranges}
 \ell_f=\Phi_{\mathrm{std}}(z_\beta-|\nu_f-\nu_\star|)
 &\leq\theta_f\leq
 u_f=\Phi_{\mathrm{std}}(|\nu_f|-z_\alpha).
\end{align}
Write $D(x)=x(1-x/1000)$. For any feasible probability
vector, put $x=\sum_f\theta_f$ and $N=\sum_fV(\theta_f)$,
so that $\Phi=1-N/D(x)$.

We construct a candidate minimizer of $N/D(x)$ by assigning each selection probability to one endpoint of its interval $[\ell_f,u_f]$.
Let $k=4,12,17$ at $\nu_\star=3,4,5$, respectively. Set $t_f^*=\ell_f$ for the $950$ zero effects and the positive effects indexed by $j=0,\ldots,k$, and set $t_f^*=u_f$ for $j=k+1,\ldots,49$. Define
\begin{align*}
 x_*&=\sum_ft_f^*,&N_*&=\sum_fV(t_f^*),&
 r_*&=N_*/D(x_*),&a_*&=r_*D'(x_*).
\end{align*}
Since $V(t)-a_*t$ is concave, its minimum on $[\ell_f,u_f]$ is attained at an endpoint. The difference between the endpoint values is
\begin{align*}
 [V(u_f)-a_*u_f]-[V(\ell_f)-a_*\ell_f]
 &=(u_f-\ell_f)(1-\ell_f-u_f-a_*).
\end{align*}
For each $\nu_\star\in\{3,4,5\}$, interval arithmetic with
outward rounding gives
\begin{align*}
 1-\ell_f-u_f-a_*&>0.005,
 &&\text{if }t_f^*=\ell_f,\\
 a_*-1+\ell_f+u_f&>0.005,
 &&\text{if }t_f^*=u_f.
\end{align*}
Thus each $t_f^*$ minimizes $V(t)-a_*t$ on $[\ell_f,u_f]$, and
\begin{align*}
 N-N_*&\geq a_*(x-x_*),\\
 N-r_*D(x)
 &\geq r_*\{D(x_*)+D'(x_*)(x-x_*)-D(x)\}
 =\frac{r_*}{1000}(x-x_*)^2\geq0.
\end{align*}
The first inequality follows by summing the minimizing inequalities over $f$. The equality in the second line follows from the definition of $D$. Since $D(x)>0$, this gives $\Phi\leq1-r_*$. Evaluating the three candidates gives
\begin{align*}
 1-r_*&\approx
 \begin{cases}
  0.6504108367,&\nu_\star=3,\\
  0.9173741748,&\nu_\star=4,\\
  0.9690088825,&\nu_\star=5.
 \end{cases}
\end{align*}

To attain the bound, select $f$ when $T_f>\nu_\star-z_\beta$ at the coordinates assigned $\ell_f$, and when $T_f>z_\alpha$ at those assigned $u_f$. The first group has $\nu_f<\nu_\star$ and the second has $\nu_f>0$, so these rules attain the prescribed endpoint probabilities. Both thresholds belong to $[z_\alpha,\nu_\star-z_\beta]$ and therefore meet both reference requirements. Assigning thresholds by fixed feature index gives one selector attaining the upper bound simultaneously across features.
\end{proof}

\subsection{Proofs for Section~\ref{sec:guarantee}}\label{app:guarantee}

We prove \cref{lem:concentration}, which bounds deviations of $\hat\pi_f$ from $\mu_f$. We then prove \cref{thm:explicit}, which gives a lower bound on the stability of the bagged selector in terms of the gaps between the marginal selection probabilities and the selection threshold. Finally, we prove \cref{thm:optimality}, which establishes the sharpness of the exponential order of that bound.

\begin{proof}[\bf Proof of \cref{lem:concentration}]
Fix $f$ and $t>0$. With $\lambda=4t/(p+1/B)$,
\begin{align*}
 \Pr(\hat\pi_f-\mu_f\geq t)
 &\leq e^{-\lambda t}\mathbb E e^{\lambda(\hat\pi_f-\mu_f)}\\
 &\leq\exp\{-\lambda t+(p+1/B)\lambda^2/8\}
 =\exp\{-2t^2/(p+1/B)\}.
\end{align*}
The first inequality follows from Markov's inequality and the second follows from \cref{eq:estimated-mgf}. Applying the same argument to $-(\hat\pi_f-\mu_f)$ gives the lower-tail bound.
\end{proof}

\begin{proof}[\bf Proof of \cref{thm:explicit}]
For any Bernoulli variable $Y$ with mean $\theta$ and any fixed $y_0\in\{0,1\}$,
\begin{align}\label{eq:numerator}
  \theta(1-\theta)&\leq\Pr(Y\neq y_0),
\end{align}
since the right-hand side equals $\theta$ when $y_0=0$ and $1-\theta$ when $y_0=1$.
Apply this inequality with $Y=\1\{\hat\pi_f\geq\tau\}$ and $y_0=\1\{\mu_f>\tau\}$. If $\mu_f<\tau$, disagreement with $y_0$ implies $\hat\pi_f-\mu_f\geq\Delta_f$; if $\mu_f>\tau$, it implies $\hat\pi_f-\mu_f<-\Delta_f$. Thus, the one-sided bounds in \cref{lem:concentration} give, for $\Delta_f>0$,
\begin{align*}
  V(\theta_f^{\mathrm{bag}})
  &\leq\Pr\big(\1\{\hat\pi_f\geq\tau\}\neq\1\{\mu_f>\tau\}\big)
  \leq\exp\Big\{-\frac{2\Delta_f^2}{p+1/B}\Big\}.
\end{align*}
For $\Delta_f=0$, the final bound equals one and is immediate. Averaging over features and substituting into \cref{eq:nogueira} gives \cref{eq:explicit-var}.
\end{proof}

\begin{proof}[\bf Proof of \cref{thm:optimality}]
We first consider SRS with $p=m/n$ and the Gaussian selector
in \cref{sec:guarantee}. Take an even dimension $d\geq2$
and set
\begin{align*}
 \mu_f&=
 \begin{cases}
 \tau-\Delta,&f\leq d/2,\\
 \tau+\Delta,&f>d/2.
 \end{cases}
\end{align*}
The same subsamples may be used for all features, since $\Phi$ depends
only on the individual selection probabilities $\theta_f^{\mathrm{bag}}$.

We will use \cref{lem:concentration} for $\hat\pi_f$. Applying Markov's inequality to \cref{eq:conditional-mgf}, as in the proof of \cref{lem:concentration}, also gives
\begin{align}\label{eq:finite-concentration-input}
 \Pr\{\pm(\pi_f-\mu_f)\geq t\}&\leq e^{-2t^2/p},\qquad t>0.
\end{align}
These bounds hold for every choice of the Gaussian mean vector and either sign. For an average of $B$ independent Bernoulli variables, Hoeffding's inequality gives the corresponding bound $e^{-2Bt^2}$.

Fix one feature and write $\mu=\mu_f$. Define
\begin{align*}
 \rho&=\tfrac14\min\{\tau-\Delta,1-\tau-\Delta\},&
 \varepsilon&=\min\{\rho,\sqrt{p+1/B}\},\\
 \ell&=\tau-\Delta-\rho,&u&=\tau+\Delta+\rho.
\end{align*}
Then $0<\ell<u<1$, and $\mu,\tau\pm \varepsilon,\mu\pm \varepsilon$ all belong to $[\ell,u]$. Let $C_{\ell,u}$ be as in \cref{eq:finite-family-kl}.

We next establish the probability lower bounds needed to apply \cref{lem:finite-transfer}. Suppose first that $\varepsilon=\sqrt{p+1/B}$. Each variable used below has a one-sided concentration bound with denominator at most $p+1/B$: use \cref{lem:concentration} for $\hat\pi_f$, \cref{eq:finite-concentration-input} for $\pi_f$, and Hoeffding's inequality for an average of $B$ independent Bernoulli variables. For each such variable $W$ with mean $a$, both $\Pr(W\geq a-\varepsilon)$ and $\Pr(W<a+\varepsilon)$ are therefore at least $1-e^{-2}>\rho$. If $\varepsilon=\rho$, use boundedness instead. For $W\in[0,1]$ with mean $a$ and $0<a-\varepsilon<a+\varepsilon<1$,
\begin{align*}
 \Pr(W\geq a-\varepsilon)&\geq\frac{\varepsilon}{1-a+\varepsilon}\geq \varepsilon,&
 \Pr(W<a+\varepsilon)&\geq\frac{\varepsilon}{a+\varepsilon}\geq \varepsilon.
\end{align*}
The first inequality follows from $\mathbb EW\leq(a-\varepsilon)\Pr(W<a-\varepsilon)+\Pr(W\geq a-\varepsilon)$; the second follows from $\mathbb EW\geq(a+\varepsilon)\Pr(W\geq a+\varepsilon)$. All means and thresholds below satisfy these restrictions. In particular, under the original law,
\begin{align*}
 \Pr(\pi_f\geq\mu-\varepsilon)&\geq\rho,&
 \Pr(\pi_f\leq\mu+\varepsilon)&\geq\rho.
\end{align*}

First change the data distribution in coordinate $f$, keeping the selector and resampling design fixed. Write $P_a$ for the joint law of the data and resamples when this coordinate has mean $m^{-1/2}\Phi_{\mathrm{std}}^{-1}(a)$, so its marginal selection probability is $a$. Under $P_{\tau+\varepsilon}$, the event $\hat\pi_f\geq\tau$ has probability at least $\rho$. The conditional law of the resamples is the same under $P_{\tau+\varepsilon}$ and $P_\mu$, so their likelihood ratio is the product of the $n$ Gaussian density ratios in coordinate $f$. Taking its logarithm and expectation gives
\begin{align*}
 \mathrm{KL}(P_{\tau+\varepsilon}\|P_\mu)
 &=\frac{n}{2m}\{\Phi_{\mathrm{std}}^{-1}(\tau+\varepsilon)-\Phi_{\mathrm{std}}^{-1}(\mu)\}^2\\
 &\leq\frac{C_{\ell,u}}{p}(\Delta+\varepsilon)^2.
\end{align*}
The inequality follows from \cref{eq:finite-family-kl} and $|\tau+\varepsilon-\mu|\leq\Delta+\varepsilon$. Thus \cref{lem:finite-transfer} gives
\begin{align*}
 \theta_f^{\mathrm{bag}}
 &\geq2^{-1/\rho}\exp\!\left\{-\frac{C_{\ell,u}}{\rho}\frac{(\Delta+\varepsilon)^2}{p}\right\}.
\end{align*}
Under $P_{\tau-\varepsilon}$, $\Pr(\hat\pi_f<\tau)\geq\rho$ and $\mathrm{KL}(P_{\tau-\varepsilon}\|P_\mu)\leq C_{\ell,u}(\Delta+\varepsilon)^2/p$. Applying \cref{lem:finite-transfer} to this event gives the same lower bound on $1-\theta_f^{\mathrm{bag}}$. Hence
\begin{align}\label{eq:finite-data-lower}
 \min\{\theta_f^{\mathrm{bag}},1-\theta_f^{\mathrm{bag}}\}
 &\geq2^{-1/\rho}\exp\!\left\{-\frac{C_{\ell,u}}{\rho}\frac{(\Delta+\varepsilon)^2}{p}\right\}.
\end{align}

Next keep the data law fixed and use $B\hat\pi_f\mid\bm Z_{1:n}\sim\mathrm{Bin}(B,\pi_f)$. The binomial upper tail is increasing in its success probability, and the lower tail is decreasing. Restricting to $\pi_f\geq\mu-\varepsilon$ for selection and to $\pi_f\leq\mu+\varepsilon$ for omission therefore gives
\begin{align*}
 \theta_f^{\mathrm{bag}}
 &\geq\rho\Pr\{\mathrm{Bin}(B,\mu-\varepsilon)/B\geq\tau\},\\
 1-\theta_f^{\mathrm{bag}}
 &\geq\rho\Pr\{\mathrm{Bin}(B,\mu+\varepsilon)/B<\tau\}.
\end{align*}
For $x,y\in(0,1)$,
\begin{align*}
 \mathrm{KL}\{\mathrm{Bin}(B,x)\|\mathrm{Bin}(B,y)\}
 &=B\,\mathrm{kl}(x,y).
\end{align*}
Thus \cref{eq:finite-family-kl} gives
\begin{align*}
 B\,\mathrm{kl}(\tau+\varepsilon,\mu-\varepsilon)
 &\leq BC_{\ell,u}(\Delta+2\varepsilon)^2,\\
 B\,\mathrm{kl}(\tau-\varepsilon,\mu+\varepsilon)
 &\leq BC_{\ell,u}(\Delta+2\varepsilon)^2.
\end{align*}
The selection event has probability at least $\rho$ under success probability $\tau+\varepsilon$, and the omission event has probability at least $\rho$ under success probability $\tau-\varepsilon$. Applying \cref{lem:finite-transfer} to each event gives
\begin{align}\label{eq:finite-resampling-lower}
 \min\{\theta_f^{\mathrm{bag}},1-\theta_f^{\mathrm{bag}}\}
 &\geq\rho2^{-1/\rho}\exp\!\left\{-\frac{C_{\ell,u}}{\rho} B(\Delta+2\varepsilon)^2\right\}.
\end{align}

Put $c_1=\rho2^{-1/\rho}e^{-16C_{\ell,u}/\rho}$ and $C_1=4C_{\ell,u}/\rho$. Combining \cref{eq:finite-data-lower} and \cref{eq:finite-resampling-lower} and using
\begin{align*}
 \min\{p^{-1},B\}&\leq\frac{2}{p+1/B},&
 (\Delta+2\varepsilon)^2&\leq2\Delta^2+8\varepsilon^2\leq2\Delta^2+8(p+1/B)
\end{align*}
yields
\begin{align}\label{eq:finite-both-probabilities}
 \min\{\theta_f^{\mathrm{bag}},1-\theta_f^{\mathrm{bag}}\}
 &\geq\rho2^{-1/\rho}\exp\!\left\{-\frac{C_{\ell,u}}{\rho}(\Delta+2\varepsilon)^2\min(p^{-1},B)\right\}\notag\\
 &\geq\rho2^{-1/\rho}\exp\!\left\{-\frac{16C_{\ell,u}}{\rho}
      -\frac{4C_{\ell,u}\Delta^2}{\rho(p+1/B)}\right\}\notag\\
 &=c_1e^{-C_1\Delta^2/(p+1/B)}.
\end{align}
The constants $c_1,C_1$ are positive and depend only on $\tau,\Delta$. The larger of $\theta_f^{\mathrm{bag}}$ and $1-\theta_f^{\mathrm{bag}}$ is at least $1/2$, so
\begin{align*}
 V(\theta_f^{\mathrm{bag}})&\geq\tfrac{c_1}{2}e^{-C_1\Delta^2/(p+1/B)}.
\end{align*}
Averaging over features and using $\bar\theta^{\mathrm{bag}}(1-\bar\theta^{\mathrm{bag}})\leq1/4$ in \cref{eq:nogueira} gives
\begin{align}\label{eq:finite-phi-lower-raw}
 1-\Phi^{\mathrm{bag}}&\geq2c_1e^{-C_1\Delta^2/(p+1/B)}.
\end{align}

To bound $\bar\theta^{\mathrm{bag}}$ away from zero and one, consider two cases. If $\Delta^2/(p+1/B)\geq1$, \cref{lem:concentration} gives $\theta_f^{\mathrm{bag}}\leq e^{-2}$ for $f\leq d/2$ and $\theta_f^{\mathrm{bag}}\geq1-e^{-2}$ for $f>d/2$. Thus $\bar\theta^{\mathrm{bag}}\in[(1-e^{-2})/2,(1+e^{-2})/2]$. If $\Delta^2/(p+1/B)<1$, \cref{eq:finite-both-probabilities} gives $\theta_f^{\mathrm{bag}}\in[c_1e^{-C_1},1-c_1e^{-C_1}]$ for every $f$. Consequently, the theorem holds for this SRS design with
\begin{align*}
 c_{\tau,\Delta}&=\min\{(1-e^{-2})/2,c_1e^{-C_1}\},&
 C_{\tau,\Delta}&=C_1.
\end{align*}
Indeed, $c_{\tau,\Delta}\leq c_1<2c_1$, so \cref{eq:finite-phi-lower-raw} implies \cref{eq:finite-optimality}. By construction, $\Delta_f=\Delta$ for every $f$.

Finally, given the prescribed upper bound $p$, choose $m=\min\{n-1,\lfloor np\rfloor\}$. Since $\lfloor np\rfloor\geq np/2$ and $n-1\geq n/2\geq np/2$, we have $p'=m/n\in[p/2,p]$. The SRS construction with this $m$ is admissible, and $p'+1/B\geq(p+1/B)/2$. Its instability therefore satisfies
\begin{align*}
 1-\Phi^{\mathrm{bag}}
 &\geq c_{\tau,\Delta}
 \exp\!\left\{-\frac{2C_{\tau,\Delta}\Delta^2}{p+1/B}\right\}.
\end{align*}
The stated bound follows with $c=c_{\tau,\Delta}$ and $C=2C_{\tau,\Delta}$.
\end{proof}

\subsection{Proofs for Section~\ref{sec:route1}}\label{app:route-proofs}

We prove \cref{cor:route1}, which gives sufficient conditions for asymptotic stability in sparse and non-sparse settings. We then prove \cref{cor:uncertainty-band}, which gives a band around the selection threshold that contains the estimated conditional selection probability of a given near-tie with high probability.

\begin{proof}[\bf Proof of \cref{cor:route1}]
For each $n$, put $e_n=\exp\{-2\Delta_n^2/(p_n+1/B_n)\}$. Write $e_{f,n}$ for the probability that $\1\{\hat\pi_f\geq\tau\}$ disagrees with $\1\{\mu_f^{(n)}>\tau\}$.
For features with $\Delta_f^{(n)}\geq\Delta_n$, \cref{lem:concentration} gives $e_{f,n}\leq e_n$. Also, \cref{eq:numerator} gives $V(\theta_f^{\mathrm{bag}})\leq e_{f,n}$ for every $f$.

For part~\textup{(i)}, use $V(\theta_f^{\mathrm{bag}})\leq1/4$ on the remaining $r_n$ features to obtain
\begin{align*}
 \frac1{d_n}\sum_f V(\theta_f^{\mathrm{bag}})
 &\leq e_n+\frac{r_n}{4d_n},&
 \left|\bar\theta^{\mathrm{bag}}-\frac{s_n}{d_n}\right|
 &\leq e_n+\frac{r_n}{d_n}.
\end{align*}
The second inequality follows by summing the disagreement probabilities over features. Both right-hand sides tend to zero. Since $s_n/d_n$ stays bounded away from zero and one, so does $\bar\theta^{\mathrm{bag}}$, and \cref{eq:nogueira} gives
\begin{align*}
 1-\Phi^{\mathrm{bag}}
 &\leq\frac{e_n+r_n/(4d_n)}{\bar\theta^{\mathrm{bag}}(1-\bar\theta^{\mathrm{bag}})}
 \longrightarrow0.
\end{align*}

For part~\textup{(ii)}, \cref{eq:sparse-separation} gives
\begin{align*}
 d_ne_n&=s_n\exp\!\left\{\log(d_n/s_n)-\frac{2\Delta_n^2}{p_n+1/B_n}\right\}=o(s_n).
\end{align*}
Since $r_n=o(s_n)$, it follows that
\begin{align*}
 E_n:=\sum_f e_{f,n}&\leq r_n+d_ne_n=o(s_n),\\
 |d_n\bar\theta^{\mathrm{bag}}-s_n|&\leq E_n,&
 \sum_fV(\theta_f^{\mathrm{bag}})&\leq E_n.
\end{align*}
Hence $d_n\bar\theta^{\mathrm{bag}}\sim s_n$ and $\bar\theta^{\mathrm{bag}}\to0$, since $s_n=o(d_n)$. Substituting into \cref{eq:nogueira} yields
\begin{align*}
 1-\Phi^{\mathrm{bag}}
 &\leq\frac{E_n}{d_n\bar\theta^{\mathrm{bag}}(1-\bar\theta^{\mathrm{bag}})}
 \longrightarrow0.\qedhere
\end{align*}
\end{proof}

The conditions in both parts of \cref{cor:route1} also imply $p_n\to0$ and $B_n\to\infty$. In both parts, $r_n<d_n$ for large $n$, so some feature has gap at least $\Delta_n$. Every gap is less than one, so $\Delta_n<1$. Both parts also give $\Delta_n^2/(p_n+1/B_n)\to\infty$, using $\log(d_n/s_n)\geq0$ in part~\textup{(ii)}. Hence $p_n+1/B_n\to0$.

\begin{proof}[\bf Proof of \cref{cor:uncertainty-band}]
Fix $f\in\mathcal N_\delta$. If $\Delta_f>0$, apply \cref{lem:concentration} to selection when $\mu_f<\tau$ and to omission when $\mu_f>\tau$. In either case,
\begin{align*}
 \delta\leq\min\{\theta_f^{\mathrm{bag}},1-\theta_f^{\mathrm{bag}}\}
 &\leq\exp\{-2\Delta_f^2/(p+1/B)\}.
\end{align*}
Taking logarithms gives
\begin{align*}
 \Delta_f&\leq\sqrt{(p+1/B)\log(1/\delta)/2},
\end{align*}
which also holds when $\Delta_f=0$. Applying both tails of \cref{lem:concentration} gives
\begin{align*}
 \Pr\!\left\{|\hat\pi_f-\mu_f|>
 \sqrt{(p+1/B)\log(2/\eta)/2}\right\}
 &\leq2e^{-\log(2/\eta)}=\eta.
\end{align*}
On the complementary event, the triangle inequality bounds $|\hat\pi_f-\tau|$ by the sum of the two displayed radii, namely $\omega(\delta,\eta)$. This proves \cref{eq:uncertainty-localization}.

For any feature $f$ with
\begin{align*}
 \Delta_f&\geq\omega(\delta,\eta)+\sqrt{\frac{p+1/B}{2}\log(1/\eta)},
\end{align*}
flagging feature $f$ requires $\hat\pi_f$ to deviate from $\mu_f$ toward $\tau$ by at least the square-root term. The one-sided bound in \cref{lem:concentration} gives probability at most $\eta$.

When the bagged selector satisfies \cref{ass:discrimination}, \cref{thm:testing} gives $\delta_f\leq\theta_f^{\mathrm{bag}}\leq1-\delta_f$. Thus $\delta_f\geq\delta$ implies $f\in\mathcal N_\delta$.

Finally, under either set of assumptions in \cref{cor:route1},
\begin{align*}
 \frac{\Delta_n}{\sqrt{p_n+1/B_n}}&\longrightarrow\infty.
\end{align*}
The bound on $\Delta_f$ is uniform over $\mathcal N_\delta$, so this set is contained in $\{f:\Delta_f^{(n)}<\Delta_n\}$ for all sufficiently large $n$. Its size is therefore at most $r_n$, which is $o(d_n)$ in part~\textup{(i)} and $o(s_n)$ in part~\textup{(ii)}.
\end{proof}

\section{Additional theoretical results}\label{app:additional-results}

\subsection{Results for Section~\ref{sec:impossibility}}\label{app:additional-structural}

We give a construction attaining the near-tie bound (\cref{app:sharpness}), extend the Gaussian uncertainty bound to correlated coordinates (\cref{app:correlated-gaussian}), and study persistent instability under local alternatives (\cref{app:additional-gaussian}).

\subsubsection{Sharpness of the near-tie bound}\label{app:sharpness}

The following proposition shows that the bound in \cref{eq:neartie-count} is sharp.

\begin{prop}\label[prop]{prop:sharpness}
Fix $\delta\in(0,1/2]$ and $\gamma\in[0,1]$ such that $\gamma d/2$ and $(1-\gamma)d/2$ are integers. Then there is a feature selector with $\bar{\theta}=1/2$ and $\lvert\mathcal{N}_\delta\rvert=\gamma d$ for which \cref{eq:neartie-count} holds with equality, $\Phi=1-4\gamma\,\delta(1-\delta)$.
\end{prop}

\begin{proof}
Partition the features into four groups of sizes $\gamma d/2$, $\gamma d/2$, $(1-\gamma)d/2$, and $(1-\gamma)d/2$, with selection probabilities $\delta$, $1-\delta$, $1$, and $0$, respectively. These probabilities can be realized by independent Bernoulli selection decisions. Only the first two groups are $\delta$-near-ties, so $|\mathcal N_\delta|=\gamma d$. The four groups give
\begin{align*}
 \bar\theta
 &=\frac\gamma2\{\delta+(1-\delta)\}+\frac{1-\gamma}{2}=\frac12,&
 \frac1d\sum_fV(\theta_f)&=\gamma\delta(1-\delta).
\end{align*}
Substitution into \cref{eq:nogueira} gives $\Phi=1-4\gamma\delta(1-\delta)$. Since $\bar\theta=1/2$ and $|\mathcal N_\delta|=\gamma d$, this is equality in \cref{eq:neartie-count}.
\end{proof}

\subsubsection{Correlated Gaussian references}\label{app:correlated-gaussian}

The following proposition gives the corresponding uncertainty bound when the Gaussian coordinates are correlated.

\begin{prop}\label[prop]{prop:correlated-gaussian}
Let $\widehat{\bm b}$ have distribution $P=\mathcal N_d(\bm b,\Sigma)$, where $\Sigma$ is known and positive definite. For a feature $f$ and a reference signal $b_\star>0$, let $Q_{f,0}$ and $Q_{f,1}$ be obtained by changing only $b_f$ to $0$ and $b_\star$, respectively, with $\Sigma$ unchanged. If a selector based on $\widehat{\bm b}$ satisfies \cref{ass:discrimination} for $f$, then $f\in\mathcal N_{\delta_f}$, where
\begin{align}\label{eq:correlated-gaussian-uncertainty}
 \delta_f&=\min\big\{\Phi_{\mathrm{std}}\big(z_\alpha-|b_f|\sqrt{(\Sigma^{-1})_{ff}}\big),\,
 \Phi_{\mathrm{std}}\big(z_\beta-|b_f-b_\star|\sqrt{(\Sigma^{-1})_{ff}}\big)\big\}.
\end{align}
\end{prop}

\begin{proof}
For $r\in\{0,b_\star\}$, let $\bm b^{(r)}$ be obtained
from $\bm b$ by replacing $b_f$ with $r$, and put
$Q=\mathcal N_d(\bm b^{(r)},\Sigma)$,
$\bm v=\bm b-\bm b^{(r)}$, and
$a^2=\bm v^{\mathtt{T}}\Sigma^{-1}\bm v$. If $a>0$, define
\begin{align*}
 T&=\frac{\bm v^{\mathtt{T}}\Sigma^{-1}
 (\widehat{\bm b}-\bm b^{(r)})}{a}.
\end{align*}
Then $T\sim\mathcal N(0,1)$ under $Q$ and
$T\sim\mathcal N(a,1)$ under $P$, and
\begin{align*}
 \frac{dP}{dQ}(\widehat{\bm b})
 &=\exp\{aT-a^2/2\}.
\end{align*}
The Gaussian testing calculation in the proof of
\cref{thm:shared} gives
\begin{align*}
 \mathcal T_{Q,P}(u)
 &=\Phi_{\mathrm{std}}(z_u-a),\qquad u\in(0,1).
\end{align*}
The same identity holds when $a=0$, since $P=Q$.
Since $a=|b_f-r|\sqrt{(\Sigma^{-1})_{ff}}$,
substituting $r=0$ and $r=b_\star$ into
\cref{eq:testing-uncertainty} proves
\cref{eq:correlated-gaussian-uncertainty}.
\end{proof}

The scale $(\Sigma^{-1})_{ff}^{-1/2}$ is the conditional standard deviation of $\widehat b_f$ given the other coordinates. Taking $\Sigma=\sigma^2\bm I_d/n$ and $b_\star=\sigma\nu_\star/\sqrt n$ recovers \cref{eq:shared}.

\subsubsection{Persistent instability under local alternatives}\label{app:additional-gaussian}

The following proposition gives a finite-sample stability bound
for the Gaussian model in \cref{sec:shared}. For fixed
$\nu_\star$, the reference signal in the original units is
$\sigma\nu_\star/\sqrt n$, of order $n^{-1/2}$.

\begin{prop}\label[prop]{prop:detection-scale}
Consider the Gaussian model in \cref{sec:shared} with dimension $d_n$ and fixed $\sigma>0$. Fix $\alpha,\beta\in(0,1/2)$ and reference effects $\nu_{\star,n}\geq z_\alpha+z_\beta$. Suppose that, for each $n$, $k_{0,n}$ null features satisfy \cref{ass:discrimination} and $0<\bar\theta_n<1$. Put $\ell_{0,n}=\Phi_{\mathrm{std}}(z_\beta-\nu_{\star,n})$. Then
\begin{align*}
 \Phi_n&\leq1-\frac{k_{0,n}\ell_{0,n}(1-\ell_{0,n})}{d_n\bar\theta_n(1-\bar\theta_n)}
 \leq1-4\frac{k_{0,n}}{d_n}\ell_{0,n}(1-\ell_{0,n}).
\end{align*}
If $\nu_{\star,n}=\nu_\star$ is fixed and $\liminf_n k_{0,n}/d_n>0$, then $\limsup_n\Phi_n<1$.
\end{prop}

\begin{proof}
At each null feature satisfying \cref{ass:discrimination}, $P=Q_{f,0}$, so \cref{eq:reference-condition} and the Gaussian testing calculation give $\ell_{0,n}\leq\theta_f\leq\alpha$.
Feasibility gives $0<\ell_{0,n}\leq\Phi_{\mathrm{std}}(-z_\alpha)=\alpha<1/2$. Since $V$ is increasing on $[0,1/2]$, we have $V(\theta_f)\geq V(\ell_{0,n})$. Retaining these terms in \cref{eq:nogueira} proves the first inequality. The second follows from $\bar\theta_n(1-\bar\theta_n)\leq1/4$. If $\nu_{\star,n}=\nu_\star$ is fixed, the reference signal in original units is $\sigma\nu_\star/\sqrt n$ and $\ell_{0,n}>0$ is constant. The asymptotic conclusion therefore follows from $\liminf_n k_{0,n}/d_n>0$.
\end{proof}

For a fixed reference signal $b_\star>0$ in original units, $\nu_{\star,n}=\sqrt n\,b_\star/\sigma\to\infty$ and $\ell_{0,n}\to0$, so the last upper bound tends to one.

\subsection{Results for Section~\ref{sec:stability_ss}}\label{app:additional-bagging}

We give sufficient conditions for bagged selectors to satisfy the discrimination requirements and derive rates of convergence to stability.

\subsubsection{Sufficient conditions for discrimination by bagged selectors}\label{app:bagged-discrimination}

The following proposition applies \cref{lem:concentration} at the reference distributions to give sufficient conditions for \cref{ass:discrimination}.

\begin{prop}\label[prop]{prop:bagged-discrimination}
Let $I\subseteq\{1,\ldots,d\}$ be nonempty and fix $\alpha,\beta\in(0,1/2)$. Suppose \cref{ass:bagging} holds under each reference distribution $Q_{f,k}$, $f\in I$ and $k\in\{0,1\}$, with the same base selector, resampling design $Q_n$, number of resamples $B$, and law of the internal randomness. Put
\begin{align}\label{eq:bagged-reference-means}
 v&=p+1/B,&
 \mu_{f,k}&=\mathbb E_{Q_{f,k}}[\pi_f(\bm Z_{1:n})],\qquad k\in\{0,1\},
\end{align}
and define
\begin{align}\label{eq:bagged-reference-threshold}
 L_\alpha&=\max_{f\in I}\mu_{f,0}+\sqrt{\frac v2\log(1/\alpha)},&
 U_\beta&=\min_{f\in I}\mu_{f,1}-\sqrt{\frac v2\log(1/\beta)}.
\end{align}
If $L_\alpha\leq U_\beta$, then for every fixed threshold $\tau\in[L_\alpha,U_\beta]$, $\hat S_{\mathrm{bag}}$ satisfies \cref{ass:discrimination} for every $f\in I$.
\end{prop}

\begin{proof}
Since $\mu_{f,k}\in[0,1]$ and both square-root terms in \cref{eq:bagged-reference-threshold} are positive, $0<L_\alpha\leq U_\beta<1$. Fix $\tau\in[L_\alpha,U_\beta]$ and $f\in I$. Then
\begin{align*}
 \tau-\mu_{f,0}&\geq\sqrt{\frac v2\log(1/\alpha)},&
 \mu_{f,1}-\tau&\geq\sqrt{\frac v2\log(1/\beta)}.
\end{align*}
Under $Q_{f,k}$, \cref{lem:concentration} applies with mean
$\mu_{f,k}$ and the same $v$. Its upper-tail bound under $Q_{f,0}$ gives
\begin{align*}
 \Pr_{Q_{f,0}}(f\in\hat S_{\mathrm{bag}})
 &=\Pr_{Q_{f,0}}(\hat\pi_f-\mu_{f,0}\geq\tau-\mu_{f,0})\\
 &\leq e^{-2(\tau-\mu_{f,0})^2/v}\leq\alpha.
\end{align*}
Its lower-tail bound under $Q_{f,1}$ gives
\begin{align*}
 \Pr_{Q_{f,1}}(f\notin\hat S_{\mathrm{bag}})
 &=\Pr_{Q_{f,1}}(\mu_{f,1}-\hat\pi_f>\mu_{f,1}-\tau)\\
 &\leq e^{-2(\mu_{f,1}-\tau)^2/v}\leq\beta.
\end{align*}
Thus \cref{eq:reference-condition} holds for every $f\in I$.
\end{proof}

For fixed reference marginal selection probabilities, decreasing $v$ widens the interval in \cref{eq:bagged-reference-threshold}. Under SRS, changing $m$ changes $v=m/n+1/B$ and can change them.

\subsubsection{Stability rates from the distribution of gaps}\label{app:gap-distribution}

We obtain rates of convergence to stability by controlling the proportion of features whose marginal selection probabilities are close to $\tau$. The condition below is a margin condition on the featurewise gaps, analogous to margin assumptions used to obtain convergence rates for plug-in classifiers \citep{audibert2007fast}.

\begin{prop}\label[prop]{prop:gap-distribution}
Fix $\tau\in(0,1)$ and consider a sequence of problems satisfying \cref{ass:bagging}, with $d=d_n$, $p=p_n$, $B=B_n$, and $0<\bar\theta_n^{\mathrm{bag}}<1$.
With $\Delta_f^{(n)}$ as in \cref{cor:route1}, define
\begin{align*}
 v_n&=p_n+1/B_n,&
 F_n(t)&=\frac1{d_n}\#\{f:\Delta_f^{(n)}\leq t\},\qquad t\geq0.
\end{align*}
Suppose there are constants $C,\kappa>0$, independent of $n$, and a sequence $a_n\in[0,1]$ such that
\begin{align}\label{eq:gap-distribution-condition}
 F_n(t)&\leq a_n+Ct^\kappa,\qquad n\geq1,\quad t>0.
\end{align}
Then, for every $n$,
\begin{align}\label{eq:gap-distribution-rate}
 1-\Phi_n^{\mathrm{bag}}
 &\leq\frac{a_n+C\,\Gamma(1+\kappa/2)(v_n/2)^{\kappa/2}}
 {\bar\theta_n^{\mathrm{bag}}(1-\bar\theta_n^{\mathrm{bag}})},
\end{align}
where $\Gamma$ is the gamma function. If $\bar\theta_n^{\mathrm{bag}}$ stays bounded away from zero and one, then
\begin{align}\label{eq:gap-distribution-asymptotic}
 1-\Phi_n^{\mathrm{bag}}&=O(a_n+v_n^{\kappa/2}),
\end{align}
and $\Phi_n^{\mathrm{bag}}\to1$ whenever $a_n\to0$ and $v_n\to0$. If $\bar\theta_n^{\mathrm{bag}}\to0$, a sufficient condition for $\Phi_n^{\mathrm{bag}}\to1$ is $a_n+v_n^{\kappa/2}=o(\bar\theta_n^{\mathrm{bag}})$.
\end{prop}

\begin{proof}
Fix $n$. For every $x\geq0$,
\begin{align*}
 e^{-2x^2/v_n}&=\int_x^\infty\frac{4t}{v_n}e^{-2t^2/v_n}\,dt.
\end{align*}
Apply this identity to the gaps and exchange the finite sum with the integral. By \cref{eq:gap-distribution-condition},
\begin{align*}
 \frac1{d_n}\sum_{f=1}^{d_n}e^{-2(\Delta_f^{(n)})^2/v_n}
 &=\int_0^\infty\frac{4t}{v_n}e^{-2t^2/v_n}F_n(t)\,dt\\
 &\leq a_n+C\int_0^\infty\frac{4t^{\kappa+1}}{v_n}e^{-2t^2/v_n}\,dt\\
 &=a_n+C(v_n/2)^{\kappa/2}\int_0^\infty u^{\kappa/2}e^{-u}\,du\\
 &=a_n+C\,\Gamma(1+\kappa/2)(v_n/2)^{\kappa/2}.
\end{align*}
The second equality uses $u=2t^2/v_n$, and \cref{thm:explicit} gives \cref{eq:gap-distribution-rate}. The denominator is bounded away from zero when $\bar\theta_n^{\mathrm{bag}}$ stays bounded away from zero and one, and is asymptotic to $\bar\theta_n^{\mathrm{bag}}$ when $\bar\theta_n^{\mathrm{bag}}\to0$. The rates and convergence claims follow.
\end{proof}

The term $a_n$ allows a fraction of features to have arbitrarily small or zero gaps. When $a_n=0$ and $\kappa=1$, \cref{eq:gap-distribution-asymptotic} gives $1-\Phi_n^{\mathrm{bag}}=O(\sqrt{p_n+1/B_n})$ under the stated condition on the expected proportion of selected features.

\subsubsection{Regions of the guarantee and the construction}\label{app:phase-diagram}

\begin{figure}
\includegraphics[width=0.85\textwidth]{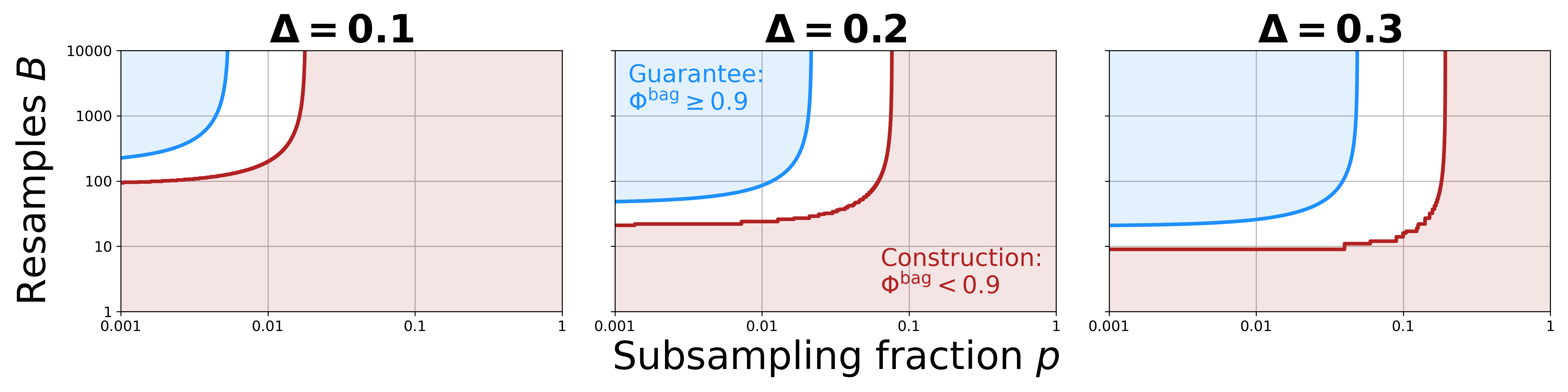}%
\caption{\textit{Regions of the guarantee and the construction}. Pairs $(p,B)$ for which the bound of \cref{thm:explicit}, with all gaps at least $\Delta$ and $\bar\theta^{\mathrm{bag}}=1/2$, gives $\Phi^{\mathrm{bag}}\geq0.9$ (blue), and for which the construction of \cref{thm:optimality}, with all gaps equal to $\Delta$, has $\Phi^{\mathrm{bag}}<0.9$ as $n\to\infty$ at every number of resamples up to $B$ (red). The columns correspond to $\Delta=0.1$, $0.2$, and $0.3$, respectively, and $\tau=0.6$ throughout. Both axes are on a log scale.}
\label{fig:phase_diagram}
\end{figure}

\cref{fig:phase_diagram} compares \cref{thm:explicit,thm:optimality} at $\tau=0.6$ and stability level $0.9$. When every gap is at least $\Delta$, the right-hand side of \cref{eq:explicit-var} is at least $0.9$ whenever $e^{-2\Delta^2/(p+1/B)}\leq0.1\,\bar\theta^{\mathrm{bag}}(1-\bar\theta^{\mathrm{bag}})$, which at $\bar\theta^{\mathrm{bag}}=1/2$ reads $p+1/B\leq2\Delta^2/\log40$. The blue region contains the pairs $(p,B)$ that satisfy this inequality.

For the construction of \cref{thm:optimality} with every gap equal to $\Delta$, as $n\to\infty$ with $m/n\to p\in(0,1)$, $\pi_f$ converges in distribution to $\Phi_{\mathrm{std}}\big(\{\Phi_{\mathrm{std}}^{-1}(\mu_f)+\sqrt p\,W\}/\sqrt{1-p}\big)$ with $W\sim\mathcal N(0,1)$. Indeed, given the data, the sum of $Z_{if}$ over a simple random subsample of size $m$ is asymptotically normal with mean $m\bar Z_f$ and variance $m(1-p)$ by the central limit theorem for sampling without replacement, and $\sqrt n(\bar Z_f-b_f)$ is standard normal. Moreover, given the data, $B\hat\pi_f$ is binomial with $B$ trials and success probability $\pi_f$. These two facts give $\theta_f^{\mathrm{bag}}$ and $\Phi^{\mathrm{bag}}$ in the limit, which we compute by numerical integration. The red region contains the pairs $(p,B)$ for which $\Phi^{\mathrm{bag}}<0.9$ at every number of resamples up to $B$.

For $\Delta=0.1$, $0.2$, and $0.3$, the guarantee requires $B\geq185$, $47$, and $21$ and $p\leq0.0055$, $0.022$, and $0.049$, respectively. The construction has $\Phi^{\mathrm{bag}}<0.9$ at every $p$ when $B\leq88$, $20$, and $8$, respectively, and at every $B\leq10^4$ when $p$ exceeds $0.018$, $0.077$, and $0.194$, respectively. The two boundaries thus differ by a factor of $2$ to $3$ in $B$ and $3$ to $4$ in $p$. Both scale approximately as $\Delta^{-2}$ in $B$ and as $\Delta^2$ in $p$, consistent with the exponent $\Delta^2/(p+1/B)$ shared by \cref{eq:explicit-var,eq:finite-optimality}.

\section{Properties of the stability index and related agreement measures}\label{app:stability-index}

We summarize properties of $\Phi$ before relating it to other agreement measures.

\subsection{Properties}\label{app:properties}

We give the population versions of the five properties in
\citet{nogueira2018}. Assume $0<\bar\theta<1$.
\begin{enumerate}[label=\textup{(\arabic*)}]
\item \textit{Fully defined}: $\Phi$ is defined for selected sets of varying sizes, so procedures returning different numbers of features remain comparable.
\item \textit{Monotonicity}: at fixed $\bar\theta$, the index strictly decreases as the mean per-feature variance $d^{-1}\sum_{f=1}^d\theta_f(1-\theta_f)$ increases.
\item \textit{Bounds}: the population index satisfies $0\leq\Phi\leq1$, independently of dimension and sparsity. Its finite-replication estimator can be negative.
\item \textit{Determinism}: $\Phi=1$ if and only if the selected set is constant almost surely across data draws and the randomness of the selection procedure, equivalently $\theta_f\in\{0,1\}$ for all $f$.
\item \textit{Correction for chance}: $\Phi=0$ if and only if $\theta_f=\bar\theta$ for every feature. This includes uniform random selection at a fixed or random selected-set size.
\end{enumerate}
Since $V$ is nonnegative and concave on $[0,1]$,
\begin{align*}
 0&\leq\frac1d\sum_{f=1}^dV(\theta_f)
 \leq V(\bar\theta).
\end{align*}
Substituting into \cref{eq:nogueira} gives $0\leq\Phi\leq1$.
Equality holds in the first inequality if and only if
$\theta_f\in\{0,1\}$ for every $f$, corresponding to $\Phi=1$.
By strict concavity of $V$, equality holds in the second
if and only if $\theta_f=\bar\theta$ for every $f$,
corresponding to $\Phi=0$.

\subsection{Relations to other agreement measures}\label{app:measures}

The following proposition expresses Hamming agreement \citep{dunne2002}, the expected Kuncheva index \citep{kuncheva2007}, and the expected Dice--S{\o}rensen coefficient \citep{yu2008} in terms of $\Phi$, and gives bounds on the expected Jaccard coefficient \citep{kalousis2007}. The Kuncheva identity is the population counterpart of \citet[Theorem~5]{nogueira2018}.

\begin{prop}\label[prop]{prop:measures}
Let $\hat S,\hat S'$ be independent copies of the selected set, with selection probabilities $\theta_f$ and $0<\bar\theta<1$.
\begin{enumerate}[label=\textup{(\roman*)}]
\item The normalized Hamming agreement satisfies
\begin{align*}
  1-\frac{\mathbb{E}\lvert\hat{S}\triangle\hat{S}'\rvert}{d}&=1-2\bar{\theta}(1-\bar{\theta})(1-\Phi),
\end{align*}
an increasing affine function of $\Phi$ at fixed $\bar{\theta}$.

\item Suppose $\lvert\hat{S}\rvert=\lvert\hat{S}'\rvert=k$ almost surely for some $k\in\{1,\dots,d-1\}$. Then the expected Kuncheva consistency index and Dice--S{\o}rensen coefficient satisfy
\begin{align*}
  K_{\mathrm{Kun}}
  &:=\mathbb{E}\!\left[\frac{\lvert\hat{S}\cap\hat{S}'\rvert-k^2/d}{k-k^2/d}\right]=\Phi, \\
  D_{\mathrm{Dice}}
  &:=\mathbb{E}\!\left[\frac{2\lvert\hat{S}\cap\hat{S}'\rvert}{\lvert\hat{S}\rvert+\lvert\hat{S}'\rvert}\right]=1-(1-\bar{\theta})(1-\Phi).
\end{align*}

\item Under the same fixed-cardinality condition, the expected Jaccard coefficient $J_{\mathrm{Jac}}:=\mathbb{E}\big[\lvert\hat{S}\cap\hat{S}'\rvert/\lvert\hat{S}\cup\hat{S}'\rvert\big]$ satisfies
\begin{align*}
  \frac{1-(1-\bar\theta)(1-\Phi)}{1+(1-\bar\theta)(1-\Phi)}
  &\leq
  J_{\mathrm{Jac}}
  \leq
  1-(1-\bar\theta)(1-\Phi),
\end{align*}
and both bounds are increasing in $\Phi$ at fixed $\bar{\theta}$.
\end{enumerate}
\end{prop}

\begin{proof}
Write $\bar V=d^{-1}\sum_{f=1}^d V(\theta_f)$, so that $\bar V=\bar\theta(1-\bar\theta)(1-\Phi)$ by \cref{eq:nogueira}. For part~\textup{(i)}, independence of the two copies gives
\begin{align*}
 \Pr(f\in\hat S\triangle\hat S')
 &=\theta_f(1-\theta_f)+(1-\theta_f)\theta_f
 =2V(\theta_f).
\end{align*}
Summing over $f$ gives $\mathbb E|\hat S\mathbin{\triangle}\hat S'|=2d\bar V$. Substituting $\bar V=\bar\theta(1-\bar\theta)(1-\Phi)$ proves the Hamming identity. Independence also gives
\begin{align*}
 \mathbb E|\hat S\cap\hat S'|
 &=\sum_f\Pr(f\in\hat S\cap\hat S')
 =\sum_f\theta_f^2=d(\bar\theta-\bar V).
\end{align*}
For part~\textup{(ii)}, $k=\mathbb E|\hat S|=\sum_f\theta_f=d\bar\theta$. The denominators of the two coefficients are constant, so substituting the expected overlap yields
\begin{align*}
 K_{\mathrm{Kun}}
 &=\frac{d(\bar\theta-\bar V)-d\bar\theta^2}{d\bar\theta(1-\bar\theta)}
 =1-\frac{\bar V}{\bar\theta(1-\bar\theta)}=\Phi,\\
 D_{\mathrm{Dice}}
 &=\frac{d(\bar\theta-\bar V)}{k}=1-\frac{\bar V}{\bar\theta}
 =1-(1-\bar\theta)(1-\Phi).
\end{align*}

For part~\textup{(iii)}, put
$X=|\hat S\cap\hat S'|/k$ and $g(x)=x/(2-x)$.
Then $X\in[0,1]$ and $\mathbb EX=1-\bar V/\bar\theta$.
Since $|\hat S\cup\hat S'|=2k-|\hat S\cap\hat S'|$,
we have $J_{\mathrm{Jac}}=\mathbb Eg(X)$.
On $[0,1]$, $g$ is increasing and convex, and $g(x)\leq x$.
Hence
\begin{align*}
 \frac{\bar\theta-\bar V}{\bar\theta+\bar V}
 &=g(\mathbb EX)\leq\mathbb Eg(X)=J_{\mathrm{Jac}}
 \leq\mathbb EX=1-\frac{\bar V}{\bar\theta}.
\end{align*}
The first inequality is Jensen's inequality and the second
uses $g(x)\leq x$.
Substituting $\bar V=\bar\theta(1-\bar\theta)(1-\Phi)$
gives the stated bounds.
At fixed $\bar\theta$, $\mathbb EX=1-(1-\bar\theta)(1-\Phi)$
increases with $\Phi$. Since $g$ is increasing, both bounds
increase with $\Phi$.
\end{proof}

\section{Stability guarantees for variants of stability selection}\label{app:ipss}

We extend the stability bound in \cref{thm:explicit} to
complementary-pairs stability selection \citep{shah2013},
the original stability selection procedure of
\citet{meinshausen2010}, and integrated path stability
selection \citep{melikechi2025ipss}.

\subsection{Complementary-pairs stability selection}\label{app:complementary-pairs}

Suppose $n=2m$ and $Q_n$ is uniform over $m$-subsets. Draw $R_b\sim Q_n$, $b=1,\ldots,B$, independently of one another and of the data. For the complementary pairs $(R_b,R_b^c)$, use $2B$ independent copies $\xi_{b,1},\xi_{b,2}$ of the internal randomness, independent of the data and pairs, and set
\begin{align*}
 U_{bf}&=\frac{\1\{f\in\hat S(\bm Z_{R_b};\xi_{b,1})\}+\1\{f\in\hat S(\bm Z_{R_b^c};\xi_{b,2})\}}{2},
 \qquad \hat\pi_f=\frac1B\sum_{b=1}^B U_{bf}.
\end{align*}

Here $B$ counts independent pairs, giving $2B$ fits. Both halves have marginal law $Q_n$, with $p=1/2$. Under \cref{ass:bagging}\textup{(i)--(iii)}, \cref{lem:concentration,thm:explicit} hold for this construction with $B$ counting independent pairs. The proofs are the same, since \cref{eq:estimated-mgf} also holds here.

Given the data, the $U_{bf}$ are independent, lie in $[0,1]$, and have mean $\pi_f$. For every $t\in\mathbb R$,
\begin{align*}
 \mathbb E e^{t(\hat\pi_f-\mu_f)}
 &=\mathbb E\!\left[e^{t(\pi_f-\mu_f)}
   \mathbb E\{e^{t(\hat\pi_f-\pi_f)}\mid\bm Z_{1:n}\}\right]\\
 &\leq e^{t^2/(8B)}\mathbb E e^{t(\pi_f-\mu_f)}
 \leq e^{(p+1/B)t^2/8}.
\end{align*}
The first inequality is Hoeffding's lemma conditional on the data, and the second follows from \cref{eq:conditional-mgf}.

\subsection{Original stability selection}\label{app:mb-sub}

Throughout the rest of \cref{app:ipss}, suppose
the conditions in \cref{ass:bagging}\textup{(i)--(iii)}
hold at every parameter value.
We use either the independent resampling scheme in
\cref{ass:bagging}\textup{(iv)} or the complementary-pairs
construction in \cref{app:complementary-pairs}, with the
same design $Q_n$ and $B$ at every parameter value.
In the first case, $B$ counts independent resamples;
in the second, $B$ counts independent pairs and $p=1/2$.
The parameter sets, integration weights, transform, and
threshold $\tau\in(0,1)$ are fixed independently of the data.
Resamples and draws of the internal randomness may be shared across parameter values.

Recall the stability paths $\lambda\mapsto\hat\pi_f(\lambda)$ from \cref{sec:ss}, with conditional selection probabilities $\pi_f(\lambda)$ and marginal selection probabilities $\mu_f(\lambda)=\mathbb E\pi_f(\lambda)=\mathbb E\hat\pi_f(\lambda)$. We assume these paths are jointly measurable in $\lambda$ and all random inputs.

\begin{prop}\label[prop]{prop:mb}
Under the assumptions stated at the beginning of
\cref{app:mb-sub}, let $\Lambda$ be a fixed finite grid of size $K\geq1$. Put $W_f^{\max}=\max_{\lambda\in\Lambda}\pi_f(\lambda)$, $\widehat W_f^{\max}=\max_{\lambda\in\Lambda}\hat\pi_f(\lambda)$, $\Delta_f^{\max}=|\mathbb EW_f^{\max}-\tau|$, and $\bar\theta=d^{-1}\sum_f\Pr(\widehat W_f^{\max}\geq\tau)$. If $0<\bar\theta<1$, then
\begin{align*}
 \Phi
 &\geq1-\frac{\frac1d\sum_{f=1}^d r_f^{\mathrm{MB}}}{\bar\theta(1-\bar\theta)},
\end{align*}
where $\Phi$ is the index of the MB selector and $r_f^{\mathrm{MB}}=\min\{1,K e^{-2(\Delta_f^{\max})^2/(2p+1/B)}\}$.
\end{prop}

\begin{proof}
We first show that, for each $f$,
\begin{align}\label{eq:mb-error}
 \Pr\big(\1\{\widehat W_f^{\max}\geq\tau\}\neq\1\{\mathbb EW_f^{\max}>\tau\}\big)
 &\leq r_f^{\mathrm{MB}}.
\end{align}
Let $\pi_f'(\lambda)$ be the conditional selection probability on an independent copy of the data, independent also of the resamples and internal randomness. For every fixed $\lambda$ and $t\in\mathbb R$,
\begin{align}\label{eq:path-difference-mgf}
 \mathbb E e^{t\{\hat\pi_f(\lambda)-\pi_f'(\lambda)\}}
 &=\mathbb E e^{t\{\hat\pi_f(\lambda)-\mu_f(\lambda)\}}
   \mathbb E e^{-t\{\pi_f'(\lambda)-\mu_f(\lambda)\}}\notag\\
 &\leq e^{(2p+1/B)t^2/8}.
\end{align}
The equality uses independence, and the inequality follows
from \cref{eq:estimated-mgf,eq:conditional-mgf}, using
\cref{app:complementary-pairs} for the complementary-pairs
construction.
The additional $p$ accounts for the independent data copy.

Fix $f$ and put $W_f^{\max\prime}=\max_{\lambda\in\Lambda}\pi_f'(\lambda)$. For either sign,
\begin{align*}
 \pm(\widehat W_f^{\max}-W_f^{\max\prime})
 &\leq\max_{\lambda\in\Lambda}\pm\{\hat\pi_f(\lambda)-\pi_f'(\lambda)\}.
\end{align*}
For the plus sign, this follows from $\max_j x_j-\max_j y_j\leq\max_j(x_j-y_j)$. For the minus sign, interchange $x$ and $y$. Thus, for $t>0$,
\begin{align*}
 \mathbb E e^{\pm t(\widehat W_f^{\max}-\mathbb EW_f^{\max})}
 &\leq\mathbb E e^{\pm t(\widehat W_f^{\max}-W_f^{\max\prime})}\\
 &\leq\sum_{\lambda\in\Lambda}
       \mathbb E e^{\pm t\{\hat\pi_f(\lambda)-\pi_f'(\lambda)\}}
 \leq K e^{(2p+1/B)t^2/8}.
\end{align*}
The first inequality follows from Jensen's inequality conditional on $\widehat W_f^{\max}$, since $W_f^{\max\prime}$ is independent of $\widehat W_f^{\max}$ and has mean $\mathbb EW_f^{\max}$. The second uses the preceding maximum inequality and $e^{\max_j x_j}\leq\sum_j e^{x_j}$, and the last follows from \cref{eq:path-difference-mgf}. Markov's inequality with $t=4u/(2p+1/B)$ gives
\begin{align*}
 \Pr\{\pm(\widehat W_f^{\max}-\mathbb EW_f^{\max})\geq u\}
 &\leq K e^{-tu+(2p+1/B)t^2/8}=K e^{-2u^2/(2p+1/B)},\qquad u>0.
\end{align*}
For $\Delta_f^{\max}>0$, use the upper-tail bound when $\mathbb EW_f^{\max}<\tau$ and the lower-tail bound when $\mathbb EW_f^{\max}>\tau$, with $u=\Delta_f^{\max}$. These bound selection in the first case and omission in the second. Truncating at one proves \cref{eq:mb-error}. If $\Delta_f^{\max}=0$, the bound is immediate. Finally, \cref{eq:numerator} bounds the selection variance by $r_f^{\mathrm{MB}}$; averaging over features and substituting into \cref{eq:nogueira} proves the stability guarantee.
\end{proof}

\subsection{Integrated path stability selection}\label{app:ipss-sub}

The following proposition gives a stability bound for
integrated path stability selection \citep{melikechi2025ipss}.

\begin{prop}\label[prop]{prop:ipss}
Under the assumptions stated at the beginning of
\cref{app:mb-sub}, let $\mu$ be a fixed probability measure on a Borel parameter set $\Lambda\subseteq\mathbb R$ and $h:[0,1]\to[0,1]$ an $L_h$-Lipschitz transform with $L_h>0$. Put $W_f=\int_\Lambda h(\pi_f(\lambda))\,\mu(d\lambda)$, $\widehat W_f=\int_\Lambda h(\hat\pi_f(\lambda))\,\mu(d\lambda)$, $\Delta_f^{\mathrm{IPSS}}=|\mathbb EW_f-\tau|$, and $\bar\theta=d^{-1}\sum_f\Pr(\widehat W_f\geq\tau)$. If $0<\bar\theta<1$, then
\begin{align*}
 \Phi
 &\geq1-\frac{\frac1d\sum_{f=1}^d r_f^{\mathrm{IPSS}}}{\bar\theta(1-\bar\theta)},
\end{align*}
where $\Phi$ is the index of the IPSS selector and $r_f^{\mathrm{IPSS}}=\min\{1,2e^{-2(\Delta_f^{\mathrm{IPSS}})^2/(L_h^2(2p+1/B))}\}$.
\end{prop}

\begin{proof}
We first show that, for each $f$,
\begin{align}\label{eq:ipss-gridfree}
 \Pr\big(\1\{\widehat W_f\geq\tau\}\neq\1\{\mathbb EW_f>\tau\}\big)
 &\leq r_f^{\mathrm{IPSS}}.
\end{align}
Fix $f$, let $\pi_f'$ be as in the proof of \cref{prop:mb}, and put $W_f'=\int_\Lambda h(\pi_f'(\lambda))\,\mu(d\lambda)$ and $X_\lambda=\hat\pi_f(\lambda)-\pi_f'(\lambda)$. For either sign, the Lipschitz property gives $\pm(\widehat W_f-W_f')\leq L_h\int_\Lambda|X_\lambda|\,\mu(d\lambda)$. Hence, for $t>0$,
\begin{align*}
 \mathbb E e^{\pm t(\widehat W_f-\mathbb EW_f)}
 &\leq\mathbb E e^{\pm t(\widehat W_f-W_f')}\\
 &\leq\int_\Lambda\mathbb E e^{tL_h|X_\lambda|}\,\mu(d\lambda)\\
 &\leq\int_\Lambda\left(\mathbb E e^{tL_hX_\lambda}
                  +\mathbb E e^{-tL_hX_\lambda}\right)\mu(d\lambda)
 \leq2e^{L_h^2(2p+1/B)t^2/8}.
\end{align*}
The first inequality follows by the same conditional Jensen
argument as in the proof of \cref{prop:mb}.
The second uses the Lipschitz bound followed by Jensen's inequality for the probability measure $\mu$; Tonelli's theorem permits exchanging expectation and integration. The third uses $e^{a|x|}\leq e^{ax}+e^{-ax}$ for $a\geq0$, and the last follows from \cref{eq:path-difference-mgf}. Markov's inequality with $t=4u/(L_h^2(2p+1/B))$ gives
\begin{align}\label{eq:ipss-path-tail}
 \Pr\{\pm(\widehat W_f-\mathbb EW_f)\geq u\}
 &\leq2e^{-tu+L_h^2(2p+1/B)t^2/8}=2e^{-2u^2/(L_h^2(2p+1/B))},\qquad u>0.
\end{align}
For $\Delta_f^{\mathrm{IPSS}}>0$, use the upper-tail bound when $\mathbb EW_f<\tau$ and the lower-tail bound when $\mathbb EW_f>\tau$, with $u=\Delta_f^{\mathrm{IPSS}}$. These bound selection and omission, respectively. Truncating at one proves \cref{eq:ipss-gridfree}; for $\Delta_f^{\mathrm{IPSS}}=0$, the bound is immediate. Applying \cref{eq:numerator}, averaging over features, and substituting into \cref{eq:nogueira} proves the stability guarantee.
\end{proof}

The IPSS transforms $h_\ell(x)=(2x-1)^\ell\1\{x\geq1/2\}$,
$\ell\in\{1,2,\ldots\}$, of \citet{melikechi2025ipss}
take values in $[0,1]$ and have Lipschitz constant $2\ell$.

For $x,y\in[0,1]$, the identity
$h_\ell(x)=\max\{2x-1,0\}^\ell$ gives
\begin{align*}
 |h_\ell(x)-h_\ell(y)|
 &\leq\ell\left|\max\{2x-1,0\}
               -\max\{2y-1,0\}\right|\\
 &\leq2\ell|x-y|.
\end{align*}
The first inequality uses that $u\mapsto u^\ell$ is
$\ell$-Lipschitz on $[0,1]$, and the second uses that
$u\mapsto\max\{u,0\}$ is $1$-Lipschitz.

Fix $\delta\in(0,1/2]$ and $\eta\in(0,1)$. If feature $f$ is a $\delta$-near-tie for the IPSS selector, then
\begin{align*}
 \Pr\!\left\{\big|\widehat W_f-\tau\big|
 \leq L_h\sqrt{(2p+1/B)/2}\left(\sqrt{\log(2/\delta)}+\sqrt{\log(4/\eta)}\right)\right\}
 &\geq1-\eta.
\end{align*}
The argument in the proof of \cref{cor:uncertainty-band}
applies with \cref{eq:ipss-path-tail}.
For $\Delta_f^{\mathrm{IPSS}}>0$, the near-tie condition
and the appropriate one-sided bound give
\begin{align*}
 \delta&\leq2e^{-2(\Delta_f^{\mathrm{IPSS}})^2/
 (L_h^2(2p+1/B))},\\
 \Delta_f^{\mathrm{IPSS}}
 &\leq L_h\sqrt{\frac{2p+1/B}{2}\log(2/\delta)}.
\end{align*}
The second inequality follows by taking logarithms and
also holds when $\Delta_f^{\mathrm{IPSS}}=0$.
Applying both tails gives
\begin{align*}
 \Pr\!\left\{|\widehat W_f-\mathbb EW_f|>
 L_h\sqrt{\frac{2p+1/B}{2}\log(4/\eta)}\right\}
 &\leq4e^{-\log(4/\eta)}=\eta.
\end{align*}
The triangle inequality proves the displayed localization bound.

\subsection{Asymptotic stability of path-based rules}\label{app:path-asymptotics}

Consider either the original stability selection
procedure or integrated path stability selection along a
sequence of problems with independent resampling as in
\cref{ass:bagging}\textup{(iv)}. \Cref{prop:mb,prop:ipss}
imply that $\Phi_n\to1$ if
$\sum_f r_{f,n}=o\{d_n\bar\theta_n(1-\bar\theta_n)\}$,
where $r_{f,n}$ is the corresponding $r_f^{\mathrm{MB}}$ or $r_f^{\mathrm{IPSS}}$.
If every gap is at least $\Delta_n$ and $\bar\theta_n$ stays bounded away from zero and one, sufficient conditions are
\begin{align*}
 \frac{2\Delta_n^2}{2p_n+1/B_n}-\log K_n&\longrightarrow\infty
 &&\text{for MB},\\
 \frac{2\Delta_n^2}{L_h^2(2p_n+1/B_n)}&\longrightarrow\infty
 &&\text{for IPSS}.
\end{align*}
Here $K_n$ is the size of the MB grid. If $\bar\theta_n\to0$, it is sufficient that $\sum_f r_{f,n}=o(d_n\bar\theta_n)$, since $1-\bar\theta_n\to1$.

\section{Stability guarantees under other sources of randomness}\label{app:randomness}

We first study stability across repeated runs
on fixed data, then bound the probability
that deleting one observation changes a thresholded
selection decision.
Write $\mathcal D=\bm Z_{1:n}$ and let $\mathcal D_{-i}$
denote the data with observation $i$ removed.

\subsection{Repeated runs on fixed data}\label{app:seed-stability}

To study repeated runs on fixed data, take $Q_n$ to put all its mass on $\{1,\ldots,n\}$. The $B$ fits use the full dataset and i.i.d.\ copies of the internal randomness $\xi$, independent of $\mathcal D$. Then $\pi_f(\mathcal D)=\Pr_\xi\{f\in\hat S(\mathcal D;\xi)\}$, and, conditional on $\mathcal D$, the only randomness is internal. For $B=1$, thresholding returns the original selector's output.

\begin{prop}\label[prop]{prop:seed-stability}
For this procedure, put $\theta_f^\xi(\mathcal D)=\Pr(\hat\pi_f\geq\tau\mid\mathcal D)$ and $\bar\theta^\xi(\mathcal D)=d^{-1}\sum_f\theta_f^\xi(\mathcal D)$. Whenever $0<\bar\theta^\xi(\mathcal D)<1$, let $\Phi^\xi(\mathcal D)$ be the index in \cref{eq:nogueira} computed using these conditional probabilities. Then
\begin{align}\label{eq:seed-stability}
 \Phi^\xi(\mathcal D)&\geq\max\left\{0,\,
 1-\frac{\frac1d\sum_f e^{-2B(\pi_f(\mathcal D)-\tau)^2}}
 {\bar\theta^\xi(\mathcal D)\{1-\bar\theta^\xi(\mathcal D)\}}\right\}.
\end{align}
\end{prop}

\begin{proof}
Fix $\mathcal D$. The $B$ votes are independent Bernoulli
variables with mean $\pi_f(\mathcal D)$.
Let $e_f(\mathcal D)$ be the disagreement probability
with $\1\{\pi_f(\mathcal D)>\tau\}$.
The appropriate one-sided Hoeffding bound gives
\begin{align*}
 e_f(\mathcal D)
 &\leq e^{-2B(\pi_f(\mathcal D)-\tau)^2}.
\end{align*}
When $\pi_f(\mathcal D)=\tau$, the right-hand side is
one and the bound is immediate.
Applying \cref{eq:numerator} conditionally on $\mathcal D$
gives $V(\theta_f^\xi(\mathcal D))\leq e_f(\mathcal D)$.
Averaging over features and substituting into the conditional
stability index proves \cref{eq:seed-stability}, since
concavity of $V$ implies $\Phi^\xi(\mathcal D)\geq0$.
\end{proof}

For stability across datasets,
$\theta_f^{\mathrm{bag}}=\mathbb E[\theta_f^\xi(\mathcal D)]$.
If $0<\bar\theta^{\mathrm{bag}}<1$, we apply the law of
total variance to each final selection indicator,
average over features, and substitute into
\cref{eq:nogueira} to obtain
\begin{align*}
 1-\Phi^{\mathrm{bag}}
 &=\frac{\frac1d\sum_f\mathbb E[V(\theta_f^\xi(\mathcal D))]
       +\frac1d\sum_f\mathrm{Var}\{\theta_f^\xi(\mathcal D)\}}
       {\bar\theta^{\mathrm{bag}}(1-\bar\theta^{\mathrm{bag}})}.
\end{align*}
The two terms in the numerator measure variability from the internal randomness conditional on the data and variability of $\theta_f^\xi(\mathcal D)$ across datasets, respectively.

\subsection{Leave-one-out stability}\label{app:loo}

We apply \cref{lem:concentration} to bound the probability that deleting one observation changes a thresholded selection decision. The resampling design after deletion is obtained by conditioning on omission of the removed observation \citep{soloff2024bagging,soloff2024resampling}.

\begin{prop}\label[prop]{prop:loo}
Under \cref{ass:bagging}, suppose $n\geq2$ and $p<1$. For each $i$, let $Q_n^{(-i)}$ be the conditional law of $R\sim Q_n$ given $i\notin R$, and put
\begin{align*}
 p^{(-i)}&=\max_{j\ne i}\Pr_{R\sim Q_n}(j\in R\mid i\notin R).
\end{align*}
Apply the same base selector to $\mathcal D_{-i}$ using $B$ i.i.d.\ draws from $Q_n^{(-i)}$ and independent copies of the internal randomness as in \cref{ass:bagging}. Denote the resulting estimated conditional selection probability by $\hat\pi_f^{(-i)}$ and use the same threshold $\tau$. The resamples and internal randomness of the full-data and deleted-data runs may be coupled, provided each run satisfies these marginal requirements.
With $\Delta_f$ as in \cref{thm:explicit},
\begin{align}\label{eq:loo-disagreement}
 \Pr\big(\1\{\hat\pi_f\geq\tau\}\ne\1\{\hat\pi_f^{(-i)}\geq\tau\}\big)
 &\leq r_{fi}^{\mathrm{LOO}},\\
 r_{fi}^{\mathrm{LOO}}
 &:=\min\left\{1,\,
 e^{-2\Delta_f^2/(p+1/B)}
 +e^{-2(\Delta_f-p_i)_+^2/(p^{(-i)}+1/B)}\right\}.\notag
\end{align}
Consequently, for $\hat S_{\mathrm{bag}}^{(-i)}=\{f:\hat\pi_f^{(-i)}\geq\tau\}$,
\begin{align*}
 \frac1d\mathbb E\big|\hat S_{\mathrm{bag}}\mathbin{\triangle}\hat S_{\mathrm{bag}}^{(-i)}\big|
 &\leq\frac1d\sum_{f=1}^d r_{fi}^{\mathrm{LOO}}.
\end{align*}
Under SRS with i.i.d.\ observations and $1\leq m\leq n-1$, both bounds hold with $r_{fi}^{\mathrm{LOO}}$ replaced by $\min\{1,2e^{-2\Delta_f^2/(m/(n-1)+1/B)}\}$.
\end{prop}

Since $m/n\leq m/(n-1)\leq2m/n$ for $n\geq2$, the deletion disagreement probability under SRS tends to zero whenever $\Delta_f^2/(m/n+1/B)\to\infty$, the same featurewise separation condition used for reproducibility across independent datasets.

\begin{proof}
Let $\pi_f^{(-i)}(\mathcal D_{-i})$ be the conditional selection probability under $Q_n^{(-i)}$, and write $\mu_f^{(-i)}=\mathbb E\pi_f^{(-i)}$. If $p_i>0$, let $\pi_f^{(+i)}(\mathcal D)$ be the conditional selection probability given $i\in R$. The base selector uses only its supplied subsample, so
\begin{align*}
 \pi_f&=(1-p_i)\pi_f^{(-i)}+p_i\pi_f^{(+i)}.
\end{align*}
Both conditional probabilities lie in $[0,1]$, giving $|\pi_f-\pi_f^{(-i)}|\leq p_i$. The same inequality holds when $p_i=0$, since then $\pi_f=\pi_f^{(-i)}$. Taking expectations yields $|\mu_f-\mu_f^{(-i)}|\leq p_i$.
If $\Delta_f\leq p_i$, the right-hand side of \cref{eq:loo-disagreement} is one. Otherwise, $\mu_f$ and $\mu_f^{(-i)}$ lie strictly on the same side of $\tau$, and $|\mu_f^{(-i)}-\tau|\geq\Delta_f-p_i$. Put $y_f=\1\{\mu_f>\tau\}$. Applying the appropriate one-sided bound in \cref{lem:concentration} to each run gives
\begin{align*}
 \Pr\big(\1\{\hat\pi_f\geq\tau\}\ne y_f\big)
 &\leq e^{-2\Delta_f^2/(p+1/B)},\\
 \Pr\big(\1\{\hat\pi_f^{(-i)}\geq\tau\}\ne y_f\big)
 &\leq e^{-2(\Delta_f-p_i)^2/(p^{(-i)}+1/B)}.
\end{align*}
The second application is valid because the remaining observations are independent and $Q_n^{(-i)}$ is data-independent. If the two decisions differ, at least one differs from $y_f$. A union bound proves \cref{eq:loo-disagreement}, and summing the featurewise disagreement indicators proves the bound on the expected fraction of changed selections.

Under SRS with $1\leq m\leq n-1$, $Q_n^{(-i)}$ is uniform over size-$m$ subsets of the remaining observations, so $p=m/n$ and $p^{(-i)}=m/(n-1)$. If the observations are also identically distributed, a size-$m$ subsample has the same distribution before and after deletion, giving $\mu_f^{(-i)}=\mu_f$. For $\Delta_f>0$, the two one-sided bounds above then hold with the common gap $\Delta_f$, and since $p\leq p^{(-i)}$, each is at most $e^{-2\Delta_f^2/(m/(n-1)+1/B)}$. The union bound and the sum over features give the SRS bounds.
\end{proof}

\section{Additional simulation results}\label{app:simulations}

All results in this section except those in \cref{app:graded} are from the simulation experiments described in \cref{sec:simulations} of the main text. \cref{app:implementation} compares six methods that target an FDR, \cref{app:sensitivity} varies the number of resamples and the subsampling fraction, \cref{app:other-randomness-sims} measures stability under reruns and the deletion of one observation, \cref{app:graded} uses signals of graded strength and Gaussian mean thresholding, and \cref{app:other-settings} changes the residuals and the dimension.

\subsection{Methods that target an FDR}\label{app:implementation}

On the datasets of \cref{sec:simulations}, we compare six methods that select features at a target FDR: the Benjamini--Hochberg procedure (BH) \citep{benjamini1995}, knockoffs \citep{barber2015knockoffs,candes2018panning}, derandomized knockoffs \citep{ren2024derandomised}, and the stability selection methods MB, CPSS, and IPSS of \cref{sec:ss}. At each target FDR $q\in\{0,0.01,\ldots,0.5\}$, they select features as follows.
\begin{itemize}
\item \textit{BH}: the Benjamini--Hochberg procedure at level $q$, applied to the $p$-values of the ordinary least squares fit with an intercept.

\item \textit{Knockoffs}: Gaussian model-X knockoffs \citep{candes2018panning} constructed from the known covariance of the features by semidefinite programming, Lasso coefficient-difference statistics with the penalty chosen by five-fold cross-validation, and the knockoff+ threshold at level $q$ \citep{barber2015knockoffs}, as implemented in the R package \texttt{knockoff}. For yeast genotypes, we construct approximate Gaussian knockoffs using the correlation matrix of the loci over all segregants.

\item \textit{Derandomized knockoffs}: $50$ knockoff copies as above, each with the early-stopped knockoff+ threshold at level $q/2$. The resulting e-values are averaged over the copies and passed to the e-BH procedure at level $q$ \citep{ren2024derandomised}.

\item \textit{MB and CPSS}: Lasso stability paths over $50$ complementary pairs of half-samples and $25$ penalty values. For each target value of $\mathbb{E}[\mathrm{FP}]$ in $\{0.25,0.5,\ldots,10\}$, the error bound of \citet{meinshausen2010} (MB) or the $r$-concave bound of \citet{shah2013} (CPSS) with threshold $0.75$ gives an average number of selected features, the path is truncated before the penalty value at which the average number of selected features is closest to it, and a feature is selected if its estimated conditional selection probability reaches $0.75$ on the truncated path. Let $t_f$ be the smallest target $\mathbb{E}[\mathrm{FP}]$ at which feature $f$ is selected, and $t_f=d$ if $f$ is never selected. The $q$-value of feature $f$ is estimated by $\min_{t\geq t_f}t/|\{f':t_{f'}\leq t\}|$ \citep{melikechi2025nonparametric}, and the features with $q$-value at most $q$ are selected.

\item \textit{IPSS}: the \texttt{ipss} package with the Lasso and its default settings ($50$ complementary pairs and $25$ penalty values). Features with $q$-value at most $q$ are selected \citep{melikechi2025ipss}.
\end{itemize}

\begin{figure}
\includegraphics[width=0.85\textwidth]{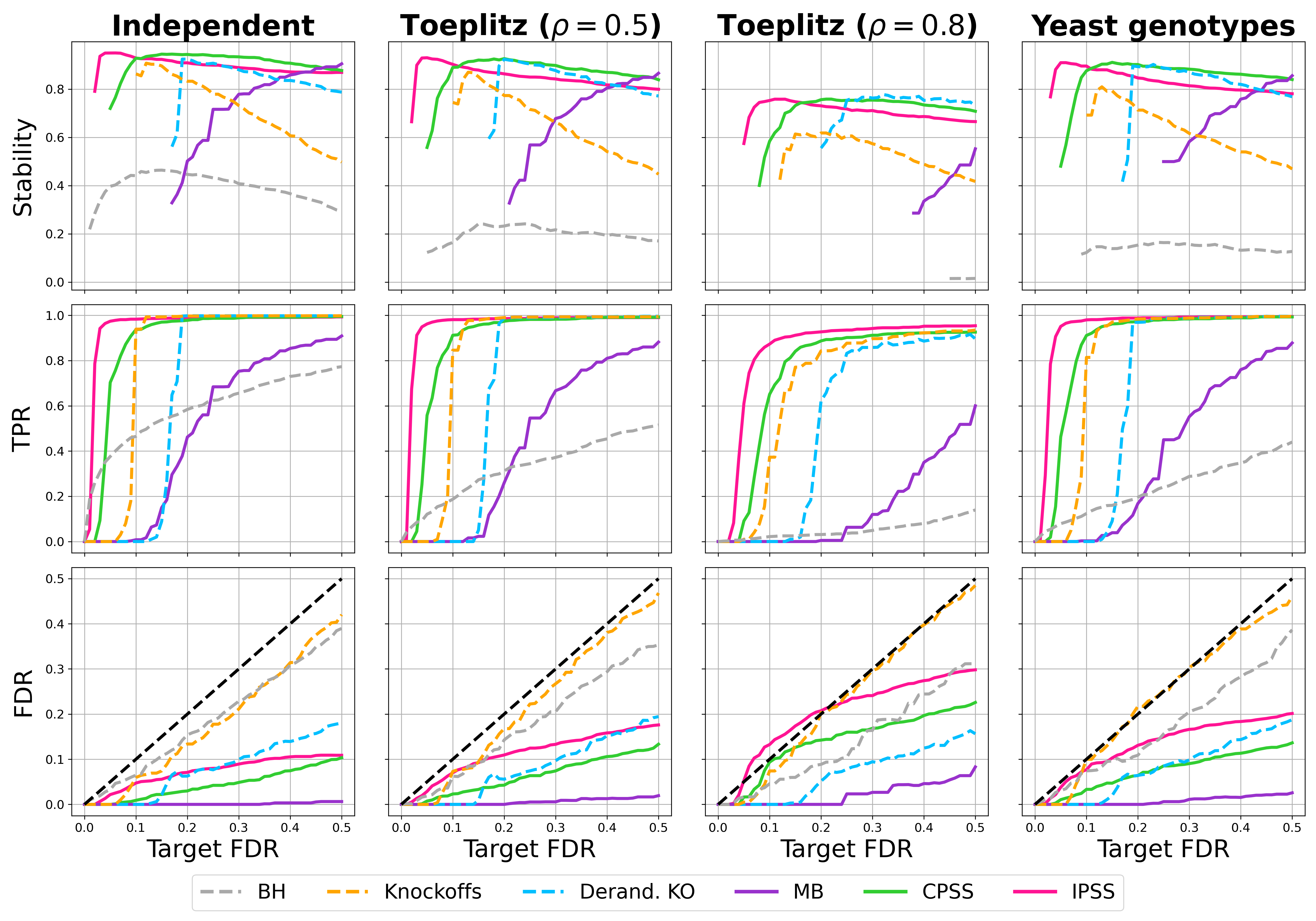}%
\caption{\textit{Selection at the same target FDR}. Stability (top), TPR (middle), and empirical FDR (bottom) against the target FDR in the four designs (columns). Solid lines show methods built on subsampling, and dashed lines show methods fitted on the full data. BH is the Benjamini--Hochberg procedure, and Derand.\ KO is derandomized knockoffs. Stability is not shown where more than half of the datasets give an empty selection. The dashed black line represents perfect FDR calibration. Standard errors are at most $0.05$.}
\label{fig:method_comparison}
\end{figure}

The results in \cref{fig:method_comparison} show that, with independent features and a target FDR of $0.2$, CPSS, derandomized knockoffs, and IPSS have stability $0.94$, $0.92$, and $0.91$, respectively, and empirical FDR below $0.08$. By contrast, the stability of knockoffs and BH is $0.83$ and $0.45$, respectively, and BH selects $58\%$ of the signal features. IPSS and knockoffs both select at least $99\%$ of the signal features at this target, but IPSS is more stable and has empirical FDR $0.07$, against $0.13$ for knockoffs. MB is overly conservative: it makes no false discoveries but selects $46\%$ of the signal features, with stability $0.50$. This is because its error bound is looser than those of CPSS and IPSS \citep{shah2013,melikechi2025ipss}.

With $\rho=0.8$, every method is less stable than with independent features, and no method exceeds a stability of $0.78$ at any target FDR. With yeast genotypes, CPSS, derandomized knockoffs, and IPSS have stability $0.90$, $0.89$, and $0.85$, respectively, at a target FDR of $0.2$, compared with $0.71$ for knockoffs and $0.15$ for BH. At this target, MB selects nothing on $65$ of the $100$ datasets, so its stability is not shown.

\subsection{Number of resamples and subsampling fraction}\label{app:sensitivity}

\begin{figure}
\includegraphics[width=0.85\textwidth]{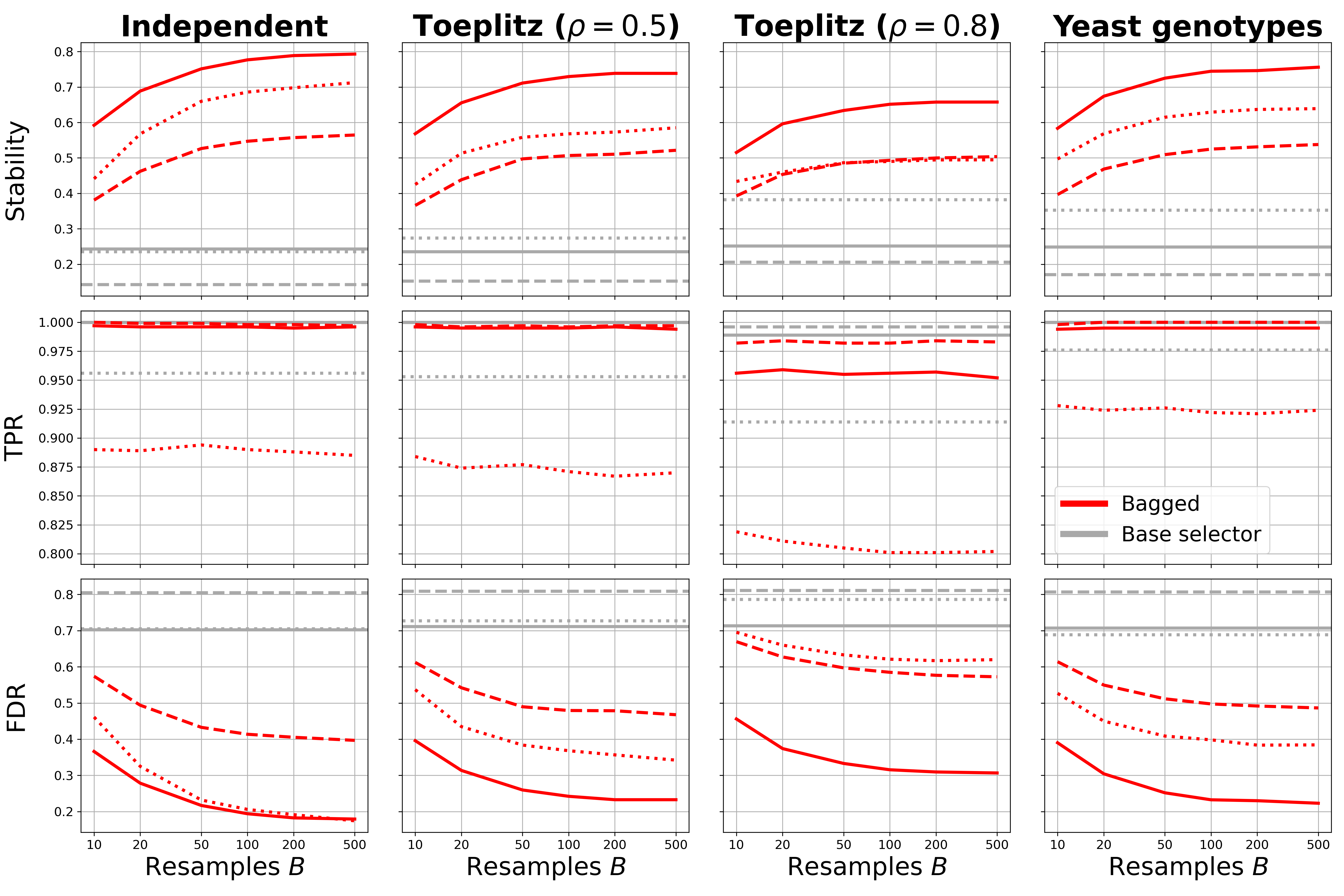}%
\caption{\textit{Number of resamples}. Stability (top), TPR (middle), and empirical FDR (bottom) against the number of resamples $B$ in the designs (columns) of \cref{tab:regression_table}, for each base selector bagged with $m=n/2$ (red) and fitted once on the full data (gray horizontal lines). Solid, dashed, and dotted lines correspond to the Lasso, the elastic net, and the random forest, respectively. The values at $B=100$ are those of \cref{tab:regression_table}. The horizontal axis is on a log scale. Standard errors are at most $0.02$.}
\label{fig:regression_B}
\end{figure}

\begin{figure}
\includegraphics[width=0.85\textwidth]{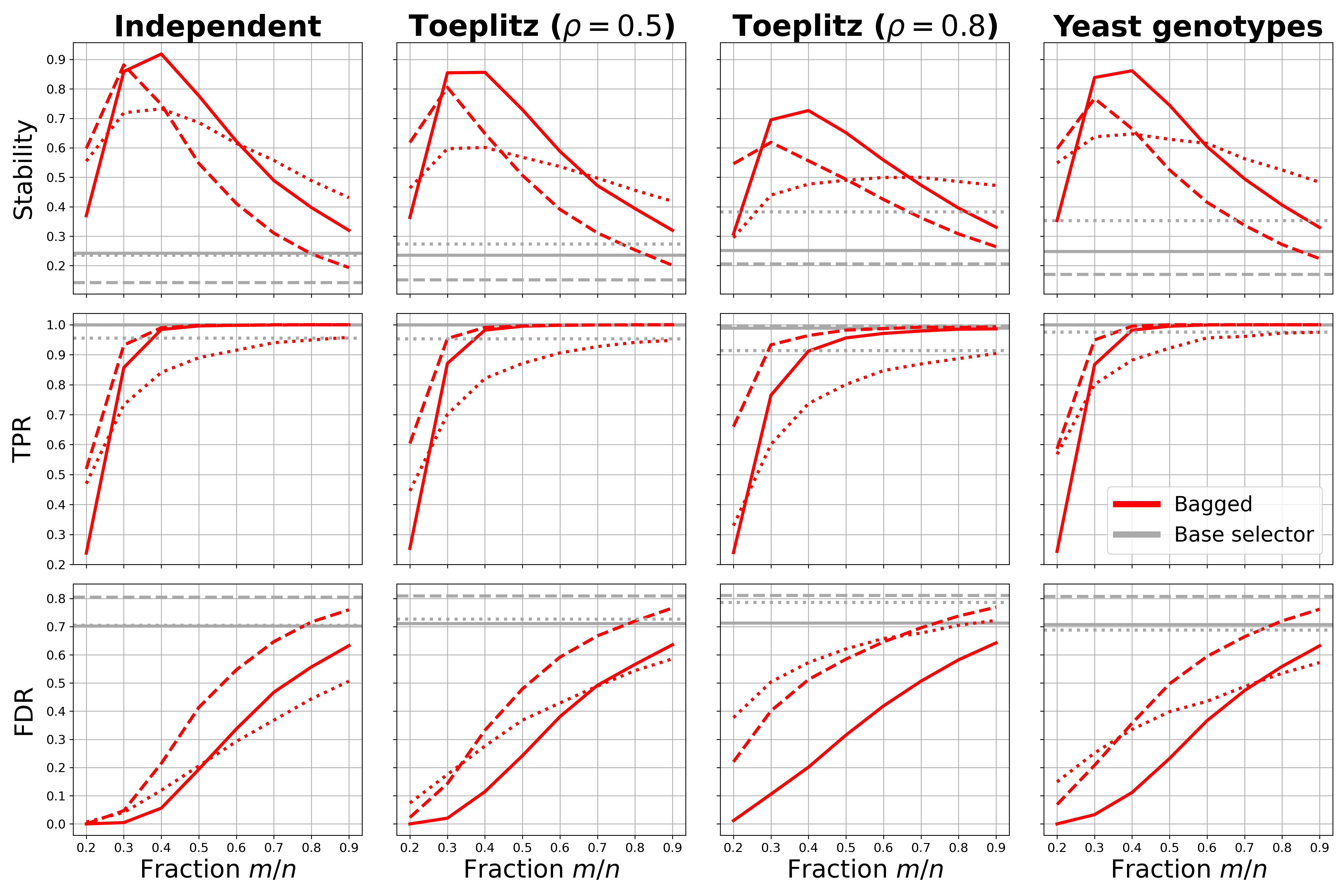}%
\caption{\textit{Subsampling fraction}. As in \cref{fig:regression_B}, but with $B=100$ and against the subsampling fraction $m/n$ on a linear scale. The values at $m/n=0.5$ are those of \cref{tab:regression_table}. Standard errors are at most $0.03$.}
\label{fig:regression_m}
\end{figure}

We ran the bagged selectors of \cref{tab:regression_table} with $B\in\{10,20,50,100,200,500\}$, using the first $B$ subsamples of one sequence (\cref{fig:regression_B}), and with subsampling fractions $m/n\in\{0.2,0.3,\ldots,0.9\}$ at $B=100$ (\cref{fig:regression_m}).

The results in \cref{fig:regression_B} show that stability increases up to $B=100$ and changes little thereafter. For the Lasso, stability increases from between $0.51$ and $0.60$ at $B=10$ to between $0.65$ and $0.78$ at $B=100$ in the four designs, and changes by less than $0.02$ from $B=100$ to $B=500$. Every bagged selector is more stable than its base selector even at $B=10$, and the TPR changes by less than $0.02$ over $B$.

The results in \cref{fig:regression_m} show that bagging is more stable than the base selector at every subsampling fraction in every design, except for the random forest at $m/n=0.2$ with $\rho=0.8$. Larger fractions generally raise both the TPR and the empirical FDR. For example, as $m/n$ increases from $0.2$ to $0.9$ with independent features, the TPR of the bagged Lasso increases from $0.23$ to $1.00$ and its empirical FDR from $0.00$ to $0.63$. In all four designs, stability is highest at $m/n=0.4$ for the Lasso and at $m/n=0.3$ for the elastic net, and it decreases at smaller fractions. This is because, at fixed $n$, a smaller $m$ also lowers the marginal selection probabilities $\mu_f$ of the signal features toward and below $\tau$.

\begin{figure}
\includegraphics[width=0.85\textwidth]{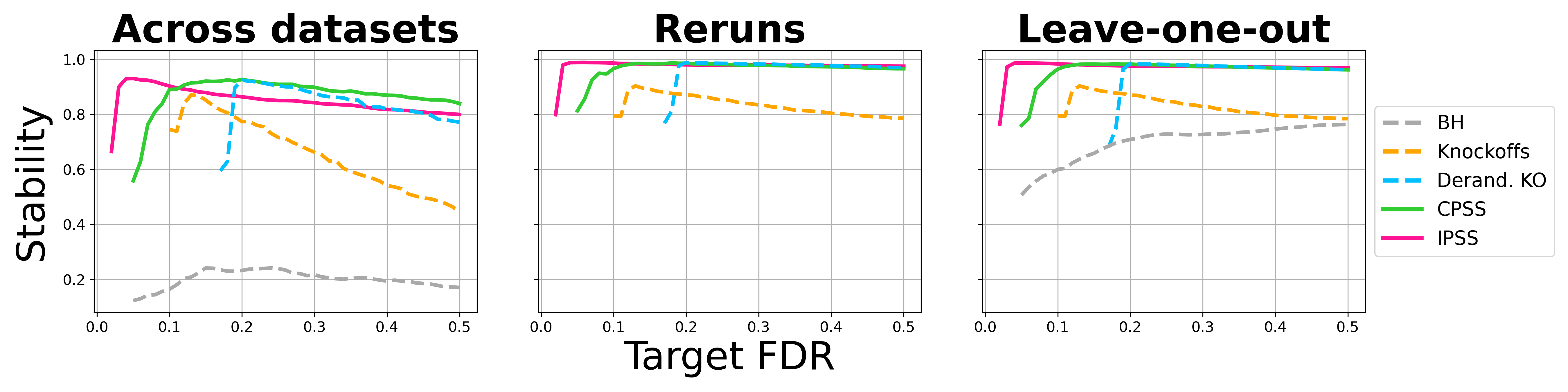}%
\caption{\textit{Stability under other sources of randomness}. Stability against the target FDR in the Toeplitz design with $\rho=0.5$. (\textit{Left}) Across datasets, as in the second column of \cref{fig:method_comparison} but without MB. (\textit{Middle}) Across reruns with different seeds on the same dataset. (\textit{Right}) Across the run on a dataset and the $n$ runs that each leave out one of its observations, each with a new seed. The middle and right panels average over the datasets on which stability is defined and do not show stability where more than half of the runs give an empty selection. BH uses no random numbers and is not shown in the middle panel. Otherwise as in \cref{fig:method_comparison}. Standard errors are at most $0.05$.}
\label{fig:other_randomness}
\end{figure}

\subsection{Other sources of randomness}\label{app:other-randomness-sims}

\cref{app:randomness} bounds stability under reruns of a randomized selector on fixed data and under the deletion of one observation. We measure stability under both in the Toeplitz design with $\rho=0.5$ for the methods of \cref{fig:method_comparison} other than MB (\cref{fig:other_randomness}). On each dataset, every method that uses random numbers is run $20$ times with different seeds, and every method is run once without each of the $250$ observations, with a new seed for each run.

The results in \cref{fig:other_randomness} show that, at a target FDR of $0.2$, derandomized knockoffs, CPSS, and IPSS have stability $0.86$ to $0.93$ across datasets and $0.97$ to $0.99$ under reruns and under deletion. For these methods, changing the dataset thus lowers stability far more than rerunning the method or deleting one observation. By contrast, knockoffs have stability $0.79$ to $0.91$ under reruns at targets $0.1$ to $0.3$. This is because each run uses one random knockoff copy and one random cross-validation split, which change the selection even on fixed data. BH uses no random numbers, and its stability under deletion is $0.59$ to $0.73$ at targets $0.1$ to $0.3$.

\subsection{Near-ties and asymptotic stability}\label{app:graded}

\begin{figure}
\includegraphics[width=0.85\textwidth]{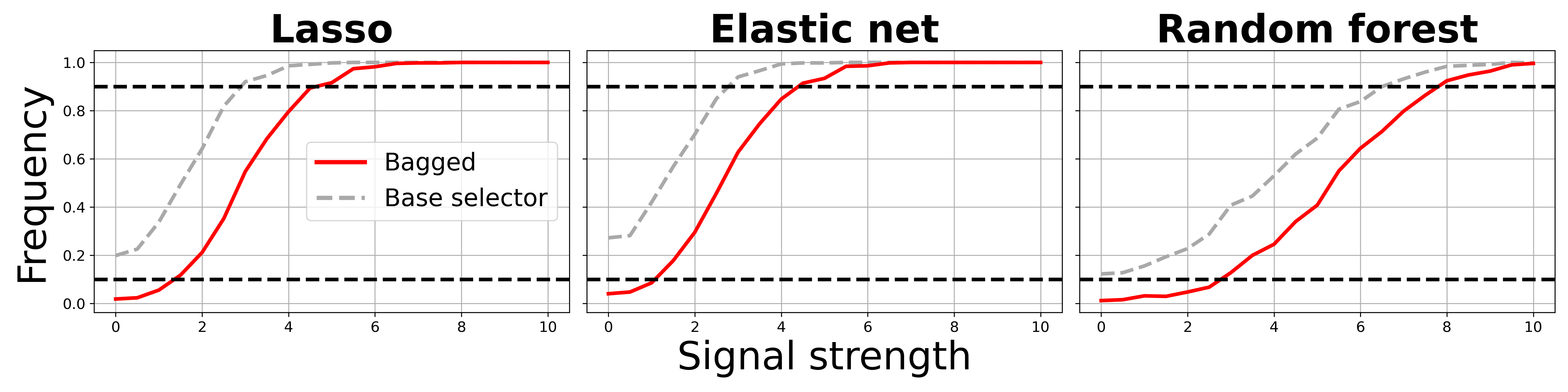}%
\caption{\textit{Signals of graded strength}. Selection frequency of each signal feature against its signal strength $\sqrt n|\beta^*_j|/\sigma$. The value at $0$ is the mean over the null features. Each column corresponds to one base selector, fitted once on the full data (dashed) and bagged with $m=n/2$ (solid). The dashed black lines mark selection frequencies $0.1$ and $0.9$, at or between which a feature is an empirical $0.1$-near-tie (\cref{def:neartie}). Standard errors are at most $0.03$.}
\label{fig:limit}
\end{figure}

\textit{Signals of graded strength.} To see which decisions remain uncertain, we simulate $M=500$ datasets from the regression model of \cref{sec:simulations} with $n=250$ observations, $d=200$ independent standard normal features, $\sigma=1$, and $20$ signal features whose strengths $\sqrt n|\beta^*_j|/\sigma$ are $0.5,1,\ldots,10$, in random order and with random signs. As in \cref{sec:simulations}, $\bm\beta^*$ is drawn once and held fixed. Each base selector is bagged as in \cref{sec:simulations}. \cref{fig:limit} shows, for each base selector fitted once and bagged, the selection frequency of each signal feature against its strength, together with the mean frequency of the $180$ null features. As in \cref{def:neartie}, a feature is an \textit{empirical $0.1$-near-tie} if its selection frequency is in $[0.1,0.9]$.

The base Lasso, elastic net, and random forest each have $185$ near-ties, of which $180$, $180$, and $172$, respectively, are null features. Their bagged versions have $7$, $6$, and $10$ near-ties, all of them signals. After bagging, the frequency curves shift toward stronger signals. Every bagged selector still has near-ties among the signals of intermediate strength, consistent with \cref{sec:impossibility}.

\textit{Gaussian mean thresholding.} We bag the base selector of the construction of \cref{thm:optimality}, which, with $\bm Z_i\sim\mathcal N_d(\bm b,\bm I_d)$, selects feature $f$ on a subsample $A$ if $\sum_{i\in A}Z_{if}\geq0$. We set $b_f=m_n^{-1/2}\Phi_{\mathrm{std}}^{-1}(\mu_f)$ with $m_n=\sqrt n$, so that $\mu_f$ is the marginal selection probability on subsamples of size $\sqrt n$, and take $n=100\cdot4^k$ for $k=0,\ldots,6$ and $M=500$ datasets for each $n$. We consider two settings:
\begin{itemize}
\item \textit{Dense}: $d=1000$, with $500$ features at $\mu_f=0.5$ and $s_n=500$ at $\mu_f=0.7$, so that every gap equals $\Delta=0.1$.
\item \textit{Sparse}: $d_n=50\sqrt n$, with $s_n=25(n/100)^{1/4}$ (rounded) features at $\mu_f=0.8$, four at $\mu_f=\tau$, and the rest at $\mu_f=0.4$, so that $\Delta_n=0.2$ and $r_n=4$ in \cref{cor:route1}.
\end{itemize}
The subsample size is $m=\sqrt n$ or $n/2$, the number of resamples is $B=\sqrt n$ or $10$, and $\tau=0.6$. With $B=10$, bagging uses the first ten of the $\sqrt n$ subsamples. Since the selections depend on the data only through the subsample sums, we draw these sums directly from their joint normal distribution given the subsamples.

\begin{figure}
\includegraphics[width=0.85\textwidth]{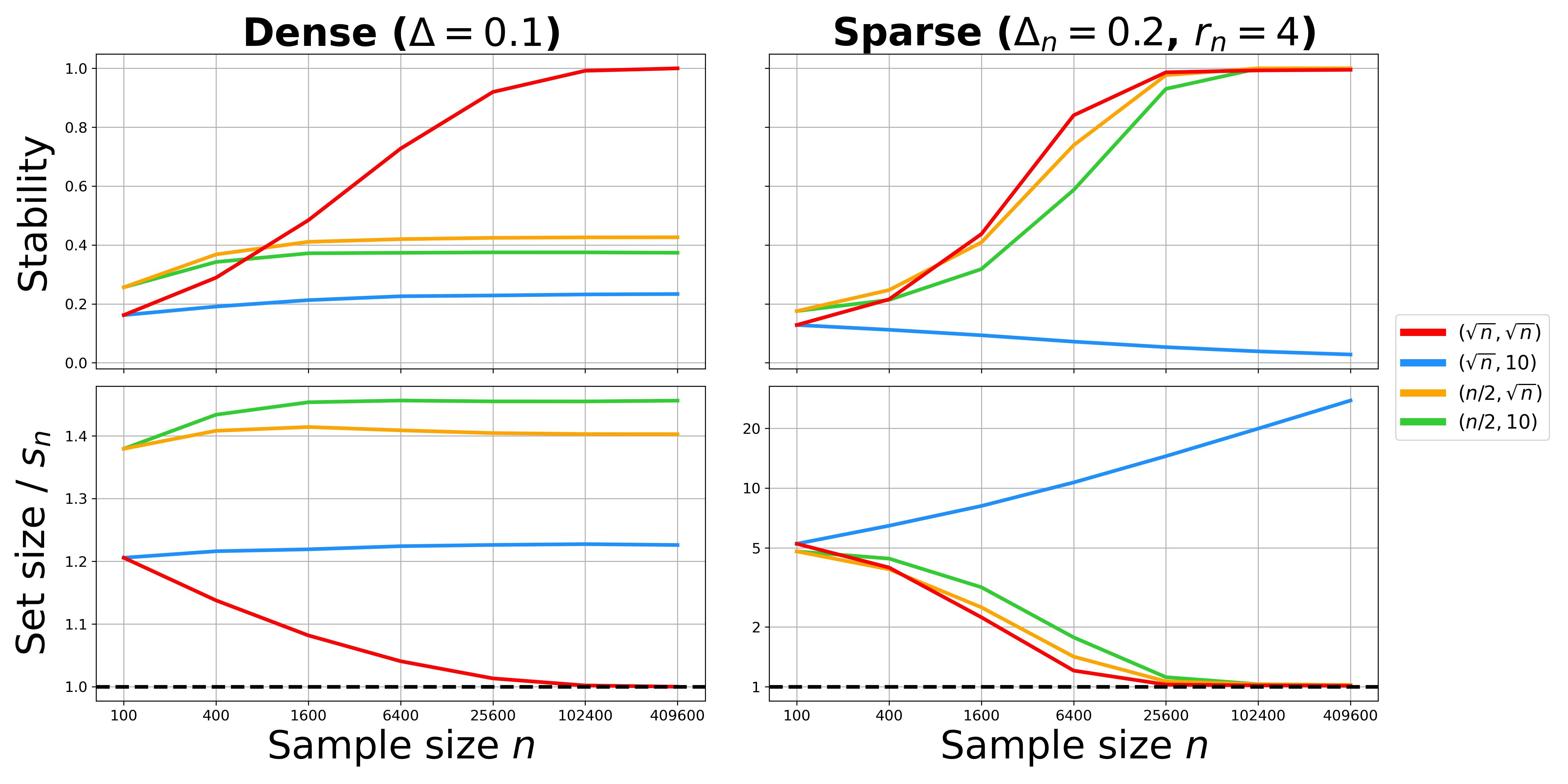}%
\caption{\textit{Gaussian mean thresholding}. Stability (top) and mean selected-set size divided by $s_n$ (bottom) against $n$ in the dense (left) and sparse (right) settings. The legend gives the subsample size and the number of resamples as $(m,B)$. The dashed black line marks a set size of $s_n$. The horizontal axes and the vertical axis of the bottom right panel are on a log scale. Standard errors are at most $0.02$.}
\label{fig:gaussian_mechanism}
\end{figure}

\cref{fig:gaussian_mechanism} shows the results. With $(m,B)=(\sqrt n,\sqrt n)$, so that $p=n^{-1/2}\to0$ and $B\to\infty$, stability increases to at least $0.995$ in both settings by $n=409{,}600$, and the mean selected-set size divided by $s_n$ approaches $1$. In the dense setting, the other schemes level off at $0.23$ for $(\sqrt n,10)$, $0.43$ for $(n/2,\sqrt n)$, and $0.37$ for $(n/2,10)$. This is because the features with $b_f=0$ keep $\mu_f=0.5$ at every $m$, so that asymptotic stability requires both $p\to0$ and $B\to\infty$, consistent with \cref{thm:optimality}.

In the sparse setting, with $m=n/2$, stability tends to $1$ for both values of $B$. This is because no feature has $b_f=0$, so every marginal selection probability approaches $0$ or $1$ exponentially fast in $\sqrt n$, while $d_n$ grows only as $\sqrt n$. By contrast, with $(\sqrt n,10)$, stability falls from $0.13$ to $0.03$, and the mean selected-set size grows to $27.6$ times $s_n$. This is because each feature at $\mu_f=0.4$ reaches $6$ of $10$ votes with probability about $0.17$, while the number of such features grows faster than $s_n$. At $n=409{,}600$ with $(\sqrt n,\sqrt n)$, the features at $\mu_f=0.4$ and $0.8$ are never and always selected, respectively, while the four features at $\mu_f=\tau$ are selected on $50\%$ of the datasets on average. Even though these near-ties persist, stability approaches $1$, consistent with \cref{cor:route1}.

\subsection{Other settings}\label{app:other-settings}

\cref{tab:regression_t3,tab:regression_d1000} show results when the setup of \cref{sec:simulations} is modified.
\begin{table}[htbp]
\centering
\begin{tabular}{lcccc}
\toprule
 & \multicolumn{2}{c}{Base} & \multicolumn{2}{c}{Bagged} \\
\cmidrule(lr){2-3}\cmidrule(lr){4-5}
Selector & Stability & FDR / TPR & Stability & FDR / TPR \\
\midrule
\multicolumn{5}{l}{\textit{Independent}} \\
Lasso & $0.23$ ($0.008$) & $0.71$ / $1.00$ & $\mathbf{0.77}$ ($0.013$) & $0.20$ / $0.99$ \\
Elastic net & $0.13$ ($0.005$) & $0.81$ / $1.00$ & $\mathbf{0.53}$ ($0.011$) & $0.42$ / $1.00$ \\
Random forest & $0.25$ ($0.007$) & $0.69$ / $0.97$ & $\mathbf{0.67}$ ($0.013$) & $0.22$ / $0.90$ \\
\midrule
\multicolumn{5}{l}{\textit{Toeplitz ($\rho=0.5$)}} \\
Lasso & $0.22$ ($0.008$) & $0.72$ / $1.00$ & $\mathbf{0.72}$ ($0.013$) & $0.24$ / $0.98$ \\
Elastic net & $0.14$ ($0.004$) & $0.82$ / $1.00$ & $\mathbf{0.50}$ ($0.008$) & $0.47$ / $0.99$ \\
Random forest & $0.28$ ($0.007$) & $0.72$ / $0.95$ & $\mathbf{0.59}$ ($0.011$) & $0.35$ / $0.89$ \\
\midrule
\multicolumn{5}{l}{\textit{Toeplitz ($\rho=0.8$)}} \\
Lasso & $0.24$ ($0.009$) & $0.72$ / $0.99$ & $\mathbf{0.66}$ ($0.012$) & $0.30$ / $0.95$ \\
Elastic net & $0.19$ ($0.007$) & $0.81$ / $1.00$ & $\mathbf{0.50}$ ($0.008$) & $0.57$ / $0.98$ \\
Random forest & $0.38$ ($0.007$) & $0.78$ / $0.91$ & $\mathbf{0.51}$ ($0.008$) & $0.62$ / $0.80$ \\
\midrule
\multicolumn{5}{l}{\textit{Yeast genotypes}} \\
Lasso & $0.24$ ($0.008$) & $0.70$ / $1.00$ & $\mathbf{0.74}$ ($0.012$) & $0.22$ / $0.98$ \\
Elastic net & $0.16$ ($0.006$) & $0.81$ / $1.00$ & $\mathbf{0.54}$ ($0.010$) & $0.47$ / $0.99$ \\
Random forest & $0.38$ ($0.009$) & $0.68$ / $0.98$ & $\mathbf{0.66}$ ($0.009$) & $0.38$ / $0.94$ \\
\bottomrule
\end{tabular}
\caption{\textit{Heavy-tailed residuals}. Student's $t$ residuals with $3$ degrees of freedom, scaled to variance $\sigma^2$, in place of normal residuals; otherwise as in \cref{tab:regression_table}. Standard errors of the FDR and TPR are at most $0.02$.}
\label{tab:regression_t3}
\end{table}
\begin{table}[htbp]
\centering
\begin{tabular}{lcccc}
\toprule
 & \multicolumn{2}{c}{Base} & \multicolumn{2}{c}{Bagged} \\
\cmidrule(lr){2-3}\cmidrule(lr){4-5}
Selector & Stability & FDR / TPR & Stability & FDR / TPR \\
\midrule
\multicolumn{5}{l}{\textit{Independent}} \\
Lasso & $0.20$ ($0.005$) & $0.77$ / $1.00$ & $\mathbf{0.83}$ ($0.008$) & $0.13$ / $0.96$ \\
Elastic net & $0.11$ ($0.003$) & $0.87$ / $1.00$ & $\mathbf{0.62}$ ($0.008$) & $0.35$ / $0.97$ \\
Random forest & $0.05$ ($0.001$) & $0.93$ / $0.93$ & $\mathbf{0.46}$ ($0.008$) & $0.44$ / $0.83$ \\
\midrule
\multicolumn{5}{l}{\textit{Toeplitz ($\rho=0.5$)}} \\
Lasso & $0.20$ ($0.005$) & $0.77$ / $1.00$ & $\mathbf{0.79}$ ($0.008$) & $0.16$ / $0.93$ \\
Elastic net & $0.12$ ($0.003$) & $0.87$ / $1.00$ & $\mathbf{0.56}$ ($0.007$) & $0.41$ / $0.95$ \\
Random forest & $0.06$ ($0.001$) & $0.93$ / $0.91$ & $\mathbf{0.42}$ ($0.006$) & $0.55$ / $0.80$ \\
\midrule
\multicolumn{5}{l}{\textit{Toeplitz ($\rho=0.8$)}} \\
Lasso & $0.21$ ($0.004$) & $0.78$ / $0.96$ & $\mathbf{0.68}$ ($0.010$) & $0.25$ / $0.85$ \\
Elastic net & $0.18$ ($0.004$) & $0.87$ / $0.97$ & $\mathbf{0.52}$ ($0.005$) & $0.58$ / $0.90$ \\
Random forest & $0.15$ ($0.003$) & $0.93$ / $0.86$ & $\mathbf{0.47}$ ($0.006$) & $0.74$ / $0.73$ \\
\bottomrule
\end{tabular}
\caption{\textit{Higher dimension}. Sample size $n=500$, $d=1000$ features, and $20$ signal features in the three Gaussian designs; otherwise as in \cref{tab:regression_table}. Standard errors of the FDR and TPR are at most $0.01$.}
\label{tab:regression_d1000}
\end{table}
\begin{itemize}
\item \textit{Heavy-tailed residuals} (\cref{tab:regression_t3}): Student's $t$ residuals with $3$ degrees of freedom, scaled to have variance $\sigma^2$.
\item \textit{Higher dimension} (\cref{tab:regression_d1000}): $n=500$, $d=1000$, and $20$ signal features in the three Gaussian designs.
\end{itemize}

In all $21$ comparisons in \cref{tab:regression_t3,tab:regression_d1000}, bagging increases stability. With Student's $t$ residuals, the results are close to those with normal residuals. The stability of the Lasso increases from between $0.22$ and $0.24$ to between $0.66$ and $0.77$ in the four designs, and its TPR decreases by at most $0.04$. With $d=1000$, the stability of the Lasso increases from between $0.20$ and $0.21$ to between $0.68$ and $0.83$. The base random forest selects $251$ to $264$ features on average with stability $0.05$ to $0.15$, and its bagged version selects $30$ to $58$ features with stability $0.42$ to $0.47$.

\section{Additional application results}\label{app:applications}

We give details of the yeast cross application (\cref{app:yeast}) and present an application to tumor protein data (\cref{app:tcga}).

\subsection{Yeast cross}\label{app:yeast}

We use the version of the data of \citet{nguyenba2022} processed by \citet{arcadia2025yeast}, which gives the posterior probability of the RM allele, rescaled to $[-1,1]$, at $1{,}164$ loci for each of the $99{,}950$ segregants, genotyped at $41{,}594$ SNPs in the original data. A segregant has genotype $1$ at a locus if the rescaled value is positive, and $0$ otherwise. We keep the $98{,}390$ segregants with fitness measured at $30\,^\circ$C. We also keep the loci with minor allele frequency at least $5\%$ and then every second locus along each chromosome, which gives the $d=571$ loci of \cref{sec:yeast}. The positions of the loci are from the original data on Dryad, and the $159$ additive QTL at $30\,^\circ$C are from the supplementary material of \citet{nguyenba2022}.

\begin{table}[ht]
\centering
\begin{tabular}{llcc}
\toprule
Selector & Rule & Size & MSE \\
\midrule
Lasso & Base selector & $181.3$ & $0.48$ \\
 & Bagged, $m=n/2$ & $70.3$ & $0.49$ \\
 & Bagged, $m=200$ & $4.5$ & $0.65$ \\
\midrule
Elastic net & Base selector & $187.3$ & $0.48$ \\
 & Bagged, $m=n/2$ & $76.2$ & $0.48$ \\
 & Bagged, $m=200$ & $7.3$ & $0.62$ \\
\midrule
Random forest & Base selector & $53.5$ & $0.51$ \\
 & Bagged, $m=n/2$ & $43.4$ & $0.52$ \\
 & Bagged, $m=200$ & $19.5$ & $0.58$ \\
\bottomrule
\end{tabular}
\caption{\textit{Selected loci and prediction on the yeast cross data}. Mean number of selected loci (Size) and held-out mean squared error (MSE) on the $19{,}678$ held-out segregants, over the $19$ datasets of size $n=4000$. Using all $571$ loci gives MSE $0.49$.}
\label{tab:bbqtl_table}
\end{table}

\cref{tab:bbqtl_table} gives the results at $n=4000$. The linear model is ordinary least squares and the random forest has $100$ trees and considers a third of the loci at each split, both implemented with scikit-learn \citep{pedregosa2011}, and gradient boosting is implemented with \texttt{XGBoost} \citep{chen2016xgboost}, with $100$ trees of depth $3$ and learning rate $0.3$ when the model uses more than $100$ loci and $0.1$ otherwise. For each dataset, we subtract the mean of its responses from all responses, including those of the held-out segregants, and scale all responses by the standard deviation of its responses. The selected loci are standardized on the dataset, and an empty selection predicts the mean response of the dataset.

\cref{tab:bbqtl_regions} lists the six regions of \cref{sec:yeast}. A QTL of \citet{nguyenba2022} \textit{matches} a region if its lead SNP lies in the interval of the region. In every region, the segregants with the RM allele at the locus with the largest mean $\hat\pi_f$ have higher mean fitness than those with the BY allele, which agrees with the sign of the effect of the highest-ranked matching QTL.

\begin{table}[ht]
\centering
\begin{adjustbox}{max width=\textwidth}
\begin{tabular}{llcccll}
\toprule
Chromosome & Interval (kb) & Lasso & Elastic net & Random forest & QTL ranks & Genes overlapping credible interval \\
\midrule
X & $638$--$692$ & $\mathbf{0.666}$ & $\mathbf{0.724}$ & $\mathbf{0.769}$ & $3$ & \textit{VPS70} \\
XII & $417$--$514$ & $\mathbf{0.625}$ & $\mathbf{0.676}$ & $\mathbf{0.764}$ & $11$, $22$, $27$ & $21$ genes \\
XII & $608$--$732$ & $\mathbf{0.801}$ & $\mathbf{0.864}$ & $\mathbf{0.972}$ & $2$, $18$, $34$, $63$ & \textit{HAP1} \\
XII & $893$--$995$ & $0.597$ & $\mathbf{0.672}$ & $\mathbf{0.774}$ & $5$, $37$, $59$, $77$ & \textit{CTR3} \\
XIII & $10$--$88$ & $0.459$ & $0.538$ & $\mathbf{0.703}$ & $7$, $14$, $53$, $65$, $109$ & \textit{PHO84} \\
XIV & $417$--$506$ & $\mathbf{0.980}$ & $\mathbf{0.995}$ & $\mathbf{0.999}$ & $1$, $17$, $26$, $36$, $47$ & \textit{MKT1} \\
\bottomrule
\end{tabular}
\end{adjustbox}
\caption{\textit{Regions named on the yeast cross data}. Each row is a run of adjacent loci named by at least one bagged selector with $m=200$, with the interval from the locus before the run to the locus after it. The selector columns give the largest mean $\hat\pi_f$ over the run of each bagged selector with $m=200$ on the datasets of size $n=4000$. Bold marks values of at least $\tau$. QTL ranks are the ranks by absolute effect of the QTL of \citet{nguyenba2022} with the lead SNP in the interval. The last column gives the gene overlapping the credible interval of the highest-ranked QTL when there is only one, and otherwise the gene count.}
\label{tab:bbqtl_regions}
\end{table}

\subsection{Tumor protein data}\label{app:tcga}

We applied the base and bagged selectors to reverse-phase protein array measurements of $d=189$ proteins in one primary tumor from each of $7{,}278$ patients with $29$ tumor types (colon and rectal adenocarcinomas counted as one) in The Cancer Genome Atlas (TCGA) \citep{hoadley2018}. The response is the leukocyte fraction of the tumor, estimated from DNA methylation \citep{thorsson2018}, and the goal is to identify the proteins most related to it. The $189$ proteins are those measured in all of these tumors, and the leukocyte fraction of a tumor with several aliquots is their mean. We hold out $20\%$ of the patients for prediction and center the features and the response within tumor type by their means over the other $5{,}822$ patients. These patients form $23$, $11$, $5$, and $2$ disjoint datasets of size $n=250$, $500$, $1000$, and $2000$, respectively, and we partition them $5$, $10$, $20$, and $50$ times, giving $115$, $110$, $100$, and $100$ datasets, respectively. Since datasets of different partitions overlap, stability is $\widehat\Phi$ of \cref{app:fig1_details} with $M\widehat\theta_f(1-\widehat\theta_f)/(M-1)$, the average of $(A_{jf}-A_{kf})^2/2$ over all pairs of datasets, replaced by its average over the pairs in the same partition, with jackknife standard errors over partitions. All other settings are as in \cref{sec:yeast,app:yeast}.

\begin{figure}
\includegraphics[width=0.85\textwidth]{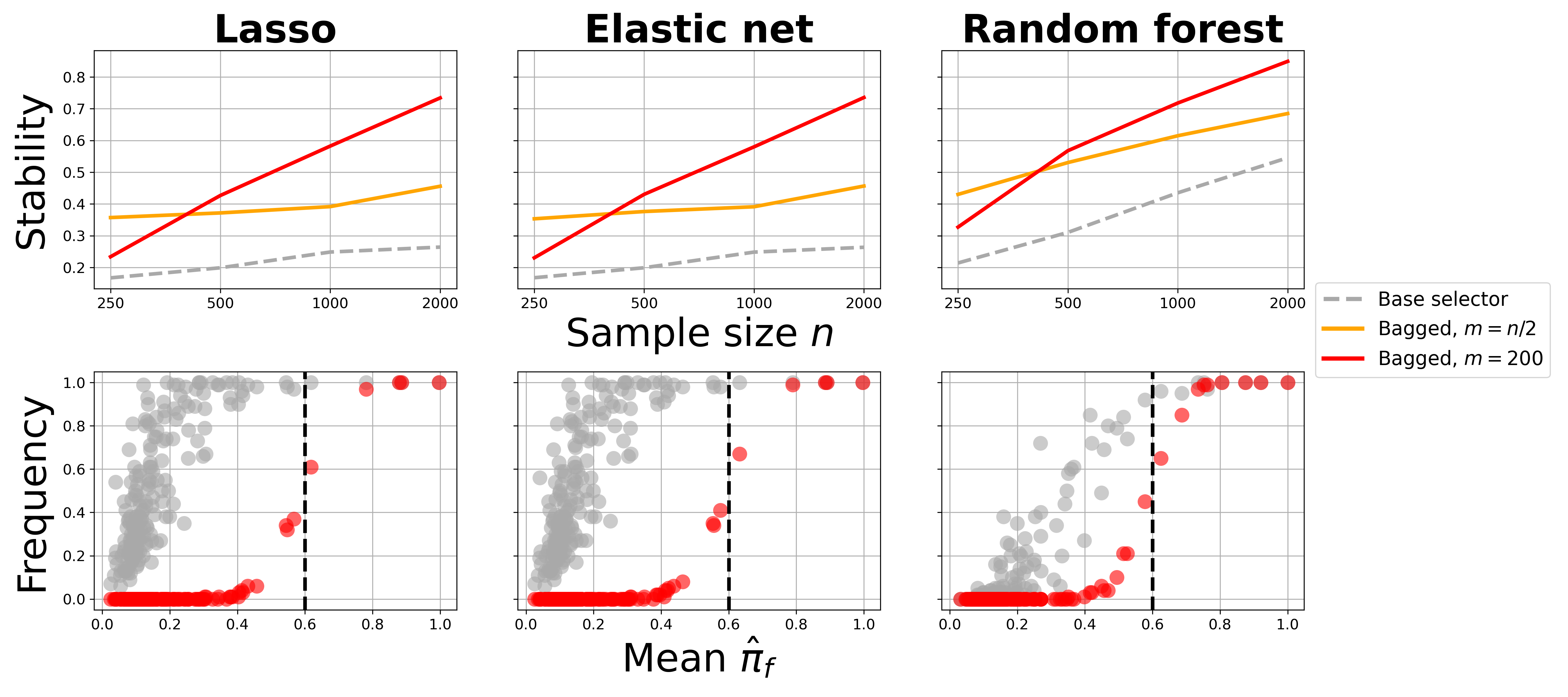}%
\caption{\textit{Tumor protein results}. As in \cref{fig:bbqtl}, but with the $189$ proteins as features and the leukocyte fraction as the response. The bottom row uses the datasets of size $n=2000$. Stability compares datasets of the same partition. Standard errors of the stability are at most $0.02$.}
\label{fig:tcga}
\end{figure}

\begin{table}[ht]
\centering
\begin{tabular}{llcc}
\toprule
Selector & Rule & Size & MSE \\
\midrule
Lasso & Base selector & $98.0$ & $0.54$ \\
 & Bagged, $m=n/2$ & $54.4$ & $0.54$ \\
 & Bagged, $m=200$ & $5.9$ & $0.63$ \\
\midrule
Elastic net & Base selector & $98.2$ & $0.54$ \\
 & Bagged, $m=n/2$ & $54.6$ & $0.54$ \\
 & Bagged, $m=200$ & $6.1$ & $0.63$ \\
\midrule
Random forest & Base selector & $26.7$ & $0.57$ \\
 & Bagged, $m=n/2$ & $18.3$ & $0.58$ \\
 & Bagged, $m=200$ & $9.6$ & $0.60$ \\
\bottomrule
\end{tabular}
\caption{\textit{Selected proteins and prediction on the tumor protein data}. As in \cref{tab:bbqtl_table}, but on the $1{,}456$ held-out patients, over $50$ partitions into $2$ disjoint datasets of size $n=2000$. Using all $189$ proteins gives MSE $0.56$.}
\label{tab:tcga_table}
\end{table}

\cref{fig:tcga,tab:tcga_table} show the results. Bagging is more stable than the base selector for every selector, $n$, and $m$, by at least $0.06$. The base Lasso and elastic net have stability between $0.16$ and $0.27$ and both select $98$ proteins on average at $n=2000$. With $m=n/2$, the bagged Lasso, elastic net, and random forest select $54$, $55$, and $18$ proteins on average, respectively, with held-out MSE within $0.02$ of that of the base selectors. With $m=200$, stability increases with $n$ and reaches $0.73$, $0.74$, and $0.85$ for the Lasso, the elastic net, and the random forest, respectively, at $n=2000$. These bagged selectors select $5.9$, $6.1$, and $9.6$ proteins on average, respectively, and have held-out MSE $0.63$, $0.63$, and $0.60$, compared with $0.56$ for all proteins.

\begin{table}[ht]
\centering
\small
\begin{adjustbox}{max width=\textwidth}
\begin{tabular}{llcccc>{\raggedright\arraybackslash}p{4.5cm}c}
\toprule
Protein & Gene & Lasso & Elastic net & Random forest & $r$ & Single cell type specificity & Immune \\
\midrule
LCK & \textit{LCK} & $\mathbf{1.00}$ ($1.00$) & $\mathbf{1.00}$ ($1.00$) & $\mathbf{1.00}$ ($1.00$) & $0.49$ & Cell type enhanced (Basophils, Innate lymphoid cells, NK-cells, T-cells, Thymocytes) & Yes \\
CASPASE7CLEAVEDD198$^\dagger$ & \textit{CASP7} & $\mathbf{0.89}$ ($1.00$) & $\mathbf{0.89}$ ($1.00$) & $\mathbf{0.92}$ ($1.00$) & $0.38$ & Low cell type specificity & No \\
SYK & \textit{SYK} & $\mathbf{0.88}$ ($1.00$) & $\mathbf{0.89}$ ($1.00$) & $\mathbf{0.80}$ ($1.00$) & $0.27$ & Low cell type specificity & No \\
PREX1 & \textit{PREX1} & $\mathbf{0.78}$ ($0.97$) & $\mathbf{0.79}$ ($0.99$) & $\mathbf{0.87}$ ($1.00$) & $0.26$ & Cell type enhanced (Neutrophils) & Yes \\
PI3KP85 & \textit{PIK3R1} & $\mathbf{0.62}$ ($0.61$) & $\mathbf{0.63}$ ($0.67$) & $\mathbf{0.76}$ ($0.99$) & $0.29$ & Low cell type specificity & No \\
ECADHERIN & \textit{CDH1} & $0.57$ ($0.37$) & $0.58$ ($0.41$) & $\mathbf{0.75}$ ($0.99$) & $-0.30$ & Low cell type specificity & No \\
BAP1C4 & \textit{BAP1} & $0.42$ ($0.03$) & $0.42$ ($0.05$) & $\mathbf{0.73}$ ($0.97$) & $-0.29$ & Cell type enhanced (Early spermatids, Late primary spermatocytes) & No \\
BETACATENIN & \textit{CTNNB1} & $0.55$ ($0.32$) & $0.56$ ($0.34$) & $\mathbf{0.69}$ ($0.85$) & $-0.31$ & Low cell type specificity & No \\
HER2 & \textit{ERBB2} & $0.43$ ($0.06$) & $0.44$ ($0.06$) & $\mathbf{0.63}$ ($0.65$) & $-0.22$ & Low cell type specificity & No \\
\bottomrule
\end{tabular}
\end{adjustbox}
\caption{\textit{Proteins named on the tumor protein data}. Proteins named by at least one bagged selector with $m=200$. The selector columns give the mean $\hat\pi_f$ of each bagged selector with $m=200$ over the datasets of size $n=2000$, with its selection frequency in parentheses. Bold marks mean $\hat\pi_f$ values of at least $\tau$. The Gene column gives the target gene of the antibody in the TCGA antibody table of the Genomic Data Commons, and $r$ is the correlation between the protein and the leukocyte fraction over the $7{,}278$ patients, both centered within tumor type. The single cell type specificity column gives the RNA single cell type specificity of the gene in normal tissues and the cell types it names in the Human Protein Atlas \citep{karlsson2021}. Immune is Yes if the atlas names cell types for every gene of the antibody and all of them are white blood cells or microglia. $^\dagger$Antibody with validation status Caution.}
\label{tab:tcga_named}
\end{table}

The bagged Lasso, elastic net, and random forest with $m=200$ name $5$, $5$, and $9$ proteins, respectively (\cref{tab:tcga_named}). The five proteins named by all three bagged selectors, LCK, cleaved caspase-7, SYK, PREX1, and the p85 subunit of PI3K, are positively correlated with the leukocyte fraction, and the first four are selected on $97\%$ to $100\%$ of the datasets. In the Human Protein Atlas \citep{karlsson2021}, the RNA expression of \textit{LCK} is enhanced in T cells, NK cells, and other immune cells, and that of \textit{PREX1} in neutrophils. For the bagged Lasso and elastic net, the p85 subunit of PI3K is an empirical near-tie. Its mean $\hat\pi_f$ is $0.62$ and $0.63$, respectively, close to $\tau$, and it is selected on $61\%$ and $67\%$ of the datasets.

\section{Details for illustrative figures}\label{app:fig_details}

\subsection{Details for Figure~\ref{fig:intro_instability}}\label{app:fig1_details}

We use the population model in \cref{sec:intro}. The noise terms $\epsilon_i\sim\mathcal{N}(0,\sigma^2)$ are independent of the $\bm{X}_i$, and $\sigma^2=\bm{\beta}^{*\mathtt{T}}\Sigma\bm{\beta}^*/2$ so the signal-to-noise ratio is $2$. The $8$ nonzero entries of $\bm{\beta}^*$ equal $\pm1$, with signs drawn uniformly at random. We generate $M=25$ independent datasets, holding the coefficient vector and signal locations fixed while redrawing the covariates and noise.

Each dataset is analyzed by the Lasso, the elastic net, and random forest importance, implemented with scikit-learn \citep{pedregosa2011}. For the two penalized selectors, the penalty is chosen by five-fold cross-validation on the sample supplied to the selector, and the features with nonzero coefficients are selected. The elastic net mixing parameter is fixed at $1/2$. Random forest, with $100$ trees and all features considered at each split, selects features whose impurity importance is at least the average importance.

Each base selector is applied once to the full dataset. Its bagged form uses \cref{alg:ss} with $B=200$ independent SRS subsamples of size $\lfloor n/2\rfloor$ and threshold $\tau=0.6$. For every selector and both forms, the reported index is the finite-replication estimator of \cref{eq:nogueira} from \citet{nogueira2018}, computed from the resulting selection vectors. If $A_{jf}=\1\{f\in\hat S^{(j)}\}$, $\widehat\theta_f=M^{-1}\sum_j A_{jf}$, and $\widehat{\bar\theta}=d^{-1}\sum_f\widehat\theta_f$, this estimator is
\begin{align*}
 \widehat\Phi
 &=1-\frac{\frac1d\sum_f\frac{M}{M-1}\widehat\theta_f(1-\widehat\theta_f)}
 {\widehat{\bar\theta}(1-\widehat{\bar\theta})},
 \qquad 0<\widehat{\bar\theta}<1.
\end{align*}

\subsection{Details for Figure~\ref{fig:contribution_nearties}}\label{app:fig2_details}

We generate $M=1{,}000$ independent datasets, each with $120{,}000$ i.i.d.\ observations from $Y=2X_4+4X_5+7X_6+\epsilon$. The error $\epsilon\sim\mathcal N(0,100)$ is independent of the features. Let $U_1,\ldots,U_6$ be independent standard normal variables and set
\begin{align*}
X_1 &= U_1,& X_2 &= X_3+0.4\,U_2,\\
X_3 &= 0.5U_6+\sqrt{1-0.5^2}\,U_3,& X_4 &= 0.25U_6+\sqrt{1-0.25^2}\,U_4,\\
X_5 &= U_5,& X_6 &= U_6.
\end{align*}

The left panel uses the first $2{,}400$ observations of each dataset, and the right panel uses all $120{,}000$. For each dataset and panel, we draw $B=5{,}000$ independent SRS subsamples of size $m=60$. On each subsample, we regress $Y$ on each feature separately with an intercept and retain the features whose slopes are significant at the $5\%$ level in a two-sided $t$-test. The bagged selector retains features with $\hat\pi_f\geq\tau=0.6$.
For each feature in each panel, we plot a Gaussian kernel density estimate of the $\hat\pi_f$ values across datasets, using $0.50$ times their sample standard deviation as the bandwidth and scaling each curve to a common peak height. The uncertainty band in \cref{cor:uncertainty-band} uses $p=m/n$, $\delta=0.1$, and $\eta=0.05$. The short ticks are the means of $\hat\pi_f$ over the datasets.

\section{Notation}\label{app:notation}

The table summarizes the notation introduced in the main
text, grouped by topic.

\begingroup
\small
\renewcommand{\arraystretch}{1.12}
\begin{longtable}{@{}p{2.6cm}p{\dimexpr\textwidth-2.6cm-2\tabcolsep\relax}@{}}
\caption{\textit{Notation used in the main text}.}\label{tab:notation}\\
\hline
Symbol & Description \\
\hline
\endfirsthead
\hline
Symbol & Description \\
\hline
\endhead
\multicolumn{2}{l}{\textit{\cref{sec:setup}: setup}} \\*[2pt]
$n$ & Sample size \\
$d$ & Number of features \\
$\bm{Z}_i$ & $i$-th observation; in regression, $\bm{Z}_i = (\bm{X}_i, Y_i)$ with feature vector $\bm{X}_i \in \mathbb{R}^d$ and response $Y_i \in \mathbb{R}$ \\
$\bm{Z}_{1:n}$ & Full dataset $(\bm{Z}_1, \ldots, \bm{Z}_n)$ \\
$\hat{S}$ & Feature selector; within bagging, the base selector \\
$\xi$ & Internal randomness of $\hat{S}$ \\[2pt]
\hline
\multicolumn{2}{l}{\textit{\cref{sec:ss}: bagged feature selection}} \\*[2pt]
$Q_n$ & Resampling design (distribution over subsets of $\{1,\ldots,n\}$) \\
$R$ & Random subset of $\{1,\ldots,n\}$ drawn from $Q_n$ \\
$p_i$ & Inclusion probability of observation $i$, $\Pr_{R \sim Q_n}(i \in R)$ \\
$p$ & Largest observation inclusion probability, $\max_{i \leq n}p_i$ \\
$m$ & Subsample size under SRS \\
$B$ & Number of independent resamples or independent complementary pairs \\
$\tau$ & Selection threshold \\
$\pi_f(\bm{Z}_{1:n})$ & Conditional selection probability of feature $f$ given the data, averaged over $R\sim Q_n$ and $\xi$ \\
$\hat{\pi}_f$ & Estimated conditional selection probability from $B$ resamples or $B$ complementary pairs \\
$\mu_f$ & Marginal selection probability: $\mathbb{E}[\pi_f(\bm{Z}_{1:n})]$ \\
$\hat{S}_{\mathrm{bag}}$ & Bagged selector: $\{f : \hat{\pi}_f \geq \tau\}$ \\[2pt]
\hline
\multicolumn{2}{l}{\textit{\cref{sec:metrics}: stability metrics}} \\*[2pt]
$\theta_f$ & Probability that the procedure selects $f$ on a fresh dataset: $\Pr(f \in \hat{S}(\bm{Z}_{1:n}))$ \\
$\bar{\theta}$ & Expected proportion of selected features: $d^{-1}\sum_{f=1}^d \theta_f$ \\
$\Phi$ & Nogueira stability index \\
$\theta_f^{\mathrm{bag}}$ & Probability that the bagged selector selects $f$ on a fresh dataset: $\Pr(\hat{\pi}_f \geq \tau)$ \\
$\bar{\theta}^{\mathrm{bag}}$ & Expected proportion of features selected by the bagged selector: $d^{-1}\sum_f\Pr(\hat{\pi}_f \geq \tau)$ \\
$\Phi^{\mathrm{bag}}$ & Nogueira stability index of bagged selector \\
$M$ & Number of datasets \\
$\widehat\Phi$ & Estimated stability over the $M$ datasets \\[2pt]
\hline
\multicolumn{2}{l}{\textit{\cref{sec:impossibility}: structural instability in feature selection}} \\*[2pt]
$\delta$ & Near-tie parameter ($\delta \in [0, 1/2]$) \\
$\mathcal{N}_\delta$ & $\delta$-near-tie set: $\{f : \theta_f \in [\delta, 1-\delta]\}$ \\
$\delta_f$ & Lower bound on $\min\{\theta_f,1-\theta_f\}$ for feature $f$ \\
$P$, $Q_{f,0}$, $Q_{f,1}$ & Actual data distribution and reference distributions for feature $f$ \\
$I$ & Set of features satisfying \cref{ass:discrimination} \\
$\mathcal{T}_{Q,P}(t)$ & Smallest type II error of a level-$t$ test of $Q$ against $P$ \\
$\Phi_{\mathrm{std}}$ & Standard normal distribution function \\
$z_q$ & Standard normal cutoff with upper-tail probability $q$, i.e., $\Phi_{\mathrm{std}}^{-1}(1-q)$ \\
$\bm{b}$, $b_f$ & Mean vector and mean of feature $f$ in the Gaussian location model \\
$\sigma$ & Known noise standard deviation in the Gaussian location model \\
$\nu_f$ & Effect of feature $f$ in standard-error units: $\sqrt n\,b_f/\sigma$ \\
$T_f$ & Standardized sample mean for feature $f$, $\sqrt n\,\bar Z_f/\sigma$ \\
$\nu_\star$ & Reference effect in standard-error units \\
$\alpha$, $\beta$ & Featurewise reference type I and type II error levels \\[2pt]
\hline
\multicolumn{2}{l}{\textit{\cref{sec:stability_ss}: stability guarantees for bagged feature selection}} \\*[2pt]
$\Delta_f$ & Distance of the marginal selection probability from the threshold: $|\mu_f - \tau|$ \\
$\Delta_n$, $r_n$, $s_n$ & Separation level, number of features with $\Delta_f^{(n)}<\Delta_n$, and number with $\mu_f^{(n)}>\tau$ \\
$\omega(\delta,\eta)$ & Half-width of the observed uncertainty band in \cref{cor:uncertainty-band} \\
$\eta$ & Upper bound on the probability that the observed uncertainty band misses a given $\delta$-near-tie \\[2pt]
\hline
\end{longtable}
\endgroup

\end{document}